\pdfoutput=1
\documentclass[pdflatex,sn-mathphys-num]{sn-jnl}

\usepackage{amsmath,amssymb}
\usepackage{physics}
\usepackage{bm}
\usepackage{graphicx}
\usepackage{float}
\usepackage{subcaption}
\usepackage{algorithm}
\usepackage{algpseudocode}
\usepackage{xcolor}

\newcommand{\ketket}[1]{\left| #1 \right\rangle \! \mathclose{\left. \vphantom{#1} \right\rangle}}

\newcommand{\zenododoi}{10.5281/zenodo.24721920}

\begin{document}

\title[Quantum Mpemba Effect]{Quantum Mpemba Effect in Disordered Lattices}

\author[1]{\fnm{P.\,E.} \sur{Chuklanov}}
\author[1]{\fnm{M.\,A.} \sur{Less}}
\author[2]{\fnm{P.\,V.} \sur{Zakharenko}}
\author[1]{\fnm{D.\,E.} \sur{Zaitsev}}
\author*[2]{\fnm{A.\,P.} \sur{Alodjants}}\email{Alexander\_ap@list.ru}

\affil[1]{\orgname{Moscow Institute of Physics and Technology}, \orgaddress{\city{Dolgoprudny}, \country{Russia}}}
\affil[2]{\orgname{ITMO University}, \orgaddress{\city{Saint Petersburg}, \country{Russia}}}

\abstract{We investigate the quantum Mpemba effect (QME) in which a quantum state initially farther from equilibrium relaxes faster than one starting closer. We consider single-photon dynamics in networks of coupled optical waveguides to examine QME. The system is modeled as a quantum walk on a graph subject to local dephasing within the Lindblad master equation framework. By spectrally decomposing the Liouvillian superoperator for regular square lattices, we identify initial states with selective mode content that exhibit pronounced anomalous relaxation. We then introduce a Watts--Strogatz-type edge-rewiring procedure and show that topological disorder enhances the population-sector localization of the slowest relaxation sector more strongly than that of the next slow modes. Motivated by this localization contrast, we directly calculate local-excitability maps and identify ``bright'' and ``dark'' regions with respect to the fundamental mode, enabling a spectrally informed spatial construction of Mpemba state pairs. Based on this finding, we propose a deterministic heuristic algorithm that generates initial states with a pronounced Mpemba effect for selected disordered lattice topologies and validate it against Monte Carlo sampling. Finally, we derive the strong-dephasing classical Markov limit and trace the quantum-to-classical crossover: the disordered-network crossing and slow-mode localization persist in classical Laplacian diffusion, whereas the regular-lattice crossing, oscillating slow modes, modal non-normality, and the weak-disorder rate peak have no incoherent Markov counterpart. Within the single-photon subspace, the Lindblad evolution is also isomorphic to ensemble-averaged classical light in waveguides with stochastic phase noise, placing single-excitation coherence effects in classical wave optics rather than genuinely non-classical multi-photon physics.}


\maketitle

\section{Introduction}

The Mpemba effect (ME) is a counterintuitive relaxation phenomenon in which a system initially farther from equilibrium reaches its stationary state faster than one that starts closer. It was first systematically described by Mpemba and Osborne in 1969 for hot water freezing faster than cold~\cite{Mpemba1969}. Subsequent studies revealed that this effect is not limited to thermal systems but can be understood more generally through the spectral structure of relaxation dynamics --- a framework established for Markovian systems by Lu and Raz~\cite{Lu2017} and sharpened by the strong-Mpemba classification of Klich~\emph{et al.}~\cite{Klich2019}. Within this framework, anomalously fast relaxation occurs when the initial state has a weak overlap with the slowest decaying eigenmode of the dynamical generator; the relaxation is then governed primarily by faster modes, and the system approaches equilibrium more quickly. This mechanism has been confirmed experimentally in classical colloidal systems, where accelerated cooling was observed under controlled conditions~\cite{Kumar2020}.

In quantum physics, the ME acquires a richer structure; see, e.g., Refs.~\cite{AresReview2025,Caldas}. Transplanting the classical spectral mechanism~\cite{Lu2017,Klich2019} to the quantum domain, Carollo~\emph{et al.}~\cite{Carollo2021} showed that in Markovian open quantum systems governed by a Lindblad master equation,
an appropriately engineered unitary rotation of the initial state can render it orthogonal to the slowest Liouvillian eigenmode, thereby
\emph{exponentially} accelerating the approach to stationarity. This strong form of the QME relies on the spectral decomposition of
the Liouvillian superoperator: if the overlap coefficient $c_1$ with the first non-trivial right eigenvector vanishes, the effective
relaxation gap is set by the second eigenvalue and convergence becomes exponentially faster. In~\cite{Kochsiek2022}, the authors subsequently demonstrated that global spin rotations can serve as a practical, albeit approximate, implementation of this idea in dissipative spin lattices, providing a physically realizable protocol for accelerated relaxation.

The QME has since been predicted and observed across a wide range of physical platforms.
In isolated many-body quantum systems, an analogous effect manifests
through anomalous symmetry restoration: a tilted ferromagnet with
\emph{greater} initial symmetry breaking can restore its symmetry
\emph{faster} than one closer to the symmetric state, as probed
via entanglement asymmetry~\cite{Ares2023}.
The  experimental observation of this phenomenon was reported by Joshi~\emph{et al.}~\cite{Joshi2024} using a trapped-ion quantum simulator, where the effect was monitored through randomized measurements and classical shadows.
In the domain of open quantum systems, the strong QME---characterized
by an exponentially accelerated approach to the steady state---was
experimentally demonstrated in~\cite{Zhang2025} on a single trapped-ion qutrit.
In that work, the strong Mpemba condition was shown to coincide with a Liouvillian exceptional point,
revealing a deep connection between anomalous relaxation and non-Hermitian physics. The thermodynamic content of the effect has likewise been analyzed in mesoscopic transport settings~\cite{Chatterjee2023} and through the lens of non-equilibrium free energy and entropy production~\cite{Moroder2024}. Photonic lattices provide a particularly natural and experimentally
accessible arena for studying the QME. In particular, Longhi~\cite{Longhi2024} demonstrated that the ME arises
in the diffusive dynamics of light in finite-sized photonic lattices under dephasing: certain highly localized initial intensity
distributions reach the uniform (equilibrium) distribution faster than initially delocalized ones.
Extending these results to the genuinely quantum-optical regime,
Longhi~\cite{Longhi2024bosonic} predicted a \emph{bosonic} Mpemba
effect in leaky optical resonators and waveguides by exploiting
non-classical states of light---Fock states, coherent states, and
squeezed states---whose distinct photon statistics lead to
qualitatively different relaxation pathways.
Together, these photonic studies establish coupled waveguide networks
as a versatile and tunable platform for engineering anomalous
relaxation phenomena, bridging the gap between abstract spectral
theory and concrete quantum-optical implementations.

The models studied here sit at the interface between anomalous relaxation and quantum transport on complex networks. Continuous-time quantum walks provide a natural framework for coherent transport on graphs of arbitrary topology~\cite{Mulken2011}, and the interplay between such coherent dynamics and dephasing underlies the phenomenon of dephasing-assisted transport, in which a controlled amount of decoherence can enhance rather than suppress excitation transfer~\cite{Plenio2008}. A property of network spectra that is central to the present study is the localization of Laplacian (and, more generally, generator) eigenvectors on heterogeneous graphs: slow relaxation modes tend to concentrate on subsets of nodes with characteristic degree, so that topology alone can render a mode spatially localized~\cite{Hata2017}. We show below that the same mechanism operates for the dephasing Liouvillian and provides the geometric handle we exploit to engineer Mpemba state pairs.

In this work, we investigate the QME on graphs that model networks of coupled optical waveguides. We consider the
quantum walk of a single photon with local dephasing described by a Lindblad master equation. The
central idea is to exploit the spatial structure of the Liouvillian
eigenmodes---specifically, the distinction between ``bright'' modes
(efficiently excited by local perturbations) and ``dark'' modes
(spatially decoupled from most of the network)---to engineer initial
states with controlled overlap with the slowest relaxation channels.
The role of network topology, and in particular the transition from
regular to disordered lattices via an edge-rewiring
procedure, is a key element of our analysis.

The paper is organized as follows.
In Sec.~2, we introduce the model: the tight-binding Hamiltonian
for single-photon walks on graphs, the Lindblad master equation
with local dephasing dissipators, and the distance metric based on
quantum relative entropy used to identify the Mpemba effect.
In Sec.~3, we present the Liouvillian spectral
decomposition formalism.
In Sec.~4, we analyze the mode structure of regular square lattices,
constructing spatial population maps and identifying geometric
regularities.
In Sec.~5, we use the spectral decomposition to design candidate
initial states with selective mode content and verify the Mpemba
effect through numerical simulation.
In Sec.~6, we describe the Watts--Strogatz-type edge-rewiring
procedure that interpolates between regular and random topologies,
and characterize the associated rewiring-induced path-length crossover.
In Sec.~7, we perform a detailed spectral and eigenvector analysis
of the disordered lattices, tracking the evolution of relaxation rates,
the Inverse Participation Ratio, and the community overlap of the
slowest modes as functions of the rewiring probability. We identify
topology-induced population-sector localization of the slow mode and examine
the mode-resolved spatial concentration of local excitability.
In Sec.~8, we leverage the local excitability maps to propose a
deterministic heuristic algorithm for constructing pairs of initial
states that exhibit a pronounced ME on selected network
topologies, and validate it against Monte Carlo sampling.
In Sec.~9 (with analytical derivations in Appendix~\ref{app:classical_derivations}), we establish the exact correspondence with phase-noisy classical waveguide arrays and the strong-dephasing classical Markov diffusion limit, benchmarking the regular-lattice, disordered-ensemble, and engineered-pair results across the coherent-to-incoherent crossover.
Finally, Sec.~10 summarizes the main results and discusses perspectives
for future work.

\section{Model}

\subsection{Hamiltonian of Single-Photon Walk on a Graph}
Let us consider the quantum walk of a single photon in a network of coupled optical waveguides~\cite{tang2018}. In such arrays the role of time is played by the propagation distance along the waveguides, so all temporal dynamics below translates directly into evolution along the sample~\cite{tang2018,Longhi2024}. In the tight-binding approximation, the dynamics of the system are governed by the Hamiltonian:
\begin{equation}
\hat{H} = -\frac{J}{2}\sum_{i,j} \tau_{ij}(\hat{a}_i^{\dagger}\hat{a}_j + \hat{a}_j^{\dagger}\hat{a}_i),
\end{equation}
where $\hat{a}_i^\dagger$ ($\hat{a}_i$) is the photon creation (annihilation) operator at site $i$, $J$ is the connection constant (hopping rate), which is the same for all nodes, and $\tau$ is the symmetric adjacency matrix of the $N$-node graph.

To include environmental decoherence into our model, we employ the Lindblad master equation framework~\cite{lindblad1976,gks1976,breuer2002}. For a network of optical waveguides, the dominant source of decoherence is local dephasing, which is described by the local number operators acting as dissipators, $\hat{L}_k = \hat{a}_k^\dagger \hat{a}_k = \hat{n}_k$. Coherent hopping supplemented by local dephasing places the model in the broader setting of open quantum walks~\cite{Whitfield2010}; although pure site dephasing does not reduce to a classical random walk at fixed time by turning off hopping, it converges to classical graph diffusion in the strong-dephasing limit on a rescaled timescale (Sec.~\ref{sec:classical_analysis}). Physically, pure dephasing captures the random propagation-constant fluctuations induced by fabrication disorder and environmental noise, which destroy inter-site phase coherence while conserving the photon number; this is the dominant decoherence channel considered in photonic realizations of anomalous relaxation~\cite{Longhi2024}. Uniform propagation losses --- the other ubiquitous imperfection --- factor out of the single-photon sector as a global attenuation and leave the \emph{normalized} relaxation dynamics, and hence all trajectory crossings studied below, unchanged; site-resolved loss engineering is beyond the scope of this work. The evolution of the system's density matrix $\hat{\rho}$ is given by:
\begin{equation}
\frac{d\hat{\rho}}{dt} = -i[\hat{H}, \hat{\rho}] + \gamma \sum_{k=1}^N \left( \hat{L}_k \hat{\rho} \hat{L}_k^\dagger - \frac{1}{2}\{\hat{L}_k^\dagger \hat{L}_k, \hat{\rho}\} \right),
\label{eq:lindblad_op}
\end{equation}
where $\gamma > 0$ is the dephasing rate (setting $\hbar = 1$).

We consider the dynamics strictly within the single-photon subspace, spanned by the localized basis states $|k\rangle$. In this basis, the number operator acts as a projector, $\hat{n}_k|m\rangle = \delta_{k,m}|m\rangle$. Evaluating the matrix elements $\rho_{k,l} = \langle k|\hat{\rho}|l\rangle$, the coherent part naturally yields $H_{k,m} = -J\tau_{k,m}$ (considering that the adjacency matrix is symmetric due to the non-directionality of the graph). The dissipative part simplifies significantly since $\langle k| \hat{n}_m \hat{\rho} \hat{n}_m |l\rangle = \delta_{k,m}\delta_{l,m}\rho_{k,l}$. Summing over all sites $m$, the full evolution equation reduces to the explicit element-wise form \cite{Longhi2024}:
\begin{equation}
\frac{d\rho_{k,l}}{dt} = iJ \sum_{m=1}^{N} (\tau_{k,m}\rho_{m,l} - \rho_{k,m}\tau_{m,l}) - \gamma(1-\delta_{k,l})\rho_{k,l}.
\label{eq:lindblad_elements}
\end{equation}
As Eq.~(\ref{eq:lindblad_elements}) demonstrates, the dissipative term causes the off-diagonal coherences ($\rho_{k,l}$ for $k \neq l$) to decay at rate $\gamma$, while the diagonal populations ($\rho_{k,k}$) remain unchanged in the absence of hopping.

\subsection{Distance Metric and the Mpemba Effect}
The essence of the QME lies in anomalous relaxation dynamics: a state initially further from equilibrium reaches it faster than a state initially closer. To quantify this phenomenon, we adopt a rigorous information-theoretic distance measure between the state $\hat{\rho}(t)$ and the stationary state $\hat{\rho}^{(S)}$.

{
Following standard information-theoretic approaches to open quantum systems, we measure the distance to equilibrium using the quantum relative entropy:
\begin{equation}
D(\hat{\rho}(t) || \hat{\rho}^{(S)}) = \operatorname{Tr}\{\hat{\rho}(t) \log \hat{\rho}(t)\} - \operatorname{Tr}\{\hat{\rho}(t) \log \hat{\rho}^{(S)}\}.
\end{equation}
We choose the quantum relative entropy (with $\log$ denoting the natural logarithm throughout) because it is a fundamental measure of distinguishability between quantum states and is monotonically non-increasing under completely positive trace-preserving (CPTP) maps \cite{vedral2002}. It represents the quantum generalization of the classical Kullback-Leibler divergence. While the choice of metric is not uniquely restricted, previous studies indicate that the QME is a robust dynamical feature qualitatively observable with alternative measures, such as the trace distance or the Hilbert-Schmidt distance~\cite{Carollo2021,AresReview2025}.

For any connected graph in our model, the stationary state is the maximally mixed state within the single-photon subspace, corresponding to a uniform probability distribution across all $N$ graph nodes: $\hat{\rho}^{(S)} = \frac{1}{N} \hat{I}$. Given that $\operatorname{Tr}(\hat{\rho}) = 1$, substituting this into the relative entropy definition conveniently simplifies the expression to:
\begin{equation}
D(\rho(t)) = \log(N) + \operatorname{Tr}\{\hat{\rho}(t) \log \hat{\rho}(t)\}.
\label{eq:metric}
\end{equation}
Here, the second term is the negative von Neumann entropy of the state~\cite{neumann}. Thus, for the dynamics considered here, the relative entropy and the von Neumann entropy-based distance are mathematically equivalent up to a constant shift. An intersection of the $D(\rho(t))$ trajectories for two distinct initial states $A$ and $B$---that is, $D_A(0) > D_B(0)$ but $D_A(t) < D_B(t)$ at some later time $t>0$---serves as the unambiguous hallmark of the Mpemba effect.
}
\subsection{Liouvillian Vectorization}
To solve Eq.~(\ref{eq:lindblad_elements}) and analyze the system's spectrum, we transition to the Liouville superoperator formalism~\cite{gyamfi2020}. The density matrix is mapped to a column vector via the vectorization operation $\operatorname{vec}(\cdot)$, denoted in double-ket notation as $\ketket{\rho} \equiv \operatorname{vec}(\rho) = [\rho_{1,1}, \rho_{2,1}, \dots, \rho_{N,N}]^\top$. We further define the inverse operator $\operatorname{Mat} \equiv \operatorname{vec}^{-1}$, which restores an $N \times N$ matrix from its vectorized form. The Liouville space is equipped with the Hilbert-Schmidt inner product $\langle\langle A | B \rangle\rangle = \operatorname{Tr}(A^\dagger B)$.

The master equation transforms into a matrix differential equation $\frac{d}{dt}\ketket{\rho} = L\ketket{\rho}$, where the matrix representation $L$ of the Liouvillian superoperator $\mathcal{L}$ is generally non-normal, $LL^{\dagger}\ne L^{\dagger}L$, and has dimensions $N^2 \times N^2$. It can be explicitly constructed by using the Kronecker product ($\otimes$). Separating the coherent and dissipative parts, we obtain the target matrix:
\begin{equation}
L = iJ(I \otimes \tau - \tau \otimes I) + L_D,
\label{eq:L}
\end{equation}
where $I$ is the $N \times N$ identity matrix, and $L_D$ is a diagonal matrix with elements equal to $0$ for components corresponding to populations ($\rho_{k,k}$) and $-\gamma$ for coherences ($\rho_{k,l}$).\

Throughout the subsequent numerical analysis, we work in dimensionless time units with $2J = 1$, i.e., setting $J = \frac{1}{2}$ (all times below are quoted in these units, corresponding in a waveguide implementation to propagation distance scaled by the inverse coupling scale $(2J)^{-1}$). The dephasing rate is fixed at $\gamma = 0.1$. This specific ratio ($\gamma/J = 0.2$) places the system in a weakly dissipative regime where coherent dynamics remains appreciable on the relaxation time scale.

\section{Eigenstate Decomposition}
As established, the dynamics equation is written as $\frac{d}{dt}\ketket{\rho} = L \ketket{\rho}$.\\
This implies that its solution can be represented as:
\begin{equation}
\ketket{\rho(t)}=e^{Lt}\cdot \ketket{\rho(0)}
\label{eq:solv_format}
\end{equation}
We analyze the system in the {non-Hermitian} diagonal basis of the operator $L$.\footnote{We assume that the Liouvillian superoperator $L$ is diagonalizable, which guarantees the existence of a complete biorthogonal basis of eigenmodes. While the non-Hermitian nature of $L$ allows for the existence of non-diagonalizable defective degeneracies (Exceptional Points), such points typically form a manifold of measure zero in the parameter space and are avoided in our generic parameter regime. Within an exactly degenerate eigenspace, a numerical eigensolver returns a linearly independent basis whose particular choice is not unique.} This vectorization formalism allows for the spectral analysis of the Liouvillian superoperator~\cite{minganti2018}.

To spectrally decompose the dynamics, we introduce a biorthogonal basis consisting of the right eigenvectors $v_k \ (\ketket{\rho_k})$ and the left eigenvectors $\langle\langle\sigma_k |$, which satisfy:
\begin{equation}
L v_k = \lambda_k v_k,
\quad
\langle\langle \sigma_k | L = \lambda_k \langle\langle \sigma_k |,
\quad
\langle\langle \sigma_j | \rho_k\rangle\rangle = \mathcal{N}_k \delta_{jk},
\label{eq:eig_1}
\end{equation}

Throughout, the non-stationary right eigenvectors ($k \ge 1$) are normalized as $\lVert v_k\rVert_2=1$, while the stationary eigenvector $v_0 = \ketket{\rho^{(S)}}$ is normalized to unit trace. The quantity $\mathcal{N}_k$ is a complex normalization constant. While analytical treatments often set $\mathcal{N}_k = 1$, standard numerical eigensolvers normalize left and right eigenvectors independently. Therefore, we explicitly retain the factor $\mathcal{N}_k = \langle\langle\sigma_k | \rho_k\rangle\rangle$ in all subsequent projections.
\begin{equation}
\ketket{\rho(0)}=\sum_k c_k v_k
\label{eq:eig_decomp_0}
\end{equation}
Substituting this decomposition into the dynamics formula yields:
\begin{equation}
\ketket{\rho(t)}=\sum_kc_ke^{\lambda_k t }v_k
\label{eq:eig_decomp}
\end{equation}

{For a connected network, we uniquely identify the stationary state of the system corresponding to $\lambda_0=0$. The associated right eigenvector is the stationary density matrix $v_0 = \ketket{\rho^{(S)}}$, and the corresponding left eigenvector is the identity operator. Due to the trace-preserving nature of the Lindblad evolution, the coefficient for the stationary mode is strictly $c_0 = 1$, since $\langle\langle\sigma_0|\rho\rangle\rangle = \operatorname{Tr}\rho = 1$ both for the initial and for the stationary state. }

Furthermore, $e^{\operatorname{Re}\lambda_k t}$ represents the dissipative exponent in the decomposition; thus, $\operatorname{Re}\lambda_k < 0$ for non-trivial modes, corresponding to the decay rate. The term $e^{i\operatorname{Im}\lambda_k t}$ corresponds to the oscillation frequency $\omega_k = \operatorname{Im}\lambda_k$~\cite{kessler2012, minganti2018}.

\section{Lattice Investigation}
Let us begin the analysis with a small \textbf{square} lattice.\

To this end, we construct mode population maps. The mode $k$, corresponding to the eigenvector $v_k$, is reshaped into matrix form via the $\operatorname{Mat}$ operator defined in Sec.~2.3. It is crucial to emphasize that $\operatorname{Mat}(v_k)$ does not represent a physical state: it is not positive semi-definite, and for every non-stationary mode its trace vanishes exactly, $\operatorname{Tr}\operatorname{Mat}(v_k)=\langle\langle\hat{I}|\rho_k\rangle\rangle=0$, since the left eigenvector associated with $\lambda_0=0$ is the identity. Consequently, the diagonal components plotted below sum to zero. Then, the populations (diagonal components) are extracted from the resulting matrix; each such component corresponds to a single lattice site:
\begin{equation}
\vec{p}_k = \operatorname{Re}(\operatorname{diag}(\operatorname{Mat}(v_k))).
\label{eq:p_k}
\end{equation}
The components of $\vec{p_k}$ are then mapped onto the \textbf{nodes of the original lattice}. In the diagram, color and brightness are normalized across the entire plot and illustrate the sign and magnitude, respectively.\\
Because the ideal square lattice possesses fundamental geometric symmetries (the $D_4$ point group), the Liouvillian superoperator commutes with the corresponding spatial symmetry operators and its spectrum contains symmetry-related exact degeneracies. Here and below, degeneracy means coincidence of the full complex eigenvalue $\lambda$. Distinct complex-conjugate eigenvalues $\lambda$ and $\lambda^*$ share the same $\operatorname{Re}(\lambda)$ and may therefore belong to the same relaxation-rate group, but they are not degenerate unless they coincide; this pairing is not analyzed separately. Within an exactly degenerate eigenspace, the particular basis returned by the numerical eigensolver is not physically unique, so the analysis below uses basis-invariant group quantities such as $W_{k'}$ and $d_i$.

\begin{figure}[H]
    \centerline{\includegraphics[width=0.82\linewidth]{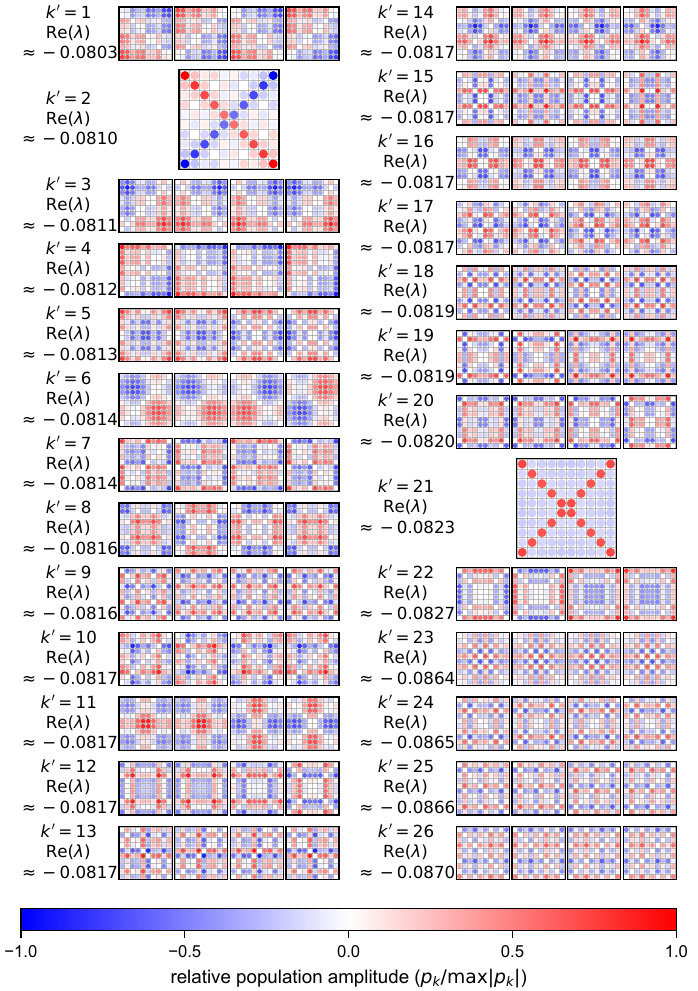}}
    \caption{Node-wise distribution of Liouvillian eigenmode populations for a $10 \times 10$ regular lattice. The maps represent the real part of the diagonal components of the reshaped eigenvectors $\vec{p_k}$ (Eq.~(\ref{eq:p_k})). Modes are organized into relaxation-rate groups $k'$ sharing identical values of $\operatorname{Re}(\lambda)$; for example, the group $k'=1$ contains modes $k=1, \dots, 4$. Color intensity of each node is normalized globally by the maximum absolute population value, $\max |p_k|$, found among all non-trivial modes. Red denotes positive values, blue indicates negative values, with opaque colors corresponding to a relative amplitude of $\pm 1$ (i.e., $\pm 100\%$ of $\max |p_k|$).}
    \label{fig:big_modes_map}
\end{figure}

To systematically present these results without redundancy, the modes are organized into relaxation-rate groups $k'$ sharing identical values of $\operatorname{Re}(\lambda)$. Fig.~\ref{fig:big_modes_map} illustrates a representative basis for a $10 \times 10$ lattice.

\section{Analysis of Mode Structure}

Analysing the spatial mode distributions, we find distinct geometric regularities, as exemplified by the $10 \times 10$ lattice in Fig.~\ref{fig:big_modes_map}. Rather than resembling random noise, the slow modes exhibit clear, macroscopic patterns governed by lattice symmetries. Examining the figure, we immediately observe that the modes in the slowest relaxation-rate group ($k'=1$) are strongly localized at the lattice boundaries and corners. As the decay rate increases, these macroscopic features shift, giving rise to pronounced diagonal and anti-diagonal structural motifs (e.g., $k'=2$ and $k'=21$). Conversely, as the mode index increases further, the spatial distributions become less globally expressive. The higher-order modes lose their macroscopic structure, breaking down into fine-grained, small-scale spatial fluctuations (high spatial frequencies) that eventually resemble unstructured noise.

This clear structural hierarchy---from macroscopic, boundary-localized patterns to fine-scale local fluctuations---provides a powerful heuristic principle for investigating the Quantum Mpemba effect.\footnote{As defined in Sec.~2.2, the QME occurs when a state with a larger initial distance $D(\rho(0))$ relaxes to the stationary state faster than one with a smaller initial distance, leading to a crossing in their distance trajectories.} Initial states engineered to geometrically match the macroscopic ``footprint'' of specific slow modes are highly likely to excite those modes with extreme selectivity. Guided by this physical insight, we construct a set of eight distinct candidate initial states. These states serve as our ``candidates'' for demonstrating anomalous relaxation, as they are explicitly designed to couple predominantly into only a handful of targeted relaxation channels.

The empirical candidate states for a square lattice are defined as follows:\\
\begin{enumerate}
    \item \textbf{Pure (Center):} A photon localized at a single central site (for even $n$, any of the four central sites), probing modes with central density.
    \item \textbf{Mixed (Two Corners):} An equal mixture of states at two opposite corners, \textit{targeting the inversion-even symmetries seen in $k'=2, 5, 20, 22$ in Fig.~\ref{fig:big_modes_map}.}
    \item \textbf{Mixed (Four Corners):} A statistical mixture of all four corner sites.
    \item \textbf{Mixed (Diagonal):} An incoherent mixture of sites along the main diagonal, \textit{subspaces like $k'=2, 21$ in Fig.~\ref{fig:big_modes_map}.}
    \item \textbf{Pure (Coherent Diagonal):} A coherent superposition supported entirely on the geometric main diagonal: $|\psi\rangle = \frac{1}{\sqrt{|S|}}\sum_{j\in S}|j\rangle$ with $S = \{(i, j) : i = j\}$.
    \item \textbf{Mixed (Inner Corners):} A mixture of the four inner corners $\{(2, 2), (n-1, 2), (2, n-1), (n-1, n-1)\}$.
    \item \textbf{Mixed (Top/Bottom Edges):} A state distributed evenly along the top and bottom boundary rows, \textit{targeting inversion-even boundary modes such as $k'=5, 8, 20, 22$ in Fig.~\ref{fig:big_modes_map}.}
    \item \textbf{Mixed (Checkerboard):} A macroscopic checkerboard pattern (e.g., only ``even'' nodes occupied), \textit{specifically designed to interact with high-frequency modes similar to $k'=26$ in Fig.~\ref{fig:big_modes_map}.}

\end{enumerate}

To verify our heuristic selection, we quantitatively evaluate the magnitude of the mode contribution to each state by computing the projection onto the corresponding Liouvillian eigenbasis:
\begin{equation}
c_k = \frac{\langle\langle\sigma_k | \rho(0) - \rho^{(S)}\rangle\rangle}{\langle\langle\sigma_k | \rho_k\rangle\rangle}
\label{eq:c_k}
\end{equation}

Where: $ \ketket{\rho(0)}$ --- vectorized initial density matrix. $\ketket{\rho^{(S)}}$ --- vectorized stationary state density matrix. $\ketket{\rho_k}$ --- $k$-th right eigenvector of the Liouvillian ($v_k$). $\langle\langle\sigma_k | $ --- $k$-th left eigenvector of the Liouvillian ($w_k^\dagger$). The pairwise normalization by $\langle\langle\sigma_k | \rho_k\rangle\rangle$ is well defined only when the full complex eigenvalue is non-degenerate. Within exactly degenerate eigenspaces of the regular lattice the numerically returned left and right eigenvectors are not necessarily biorthogonally paired, so in practice the coefficients are obtained as the exact solution of the linear system $\sum_k c_k \ketket{\rho_k} = \ketket{\rho(0) - \rho^{(S)}}$; the accuracy of every decomposition is monitored through its reconstruction residual ($\leq 10^{-10}$ for all eight states).

\begin{figure}[H]
    \centerline{\includegraphics[width=0.95\linewidth]{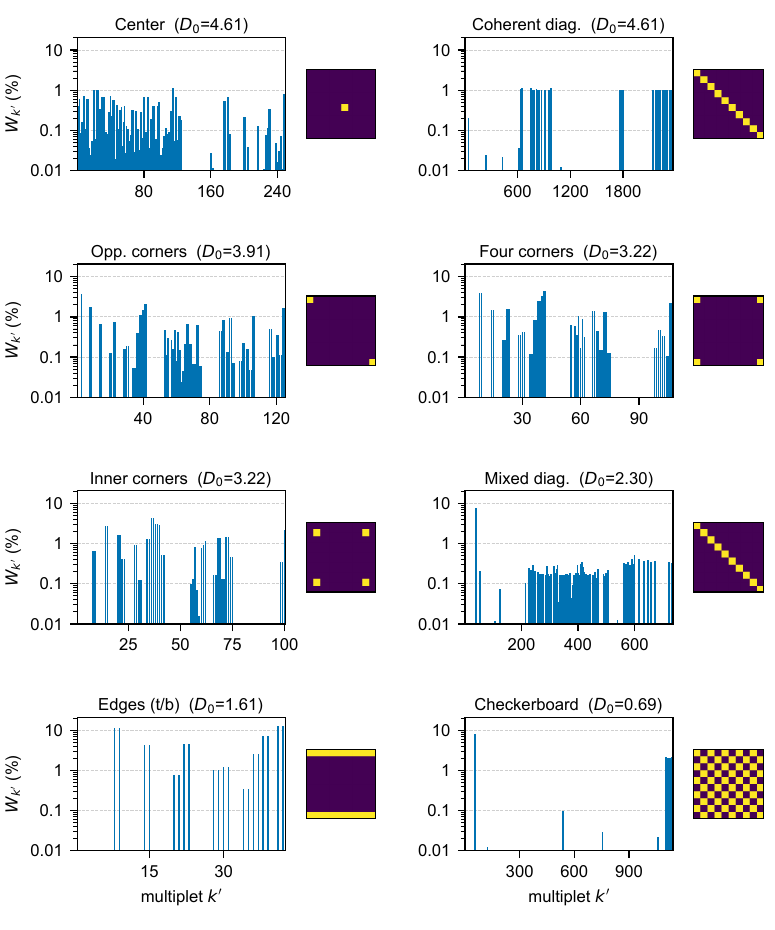}}
    \caption{Spectral decomposition of eight candidate initial states in a $10 \times 10$ lattice. Each \textbf{panel} analyzes a specific initial condition and consists of two elements: (1) a bar chart of the degenerate-multiplet weights $W_{k'}$ --- the squared norm of the state's component within each complex-eigenvalue multiplet $k'$ (cf. Eq.~(\ref{eq:c_k})) --- plotted on a \textbf{logarithmic scale} up to the largest index among the eight highest-weight multiplets of each state (left); and (2) a schematic illustration of the initial photon distribution (right), where yellow cells indicate nodes with a non-zero initial photon probability, serving as a binary visual guide independent of exact statistical weights or quantum phases. Panels are ordered by decreasing initial distance to equilibrium $D_0=D(\rho(0))$.}
    \label{fig:candidate_states}
\end{figure}

In the left bar charts of Fig.~\ref{fig:candidate_states}, we plot the percentage contribution of each degenerate eigenvalue multiplet $k'$ (distinct from the $\operatorname{Re}(\lambda)$-group index of Secs.~4 and~7: here $k'$ labels modes sharing the same complex eigenvalue $\lambda$, ordered by decreasing $\operatorname{Re}\lambda$), $W_{k'} = \|\sum_{k \in k'} c_k \ketket{\rho_k}\|^2$, normalized over all non-stationary multiplets. Within an exactly degenerate eigenspace, individual coefficients $c_k$ depend on the arbitrary basis choice made by the numerical eigensolver, whereas the norm of the projected component is basis-invariant. {The weights $W_{k'}$ do not possess a direct probabilistic interpretation. Instead, they serve as a relative geometric measure of how strongly a specific transient channel is excited by the initial configuration.}

We decompose each of the 8 candidate initial states into the lattice eigenbasis to quantify their mode content. The multiplet weights $W_{k'}$ indicate how strongly a specific multiplet participates in the relaxation process of a given state. The results, summarized in Fig.~\ref{fig:candidate_states}, confirm that our empirically chosen states are indeed highly selective. The bar charts reveal a striking sparsity: the incoherent mixtures couple to a small number of degenerate multiplets rather than smearing across the spectrum. This is a direct consequence of \textbf{symmetry selection rules}: because these states exhibit distinct spatial symmetries (e.g., the fully symmetric ``Four Corners''), their overlaps vanish for eigenmodes of mismatched spatial parity. The coherent superposition (state 5), which also populates the off-diagonal coherence sectors, couples to a broader yet still structured set of multiplets. This symmetry-driven selectivity is the fundamental prerequisite for observing the trajectory crossings characteristic of the Quantum Mpemba effect.

To avoid a misleadingly sparse appearance in linear scale (where the dominant bar masks the remaining weights), we present only the logarithmic visualization. The log scale highlights the intended point: the selected initial states have a strongly \emph{mode-selective} decomposition while still exhibiting nonzero projections onto multiple faster modes.\

\subsection{Simulation}
\begin{figure}[H]
    \centerline{\includegraphics[width=1\linewidth]{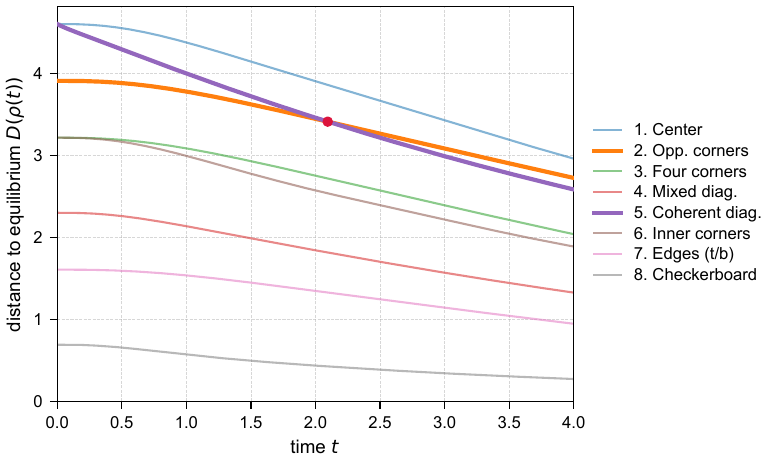}}
    \caption{Relaxation dynamics of the $10\times 10$ lattice system shown as the time evolution of the distance to equilibrium $D(\rho(t))$ for eight distinct initial states (see Fig.~\ref{fig:candidate_states}). The crossing of trajectories (bold) represents the Mpemba effect, which is observed for the state pair (2 and 5).}
    \label{fig:simulation_lattice_10x10}
\end{figure}

We then perform a time-evolution simulation for these states to verify the predicted effect. As shown in Fig.~\ref{fig:simulation_lattice_10x10}, the trajectories for specific pairs cross, confirming the phenomenon. This behavior is robust and has been observed across a range of square lattice sizes ($n\in\{5,\dots,11\}$).

\section{Network Rewiring}
We now perturb the lattice structure by randomly rewiring a fraction of the edges. This process involves switching edge endpoints, thereby conserving the total number of edges in the system. The topology is governed by the parameter $p \in [0, 1]$, representing the rewiring probability for each initial edge. For an open $n \times n$ square lattice, the exact number of undirected edges is $E = 2n(n-1)$. The expected number of attempted rewiring events is therefore $Ep=2n(n-1)p$, while the realized mean satisfies $\langle E_{\mathrm{rew}} \rangle \approx 2n(n-1)p$ and differs slightly because events without a valid target are bypassed and the ensemble is conditioned on connectivity.

In the context of open quantum systems, network fragmentation produces multiple degenerate stationary states---mirroring the classical correspondence between the multiplicity of the graph-Laplacian zero eigenvalue and the number of connected components~\cite{fiedler1973}---which makes the stationary state non-unique, so that the long-time limit depends on the initial condition and the single relaxation gap relative to one equilibrium state loses its meaning. Therefore, we must strictly enforce the global connectivity of the network. We achieve this through a Monte Carlo rejection sampling procedure, detailed in Algorithm~\ref{alg:rewiring}.

\begin{algorithm}[H]
\caption{Connectivity-Guaranteed Edge Rewiring}
\label{alg:rewiring}
\begin{algorithmic}[1]
\Require Lattice dimension $n$, rewiring probability $p$, optional PRNG $seed$
\Ensure Connected adjacency matrix $\tau$
\State Initialize pseudo-random number generator with $seed$ (if provided)
\State $connected \gets \mathbf{false}$
\While{not $connected$}
    \State $\tau \gets \text{generate\_base\_grid}(n \times n)$
    \State $\mathcal{E} \gets \text{list of all edges in } \tau$; Randomly shuffle $\mathcal{E}$
    \For{each edge $(u, v) \in \mathcal{E}$}
        \If{$\operatorname{rand}(0, 1) < p$}
            \State Select node $X$ uniformly from $\{u, v\}$
            \State Let $Y$ be the other node: $Y \gets \{u, v\} \setminus \{X\}$
            \State $\mathcal{V}_{\text{valid}} \gets \text{all nodes} \setminus (\{X, Y\} \cup \text{neighbors of } X \text{ in } \tau)$
            \If{$\mathcal{V}_{\text{valid}} \neq \emptyset$}
                \State Select target $W$ uniformly from $\mathcal{V}_{\text{valid}}$
                \State Remove edge $(X, Y)$ and add edge $(X, W)$ to $\tau$
            \EndIf
        \EndIf
    \EndFor
    \If{$\text{check\_connectivity\_BFS}(\tau) == \mathbf{true}$}
        \State $connected \gets \mathbf{true}$
    \EndIf
\EndWhile
\State \Return $\tau$
\end{algorithmic}
\end{algorithm}

To prevent the creation of self-loops and multi-edges, target nodes are restricted to the set $\mathcal{V}_{\text{valid}}$. If no valid targets remain for a selected edge, its rewiring is simply bypassed (lines 11--14). Disconnected realizations are discarded via Breadth-First Search (BFS) validation (lines 17--19). This rejection step conditions the statistical ensemble on global connectivity: the acceptance fraction is essentially unity for $p \lesssim 0.05$, decreases to ${\approx}86\%$ at $p=0.3$, and reaches ${\approx}20\%$ at $p=1$, so ensemble averages at strong rewiring refer to the connected subensemble. Finally, to guarantee the exact reproducibility of the representative single-graph spatial maps presented in subsequent sections, the generator is initialized with a fixed seed. For statistical ensemble averaging, the seed varies across realizations to ensure independent sampling at each fixed $p$ (with the same 30 seeds $0\text{--}29$ reused across the $p$-grid as common random numbers).

\vspace{1em}
\textit{Unless stated otherwise, the following sections use $10 \times 10$ lattices.}

\subsection{Classical Network Analysis}

A standard method for investigating structural crossovers in networks involves analyzing the average shortest path length (averaged over all node pairs) as a function of the disorder parameter---in our case, the rewiring probability $p$ \cite{barthelemy}. For a more comprehensive analysis of network path-length crossovers and the broader small-world property, see \cite{newman, kleinberg}.

We plot this dependence for a $10 \times 10$ lattice across different scales. To isolate the rewiring-induced path-length crossover~\cite{watts1998} for this specific macroscopic metric, the strict BFS connectivity filter (Algorithm~\ref{alg:rewiring}) was relaxed: graphs were rewired in a single pass without the rejection step, and the average shortest-path length of each realization was computed over its largest connected component (which coincides with the full graph whenever the realization is connected). The goal of Fig.~\ref{fig:path_length_crossover} is to identify the crossover region in $p$ that will later be compared with spectral changes:
\begin{figure}[H]
\centering
\begin{subfigure}{0.49\linewidth}
    \includegraphics[width=1\linewidth]{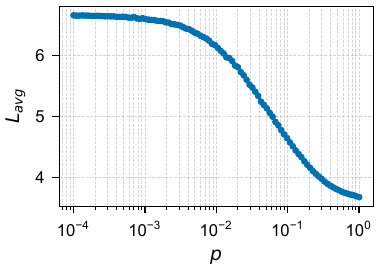}
    \caption{full scale}
\end{subfigure}
\hfill
\begin{subfigure}{0.49\linewidth}
    \includegraphics[width=1\linewidth]{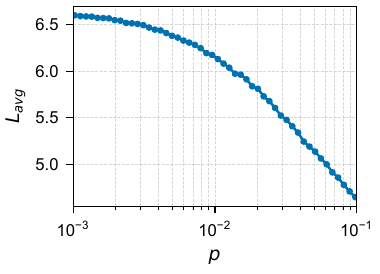}
    \caption{crossover region}
\end{subfigure}
\caption{Average shortest-path length versus rewiring probability $p$ (in log. scale) for a $10\times 10$ lattice, shown in two scalings. The smooth rewiring-induced path-length crossover identifies the range in which adding long-range links sharply reduces typical graph distances; no separate clustering-based small-world criterion is imposed.}
\label{fig:path_length_crossover}
\end{figure}
We observe a smooth path-length crossover over intermediate rewiring probabilities. The value $p=0.15$ used below is a representative intermediate-disorder working point, not a uniquely defined transition threshold.

\section{Mode Analysis for Disordered Lattices}
We now turn to the analysis of disordered lattices obtained via the rewiring model described above, where the network topology is parameterized by the lattice size and the rewiring probability $p \in [0, 1]$. Our goal  here is to understand how the spectral and spatial properties of the Liouvillian eigenmodes evolve as the network transitions from a regular lattice to a disordered graph.

\subsection{Spectral Analysis}

\begin{figure}[H]
\centerline{
\begin{subfigure}{0.32\linewidth}
    \includegraphics[width=1\linewidth]{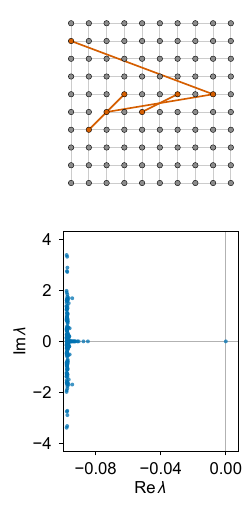}
    \caption{$p = 0.01$}
\end{subfigure}
\begin{subfigure}{0.32\linewidth}
    \includegraphics[width=1\linewidth]{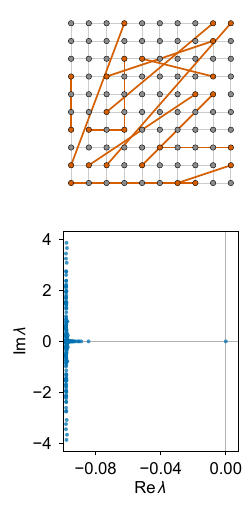}
    \caption{$p = 0.1$}
\end{subfigure}
\begin{subfigure}{0.32\linewidth}
    \includegraphics[width=1\linewidth]{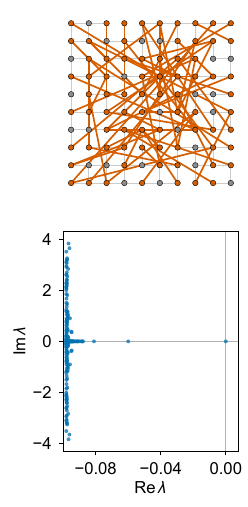}
    \caption{$p = 0.3$}
\end{subfigure}
}
\caption{Representative Liouvillian spectra for rewired $10\times 10$ lattices at increasing disorder levels ($p=0.01$, $p=0.1$, $p=0.3$). Top panels show the rewired $10\times 10$ lattices (with rewired links and their endpoint nodes highlighted in orange), and bottom panels show the corresponding Liouvillian eigenvalue spectra. At weak disorder ($p=0.01$) the spectrum retains the structured, near-degenerate branches inherited from the lattice symmetry; increasing the rewiring probability lifts these degeneracies and progressively smears the spectral branches. The eigenvalues closest to zero (rightmost points) correspond to the slowest relaxation modes.}
\label{fig:rewired_spectra}
\end{figure}

To establish a baseline for our spectral analysis, Fig.~\ref{fig:rewired_spectra} presents representative Liouvillian eigenvalue spectra across several orders of magnitude of the rewiring probability $p$. This progression illustrates how increasing topological disorder breaks the geometric symmetries of the lattice and modifies the spectral structure near the origin, which governs the long-time relaxation dynamics of the system.

\subsection{Analysis of Slow Modes}
We find that the first few modes, located closest to zero on the real axis, govern the system's long-term dynamics. Note that while these are conventionally the ``slowest'' decaying modes, they determine the convergence speed.

\begin{figure}[H]
\centering
\begin{subfigure}{0.48\linewidth}
    \includegraphics[width=1\linewidth]{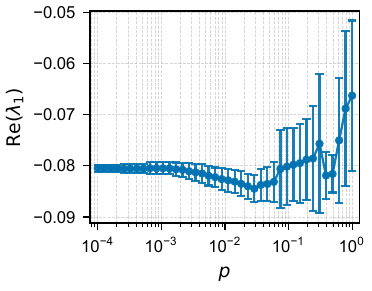}
    \caption{relaxation rate $\operatorname{Re}(\lambda_1)$}
\end{subfigure}
\begin{subfigure}{0.48\linewidth}
    \includegraphics[width=1\linewidth]{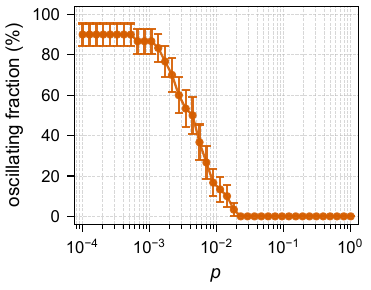}
    \caption{fraction of oscillating realizations}
\end{subfigure}

\vspace{1em}

\begin{subfigure}{0.48\linewidth}
    \includegraphics[width=1\linewidth]{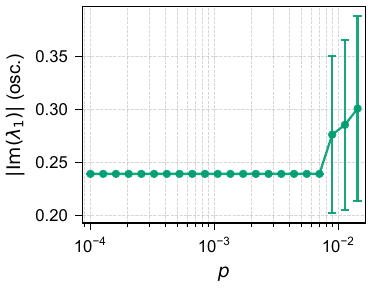}
    \caption{oscillation frequency $|\operatorname{Im}(\lambda_1)|$}
\end{subfigure}
\begin{subfigure}{0.48\linewidth}
    \includegraphics[width=1\linewidth]{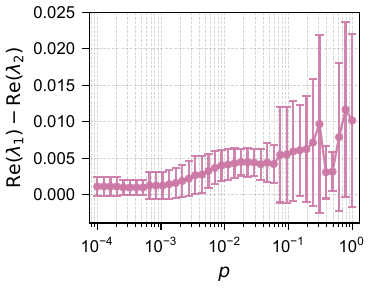}
    \caption{slow-mode separation $\operatorname{Re}(\lambda_1-\lambda_2)$}
\end{subfigure}

\caption{Statistics of the slowest non-trivial Liouvillian mode versus the rewiring probability $p$ (log scale) for a $10 \times 10$ lattice; for each realization the mode is identified by the largest $\operatorname{Re}\,\lambda$. \textbf{(a)} Mean relaxation rate $\operatorname{Re}(\lambda_1)$; the conventional Liouvillian relaxation gap is $-\operatorname{Re}(\lambda_1)$. \textbf{(b)} Fraction of realizations whose slowest mode is oscillating ($\operatorname{Im}\lambda_1 \neq 0$): this fraction falls below one half near $p\approx4\times10^{-3}$, and no oscillating slowest mode is observed in the sampled ensemble for $p\gtrsim2\times10^{-2}$ (the $90\%$ plateau at $p = 10^{-4}$ reflects $3/30$ common-seed realizations, seeds $0, 14, 16$, that already undergo one edge rewiring, compared with $100\%$ on the exact regular lattice $p = 0$). \textbf{(c)} Mean oscillation frequency $|\operatorname{Im}(\lambda_1)|$ over the oscillating subensemble; points are shown only when at least two oscillating realizations are available. \textbf{(d)} Separation between the two slowest \emph{distinct} relaxation rates, $\Delta = \operatorname{Re}(\lambda_1) - \operatorname{Re}(\lambda_2)$; individual-mode differences are not used when several modes share the same $\operatorname{Re}(\lambda)$. Error bars: $\pm 1$ standard deviation over 30 realizations in (a), (c), (d); binomial standard error in (b). Because $\Delta \ge 0$ is right-skewed, symmetric $\pm 1$ standard-deviation bars in (d) can extend below zero.}
\label{fig:modes_log_scale}
\end{figure}

To elucidate the system's response to disorder, for every realization we identify the slowest non-trivial mode $\lambda_1$ as the eigenvalue with the largest real part. Depending on the realization, this mode is either purely real or belongs to an oscillating complex-conjugate family ($\operatorname{Im}\lambda_1 \neq 0$) inherited from the relaxation-rate groups of the regular lattice. All statistics are collected over 30 independent graph realizations at each $p$ (reusing the fixed seed set $0\text{--}29$ across the $p$-grid); the resulting relaxation rate is shown in Fig.~\ref{fig:modes_log_scale}(a).\

For a detailed analysis across multiple orders of magnitude of $p$, Fig.~\ref{fig:modes_log_scale} presents the mean relaxation rate of the slowest mode, the fraction of realizations in which this mode oscillates, the oscillation frequency of that subensemble, and the separation $\Delta$ between the two slowest \emph{distinct} relaxation rates.

We observe the following. First, at very weak disorder, up to approximately $p=4\times10^{-3}$, the slowest mode is predominantly a member of the oscillating family inherited from the regular lattice ($|\operatorname{Im}\lambda_1| \approx 0.24$). Its fraction then decreases rapidly, and no oscillating slowest mode is observed in the sampled ensemble beyond approximately $2\times10^{-2}$ (panel~b). Second, the mean relaxation rate is \textbf{non-monotonic}: $|\operatorname{Re}(\lambda_1)|$ initially grows with disorder, corresponding to a mild ensemble-averaged \emph{acceleration}, and then decreases toward the random-graph limit, corresponding to a \textbf{slowing down} of the slowest mode. Individual configurations hosting significantly slower localized modes emerge with increasing probability and dominate the ensemble average, which is accompanied by the sharp growth of the realization-to-realization scatter visible in panel~(a).
Rather than constituting the ME itself---which strictly refers to the anomalous crossing of relaxation trajectories for specific initial states---this spectral phenomenon represents a \textbf{topology-induced slow-mode localization}. By structurally isolating the slowest relaxation channels, this topological transition geometrically assists in the preparation of initial states that bypass these slow channels, thereby facilitating what we term the \textbf{topologically assisted Quantum Mpemba effect}.

We confirmed the presence of a similar effect for different dimensions of the square lattice (not shown).

\subsection{Eigenvector Analysis}

\begin{figure}[H]
\centerline{
\begin{subfigure}{0.32\linewidth}
    \includegraphics[width=1\linewidth]{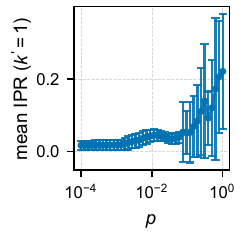}
    \caption{group $k'=1$}
\end{subfigure}
\begin{subfigure}{0.32\linewidth}
    \includegraphics[width=1\linewidth]{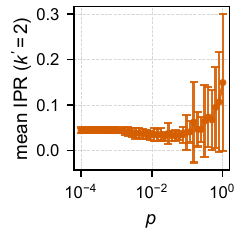}
    \caption{group $k'=2$}
\end{subfigure}
\begin{subfigure}{0.32\linewidth}
    \includegraphics[width=1\linewidth]{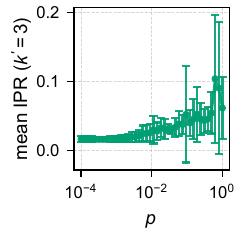}
    \caption{group $k'=3$}
\end{subfigure}
}
\caption{Dependence of the IPR, defined in Eq.~(\ref{eq:IPR}) with $d_i$ replacing $|(\operatorname{Mat} v_k)_{ii}|^2$, on the rewiring probability $p$ (log. scale) for the three slowest distinct relaxation-rate groups ($k'=1, 2, 3$) in a $10 \times 10$ lattice. Error bars: $\pm 1$ standard deviation over 30 network realizations (for these right-skewed distributions bounded by $\mathrm{IPR} \ge 1/N = 0.01$, symmetric $\pm 1\sigma$ bars can extend below $0.01$). All three groups become more localized with increasing disorder; the leading group shows the strongest growth --- from $\mathrm{IPR} \approx 0.018$ at $p = 10^{-4}$ (elevated above the exact $p = 0$ regular-lattice value $\mathrm{IPR} \approx 0.0137$ by the same $3/30$ rewired common-seed graphs as in Fig.~\ref{fig:modes_log_scale}(b)) to $\approx 0.22$ at $p=1$ --- while the subordinate groups localize more weakly.}
\label{fig:ipr_graphs}
\end{figure}

To quantify the spatial extent of the eigenmodes, let us consider the Inverse Participation Ratio (IPR)~\cite{farkas},
which characterizes the degree of population-sector localization of the eigenvectors. In the mode matrix $\operatorname{Mat}(v_k)$, we retain only the diagonal components, as we are concerned solely with populations. Throughout this section, ``localization'' therefore refers specifically to localization of this diagonal component; the off-diagonal coherence sector is not included in the IPR or community-overlap measures.
Within an exactly degenerate eigenspace individual eigenvectors are defined only up to a basis rotation, so all localization measures below are evaluated for the distinct relaxation-rate groups $k'$ introduced in Sec.~4: the diagonal weight of a group is computed from an orthonormal basis $\{q_k\}$ of the span of its eigenvectors, $d_i = \sum_k |(\operatorname{Mat} q_k)_{ii}|^2$, a quantity invariant under intra-group basis rotations that reduces to $|(\operatorname{Mat} v_k)_{ii}|^2$ for a non-degenerate mode.
We then calculate:
\begin{equation}
\mathrm{IPR}(k)=\frac{\sum_{i=1}^N |(\operatorname{Mat} v_k)_{ii}|^4}{\left(\sum_{i=1}^N |(\operatorname{Mat} v_k)_{ii}|^2\right)^2}
\label{eq:IPR}
\end{equation}
Here, the denominator serves as a normalization factor, ensuring that the IPR value ranges from $1/N$ (for a mode whose diagonal weight is uniformly distributed across all sites) to $1$ (for a mode whose diagonal weight is concentrated at a single site). Consequently, a decrease in this parameter corresponds to a greater delocalization of the mode. To quantitatively trace the structural evolution of the states, we plot the average IPR for the three slowest distinct relaxation-rate groups as a function of the rewiring probability $p$, as shown in Fig.~\ref{fig:ipr_graphs}.

It is worth noting the distinct behavior of the leading group in Fig.~\ref{fig:ipr_graphs}: across the crossover region its IPR exceeds that of the subordinate groups by up to a factor of two, and the steep growth of its localization occurs over the same broad rewiring range as the path-length crossover identified earlier.

\subsection{Community Structure Analysis}
We now establish a complementary, community-based measure of mode localization.
The internal structure of each generated network is identified using the \textbf{Louvain method}, a popular and efficient algorithm \cite{blondel}. It iteratively optimizes the modularity metric by grouping nodes to maximize the density of edges within communities and minimize edges between them. This results in a partition of all $N$ nodes into $N_C$ non-overlapping communities $C_1, C_2, \ldots, C_{N_C}$.

For each Liouvillian eigenmode, we measure its concentration within the identified communities by introducing the \textbf{Overlap coefficient}.
As established previously, the physical meaning of population distribution is carried by the diagonal of the reconstructed mode matrix $\operatorname{Mat}(v_k)$. We define the ``mass'' of the mode at site $i$ as $|\operatorname{Mat}(v_k)_{ii}|^2$.
The total diagonal ``mass'' of the mode, which serves as the normalization denominator in Eq.~(\ref{eq:over_lap}), is:
\begin{equation}
\operatorname{TotalMass}(k)=\sum_{i=1}^N|\operatorname{Mat}(v_k)_{ii}|^2
\label{eq:total_mass}
\end{equation}

\begin{figure}[H]
\centerline{
\begin{subfigure}{0.32\linewidth}
    \includegraphics[width=1\linewidth]{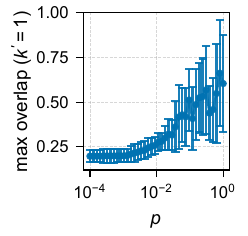}
    \caption{group $k'=1$}
\end{subfigure}
\begin{subfigure}{0.32\linewidth}
    \includegraphics[width=1\linewidth]{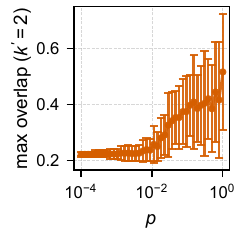}
    \caption{group $k'=2$}
\end{subfigure}
\begin{subfigure}{0.32\linewidth}
    \includegraphics[width=1\linewidth]{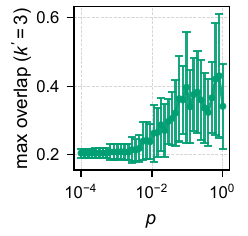}
    \caption{group $k'=3$}
\end{subfigure}
}
\caption{Dependence of the maximum community Overlap coefficient, defined in Eq.~(\ref{eq:over_lap}), on the rewiring probability $p$ for the three slowest distinct relaxation-rate groups ($k'=1, 2, 3$) in a $10 \times 10$ lattice. Error bars: $\pm 1$ standard deviation over 30 network realizations. The overlap of all three groups grows across the rewiring-induced crossover; the leading group ($k'=1$) reaches the highest confinement (${\approx}0.6$), highlighting its structural localization within specific network communities.}
\label{fig:community_overlap}
\end{figure}

The Overlap of mode $k$ with community $C_m$ is defined as the fraction of its total mass located within that community:
\begin{equation}
\operatorname{Overlap}(k, C_m)=\frac{\sum_{i \in C_m}|\operatorname{Mat}(v_k)_{ii}|^2}{\operatorname{TotalMass}(k)} \ \ \in [0,1]
\label{eq:over_lap}
\end{equation}
\begin{itemize}
    \item If $\max(\operatorname{Overlap}(k)) \approx 1$, the mode is almost entirely contained within a single community. \textbf{It is structurally localized.}
    \item If $\max(\operatorname{Overlap}(k))$ is small (e.g., close to $1/N_C$, where $N_C$ is the number of communities), the mode is distributed across the entire network.
\end{itemize}
To observe the evolution of this structural localization, we calculate the maximum Overlap for the three slowest distinct relaxation-rate groups (using the invariant group weight $d_i$ in place of $|\operatorname{Mat}(v_k)_{ii}|^2$ for exactly degenerate eigenspaces) across different rewiring probabilities $p$. The Louvain partitions are computed with a fixed random seed for reproducibility. The statistically averaged results are presented in Fig.~\ref{fig:community_overlap}.

As depicted in Fig.~\ref{fig:community_overlap}, for the regular lattice structure ($p \to 0$), the slow-mode groups are distributed across several symmetry-related regions, and the community overlap is small (${\approx}0.2$). During the crossover, the network locally ``breaks down'' and connects to distant nodes while retaining local density inherited from the lattice, and the overlap of all three groups grows through the path-length crossover. For the subordinate groups ($k'=2, 3$) the growth is moderate, and only the third group hints at a decline as $p \to 1$, within the realization scatter.\

The leading group, however, stands out, indicating the re-emergence of the previously observed \textbf{topology-induced slow-mode localization}.\\
Its overlap grows monotonically and then reaches a plateau (${\approx}0.6$). Rather than being a strictly quantum anomaly, this behavior represents a fundamental feature of the Liouvillian dynamics in the present dephasing quantum-walk model, sharing structural similarities with the localization of slow relaxation modes in classical diffusion on heterogeneous networks~\cite{Hata2017,Mulken2011}. As $p$ increases, particular network regions support increasingly concentrated slow-mode weight, and the modes associated with these regions become the slowest decay channels of the system.

The observed population-sector localization of the slowest mode motivates an examination of its role in the relaxation dynamics. According to the theory of the spectral Mpemba effect, a condition for accelerated relaxation is the ability to prepare an initial state that weakly excites (or ``darkens'') the slowest mode while strongly interacting with faster modes.\\

For delocalized modes (as in a regular lattice), such ``darkening'' generally requires interference tuning of amplitudes across the network. In disordered networks, the population-sector concentration of mode $v_1$ motivates a \textbf{spectrally informed spatial construction of excitation}, whereas in general non-Hermitian Liouvillians local excitability is governed by the left eigenvectors. We therefore \textbf{shift from analyzing the internal right-mode structure to directly calculating the response to local perturbations}. (As shown in Sec.~\ref{sec:classical_analysis} and Appendix~\ref{app:classical_derivations}, for the complex-symmetric generator $L^\top = L$ of Eq.~(\ref{eq:L}), isolated non-degenerate modes satisfy $B(k,i) = K_k |\operatorname{Mat}(v_k)_{ii}|^2$, where the site-independent Petermann factor $K_k \ge 1$ cancels in the single-mode ratio of Eq.~(\ref{eq:heuristic_score}) while setting the relative inter-mode amplitude scale across Figs.~\ref{fig:excib_maps_represent}--\ref{fig:step1}; left and right eigenvectors remain essential in degenerate or near-exceptional-point subspaces and for asymmetric generators $L^\top \neq L$.)

\subsection{Mode-Resolved State Brightness}
Let us now establish the notion of mode brightness. The brightness of a mode $v_k$ is not determined by the mode alone; it is a \textbf{relational property} that characterizes the coupling of the mode to a specific class of initial states (or perturbations).

Since we work with the system's initial states, we select the class of fully \textbf{localized pure states} $\rho_i(0)=|i\rangle\langle i|$, where $i\in \{1, \dots, N\}$, as the fundamental basis of perturbations.
\\
We then define \textbf{local excitability} $B(k, i)$ for a specific node $i$:
\begin{equation}
    B(k, i) \equiv \lVert c_k(\rho_i)v_k\rVert_2^2 = |c_k(\rho_i)|^2 = \left| \frac{\langle\langle\sigma_k | \rho_i(0) - \rho^{(S)}\rangle\rangle}{\langle\langle\sigma_k | \rho_k\rangle\rangle} \right|^2
    \label{local_excitability}
\end{equation}
for an isolated non-degenerate mode, based on Eq. (\ref{eq:c_k}); the second equality follows from $\lVert v_k\rVert_2=1$.\\
Since for $k > 0$ the left eigenvector $\langle\langle\sigma_k|$ is orthogonal to the right stationary state eigenvector $\ketket{\rho^{(S)}}$ (i.e., $\langle\langle\sigma_k|\rho_0\rangle\rangle=0$), the formula for non-trivial modes simplifies to:
    \begin{equation}
    B(k, i) = \left| \frac{\langle\langle\sigma_k | \rho_i(0)\rangle\rangle}{\langle\langle\sigma_k | \rho_k\rangle\rangle} \right|^2, \quad \text{for } k > 0
    \label{eq:B_k_i}
    \end{equation}

We define ``dark'' and ``bright'' modes as follows:
\begin{itemize}
    \item A mode $v_k$ is termed \textbf{globally bright} if its local excitability $B(k, i)$ is significant for the majority of sites $i$.
    \item A mode $v_k$ is termed \textbf{geometrically dark} if its local excitability $B(k, i)$ is significant only for a small subset of sites and negligible for all others.
\end{itemize}

The previous results motivate a mode-resolved examination of local excitability. We do not infer that the faster modes are globally bright: the maps below show spatially concentrated, mode-dependent profiles for all three slow modes. For the state-engineering algorithm, the required property is the pronounced contrast between bright and dark sites in the directly calculated map $B(1,i)$ of the fundamental mode.

We illustrate these mode-resolved excitability profiles for a representative graph.

\subsection{Visualization of Excitability Maps}
For the subsequent spatial visualization, we fix the rewiring probability at $p=0.15$ as a representative intermediate-disorder value. This choice is not presented as a uniquely defined transition point; it provides a common working topology on which the slow-mode separation, population-sector localization, and local excitability can be examined together.\

\begin{figure}[htbp]
    \centerline{\includegraphics[width=\linewidth]{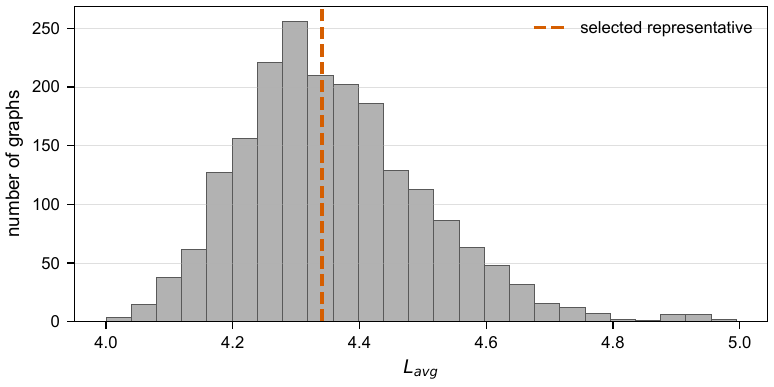}}
    \caption{Statistical distribution of the average shortest path length ($L_{avg}$) used to select a representative network topology at a fixed $p=0.15$. The horizontal axis represents the topological metric $L_{avg}$, the vertical axis displays the frequency of occurrences across an ensemble of randomly generated graph realizations ($N_{\mathrm{ens}} = 2000$). The orange dashed vertical line marks the median of the distribution. Selecting the network realization closest to this median ensures that the subsequent spatial excitability analysis (Fig.~\ref{fig:excib_maps_represent}) is performed on a typical architecture, thereby avoiding statistically anomalous configurations.}
    \label{fig:lavg_selection}
\end{figure}

\begin{figure}[htbp]
    \centerline{\includegraphics[width=\linewidth]{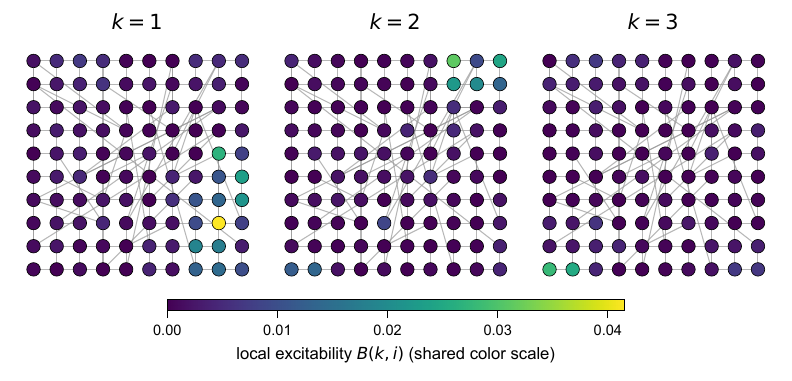}}
    \caption{Spatial maps of local excitability $B(k, i)$ (Eq.~\ref{eq:B_k_i}) for the first three non-trivial relaxation modes ($k=1, 2, 3$) on a rewired $10 \times 10$ lattice ($p = 0.15$). Each lattice node represents a waveguide site. All three panels share a common color scale to enable direct quantitative comparison across modes: bright (yellow/green) nodes strongly couple to the respective mode upon local single-photon injection, whereas dark (purple/black) nodes are effectively decoupled from the mode.}
    \label{fig:excib_maps_represent}
\end{figure}

To visualize the spatial structure, we construct a local excitability map by calculating the value $B(k, i)$ for each site $i$ according to Eq.~(\ref{local_excitability}). Since the specific network topology is random for a fixed rewiring probability $p$, we generate a statistical ensemble of graph realizations. From this set, a ``typical representative'' is selected. As the selection criterion, we use the median average shortest path length $L_{avg}$ of the ensemble (Fig.~\ref{fig:lavg_selection}). This specific metric is chosen not because of any \textit{a priori} correlation with quantum relaxation dynamics, but because it is a fundamental macroscopic descriptor of networks. By targeting the $L_{avg}$, we ensure that the selected graph possesses a generic, statistically representative topology (Fig.~\ref{fig:excib_maps_represent}).


\section{Heuristic Algorithm for Generating Initial States with a Pronounced Mpemba Effect}

As established in the previous section, topological disorder can induce a pronounced population-sector localization of the slowest relaxation mode ($k=1$). For the selected network, the independently calculated excitability map $B(1,i)$ exhibits a small bright region and an extended dark background. This mode-resolved spatial contrast makes it possible to construct initial states with tailored relaxation rates using a spectrally informed spatial approach.

In this section, we propose a deterministic heuristic algorithm that leverages the local excitability map $B(1,i)$ to construct a pair of diagonal (incoherent) initial density matrices exhibiting a pronounced Quantum Mpemba Effect. We present this algorithm as a proof-of-concept demonstration. Rather than seeking the exact mathematical cancellation of the slowest mode projection ($c_1 \equiv 0$, which defines the strict `Strong Mpemba' condition), our objective is to engineer a robust, physically observable and statistically exceptional effect. For illustrative purposes and computational efficiency in extensive ensemble benchmarks, all algorithmic steps and benchmarks are presented for a selected representative $6 \times 6$ network at a rewiring probability $p=0.15$; the linear dimension of the Liouvillian matrix scales as $N^2$.

To examine the Mpemba effect, we refer to the state that is initially further from equilibrium as `hot', since it relaxes more quickly, and to the state that is initially closer to equilibrium but relaxes more slowly as `cold'.

\subsection{Step 1: Spectral analysis}
\begin{figure}[H]
    \centering
    \includegraphics[width=\linewidth]{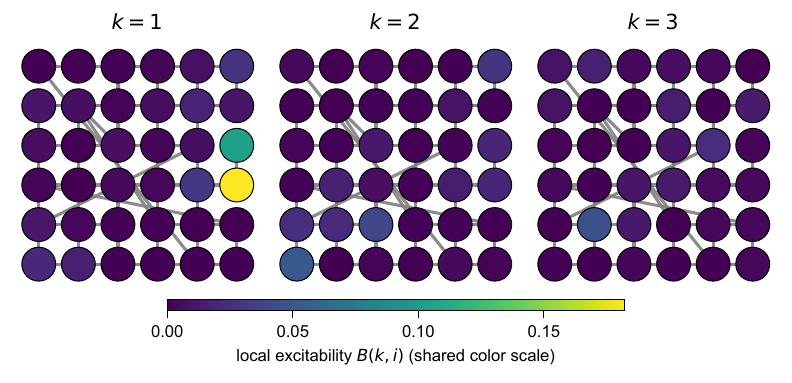}
    \caption{Spatial maps of local excitability $B(k, i)$ for the first three non-trivial relaxation modes on the selected $6 \times 6$ test lattice ($p = 0.15$). The color mapping and node representation conventions strictly follow those detailed in Fig.~\ref{fig:excib_maps_represent}. All three modes exhibit spatially nonuniform excitability profiles; the state-engineering algorithm uses only the directly calculated contrast of the fundamental-mode map $B(1,i)$.}
    \label{fig:step1}
\end{figure}
The foundation of our algorithm is the spatial inhomogeneity of the system's response to local injection. As derived in Eq.~(\ref{local_excitability}), the excitability metric $B(k,i)$ translates the abstract bi-orthogonal eigenvectors into a physical map, revealing how strongly a single photon injected at site $i$ will excite the $k$-th relaxation channel.

Figure~\ref{fig:step1} illustrates these spatial excitability profiles. All three modes exhibit mode-dependent spatial concentration. For the fundamental mode ($k=1$), a small set of strongly coupled bright sites is separated from a broad background of weakly coupled dark sites. Our state-engineering protocol relies exclusively on this directly calculated excitability map.

\subsection{Step 2: Selection of the hot state (Dark node)}
To construct the `hot' state, we find the darkest node on the map (the node that least excites the first, slowest mode) and inject a photon into this node (Fig.~\ref{fig:step_hot_cold_selection}(a)). The density matrix of the `hot' state is a matrix with a single unit on the diagonal and all other elements equal to zero.

\subsection{Step 3: Selection of the cold state (Mix of bright nodes)}

To construct the `cold' state, we select an integer $M$ ($2 \le M \le n^2/2$) and build a phase-compatible set $S_M$ of $M$ bright nodes. Starting from the node with the largest $|c_1(j)|$, nodes are added greedily: at each step we choose the node that maximizes the modulus of the accumulated coefficient $|\sum_{j\in S_M}c_1(j)|$. The `cold' state is then formed as an incoherent, equally weighted statistical mixture,
\begin{equation}
    \rho_{\mathrm{cold}}(S_M)=\frac{1}{M}\sum_{j\in S_M}|j\rangle\langle j|,
    \qquad
    c_1^{\mathrm{cold}}(S_M)=\frac{1}{M}\sum_{j\in S_M}c_1(j).
    \label{eq:cold_state_selection}
\end{equation}
Thus, the selection uses the complex coefficients themselves rather than only the individual intensities $B(1,j)=|c_1(j)|^2$ and explicitly accounts for destructive sign or phase cancellation.

\begin{figure}[H]
\centering
\begin{subfigure}[t]{0.48\linewidth}
    \centering
    \includegraphics[width=\linewidth]{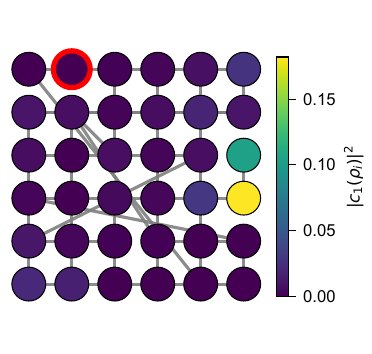}
    \caption{``Hot'' state (Darkest node)}
\end{subfigure}
\hfill
\begin{subfigure}[t]{0.48\linewidth}
    \centering
    \includegraphics[width=\linewidth]{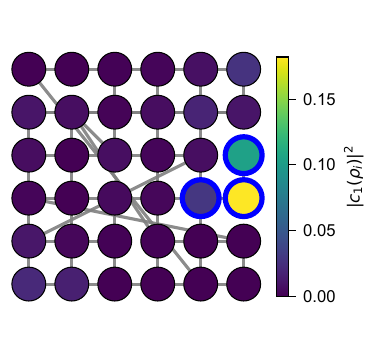}
    \caption{``Cold'' state ($M=3$ phase-compatible bright nodes)}
\end{subfigure}
\caption{Deterministic selection of the Mpemba pair based on the $k=1$ excitability map from Fig.~\ref{fig:step1}. \textbf{(a)} The localized ``hot'' state is placed at the darkest node (red outline), minimizing its interaction with the slow mode. \textbf{(b)} The mixed ``cold'' state is distributed across the phase-compatible set of $M=3$ bright nodes (blue outlines) selected by Eq.~(\ref{eq:cold_state_selection}); for this network the phase-aware rule retains the same three-node control state.}
\label{fig:step_hot_cold_selection}
\end{figure}

To determine the optimal number of bright nodes $M$, we evaluate the candidate mixtures using a heuristic objective function:
\begin{equation}
    \operatorname{Score}(S_M) = \abs{\frac{c_1^{\mathrm{cold}}(S_M)}{c_1^{\mathrm{hot}}}}^2\cdot\abs{D_{\mathrm{hot}}-D_{\mathrm{cold}}(S_M)}.
    \label{eq:heuristic_score}
\end{equation}
This scoring formula acts as a balance between two fundamental requirements for a macroscopic QME. The first multiplier (the ratio of squared projections) enforces the spectral condition: the `cold' state must strongly excite the slowest relaxation channel, while the `hot' state remains essentially `dark' to it. The second multiplier acts as a crucial geometric regularizer. It ensures that the selected states start sufficiently far apart in relative entropy ($\Delta D(0) > 0$), preventing the algorithm from converging to trivially close states that would yield physically meaningless, instantaneous micro-crossings (Fig.~\ref{fig:step_hot_cold_selection}(b)).

\subsection{Monte Carlo Benchmark and Applicability Limits}
Defining a universal, cross-system metric for the `strength' of the QME remains a non-trivial challenge in open quantum systems, since absolute trajectory crossing times ($t^*$) are highly sensitive to the initial distance gap between states. Since evaluating absolute optimality is hindered by this dependence, we assess the efficacy of the proposed deterministic algorithm by benchmarking it against a random Monte Carlo search within the fixed $6 \times 6$ network topology.

To ensure a physically meaningful comparison, we generated an ensemble of random pairs of diagonal density matrices whose population vectors were sampled from a uniform Dirichlet distribution, $\boldsymbol{\pi} \sim \mathrm{Dirichlet}(1, \dots, 1)$, ensuring unbiased coverage of the probability simplex (at $N = 36$ this uniform prior concentrates in the interior of the simplex, i.e., delocalized mixtures with mean distance $\mathbb{E}[D] \approx 0.41$, rather than sparse few-site states). To discard trivial micro-crossings between states starting infinitesimally close, we applied a gap filter: the initial relative-entropy gap of a pair was required to be at least 10\% of the gap engineered by our algorithm, yielding an ensemble of $N_{\mathrm{adm}}=30\,000$ admissible pairs. For each pair, $D(t)$ was evaluated on $t\in[0,200]$ with step $\Delta t=0.5$, and the first crossing time $t^*$ was obtained by linear interpolation at the first sign change of $D_{\mathrm{cold}}(t)-D_{\mathrm{hot}}(t)$; unresolved crossings beyond $t=160$ were omitted.

\begin{figure}[H]
    \centering
    \includegraphics[width=0.9\linewidth]{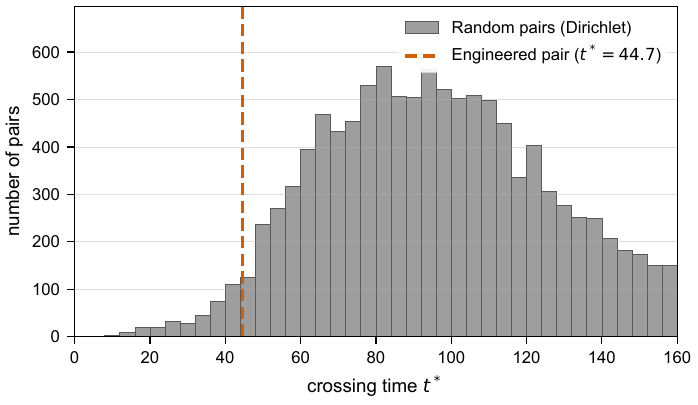}
    \caption{Statistical validation of the deterministic algorithm. The histogram shows the distribution of crossing times $t^*$ for an ensemble of $N_{\mathrm{adm}}=30\,000$ admissible random pairs (Dirichlet-sampled diagonal states) on the $6 \times 6$ network ($p=0.15$). The vertical dashed line marks the crossing time ($t^* = 44.7$) of the deterministically engineered pair from Fig.~\ref{fig:step_hot_cold_selection}: only $1.2\%$ of the admissible pairs cross faster. Crossings beyond $t \approx 160$, where both trajectories have relaxed to within the numerical resolution of equilibrium, are not physically resolved and are omitted.}
    \label{fig:algorithm_test}
\end{figure}

As illustrated in Fig.~\ref{fig:algorithm_test}, we find that the deterministically engineered pair significantly outperforms the random search: $N_{\mathrm{fast}}/N_{\mathrm{adm}}\approx1.2\%$ of the admissible random pairs achieve a faster crossing. To characterize the strength of the effect beyond the crossing time, we also evaluated, for the same ensemble, the maximal subsequent advantage $\Delta D_{\max} \equiv \max_t\,[D_{\mathrm{cold}}(t) - D_{\mathrm{hot}}(t)]$. The engineered pair crosses late in the relaxation, at $D(t^*) \approx 3.6\times10^{-3}$, and reaches $\Delta D_{\max} \approx 2.4\times10^{-4}$; these absolute values are necessarily small, since by the crossing time both trajectories are already close to equilibrium. Relative to the ensemble, however, the advantage is exceptional: only $0.14\%$ of the admissible random pairs achieve a larger $\Delta D_{\max}$ (the 99.86th percentile), while the median ensemble advantage lies at the numerical noise floor ($\sim 10^{-15}$), i.e., a typical admissible pair never overtakes at all.

Finally, we note the physical limits of applicability for the proposed proof-of-concept heuristic. The current algorithm relies exclusively on the spatial excitability structure of the single fundamental mode $v_1$. Consequently, its validity is contingent upon the network possessing a strongly concentrated fundamental-mode excitability profile and a distinct eigenvalue gap separating this mode from the rest of the spectrum. In arbitrary random ensembles, topological fluctuations can lead to quasi-degeneracies ($\lambda_1 \approx \lambda_2$) or delocalization of the fundamental-mode excitability, which would necessitate accounting for higher-order relaxation channels. The generalization of this mode-resolved spatial approach to multi-mode heuristics across broad topological ensembles remains a subject for future investigation.

\section{Classical Limit and Quantum-to-Classical Crossover}\label{sec:classical_analysis}

Because the waveguide network of Sec.~2 combines coherent tight-binding hopping with local pure dephasing (Eq.~(\ref{eq:lindblad_elements})), a central question is which findings of Secs.~4--8 survive in classical incoherent transport on the same graphs and which depend on phase coherence. Answering this requires distinguishing two classical counterparts: a coherent classical waveguide array with stochastic phase noise, and an incoherent continuous-time Markov walk emerging at strong dephasing. Below we establish both limits (with derivations collected in Appendix~\ref{app:classical_derivations}), map the crossover connecting our working point $\gamma/J = 0.2$ to classical diffusion, and benchmark our three main results---the engineered disordered-network pair (Sec.~8), the regular-lattice crossing (Sec.~5), and the disordered $10\times 10$ ensemble (Sec.~7)---against classical dynamics on identical topologies.

\subsection{Classical Counterparts and Structural Identities}\label{sec:classical_counterparts}

Consider first a classical linear array of $N$ evanescently coupled single-mode optical waveguides~\cite{Christodoulides2003,tang2018} with normalized field amplitudes $\alpha_k(t)$ satisfying $\sum_{k=1}^N |\alpha_k(0)|^2 = 1$, where $t$ represents propagation distance. Under independent real white-noise propagation-constant fluctuations $\xi_k(t)$ in the Stratonovich sense (cf.\ the Haken--Strobl model~\cite{Haken1973}), the paraxial coupled-mode equations read
\begin{equation}
i\frac{d\alpha_k}{dt} = -J\sum_{m=1}^{N}\tau_{k,m}\alpha_m + \xi_k(t)\alpha_k,
\qquad
\overline{\xi_k(t)} = 0,
\quad
\overline{\xi_k(t)\xi_l(t')} = \gamma\,\delta_{k,l}\,\delta(t-t').
\label{eq:classical_waveguide_sde}
\end{equation}
As proved in Appendix~\ref{app:waveguide_iso}, each noise realization conserves total optical power identically, and the ensemble-averaged spatial coherence matrix $\mathcal{C}_{k,l}(t) \equiv \overline{\alpha_k(t)\alpha_l^*(t)}$ obeys Eq.~(\ref{eq:lindblad_elements}) term-for-term for every $\gamma/J \ge 0$ and any graph $\tau$. A direct split-step Monte Carlo simulation of Eq.~(\ref{eq:classical_waveguide_sde}) over $40\,000$ realizations on a dimer at $\gamma/J = 0.2$ confirms this equivalence, matching the exact Lindblad solution within $\max|\mathcal{C} - \hat{\rho}| = 1.81\times 10^{-3}$ across $t \in [1, 5]$. In the Heisenberg picture, the normalized one-body correlation matrix $\langle\hat{a}_l^\dagger\hat{a}_k\rangle/\sum_m\langle\hat{a}_m^\dagger\hat{a}_m\rangle$ of any multi-photon bosonic state evolving under Eq.~(\ref{eq:lindblad_op}) satisfies the exact same equation. Within the single-photon subspace, all coherence effects analyzed below are therefore wave-coherent phenomena equally accessible to classical light in phase-noisy waveguide arrays~\cite{Longhi2024,Bromberg2009}, where controllable dephasing has been demonstrated on integrated photonic platforms~\cite{Biggerstaff2016,Harris2017}. Genuinely non-classical photonic Mpemba effects beyond classical wave optics require multi-photon correlations or non-classical photon statistics~\cite{Longhi2024bosonic,Bromberg2009}.

By contrast, classical \emph{incoherent} particle transport cannot be obtained by setting $J = 0$ or discarding off-diagonal coherences prematurely, because doing so freezes all site populations ($\dot{\rho}_{k,k} = 0$) and destroys uniqueness of equilibrium~\cite{Whitfield2010,Bressanini2022}. Instead, in the strong-dephasing regime $\gamma \gg 2J\|\tau\|_2$ (conservatively $\gamma \gg 2J z_{\max}$, where $z_i = \sum_{j=1}^N \tau_{ij}$ is the degree of node $i$ and $z_{\max} = \max_i z_i$), initial coherences decay over a fast boundary layer $t \sim \gamma^{-1}$. Beyond this layer, off-diagonal elements become adiabatically slaved to nearest-neighbor population differences, $\rho_{k,l} \simeq (iJ/\gamma)\tau_{k,l}(P_l - P_k)$ for $k \neq l$ with $P_k \equiv \rho_{k,k}$~\cite{Haken1973,Esposito2005,Wu2012,Longhi2024}. Schur-complement reduction (Appendix~\ref{app:schur}) then yields the autonomous classical Markov walk for the population vector $\mathbf{P}^{\mathrm{cl}}(t)$ initialized at $\mathbf{P}^{\mathrm{cl}}(0) = \operatorname{diag}(\hat{\rho}(0))$:
\begin{equation}
\frac{d\mathbf{P}^{\mathrm{cl}}}{dt} = \mathsf{G}_{\mathrm{cl}}\mathbf{P}^{\mathrm{cl}} = -\kappa\,\mathsf{L}_G\mathbf{P}^{\mathrm{cl}},
\qquad
\kappa = \frac{2J^2}{\gamma},
\qquad
\mathsf{L}_G = Z - \tau,
\label{eq:classical_markov}
\end{equation}
where $Z = \operatorname{diag}(z_1,\dots,z_N)$ is the degree matrix and $\mathsf{L}_G$ is the symmetric combinatorial graph Laplacian~\cite{fiedler1973,McGraw2008} (for broader spectral graph theory formulated primarily with the normalized Laplacian, see Ref.~\cite{Chung1997}). Because uniform hopping $J$ and uniform local dephasing $\gamma$ generate equal forward and backward edge rates $\kappa = 2J^2/\gamma$~\cite{Longhi2024,Liang2025}, the generator is strictly the combinatorial Laplacian $\mathsf{L}_G$ and preserves detailed balance with respect to the uniform equilibrium $\mathbf{P}^{(S)} = \frac{1}{N}(1,\dots,1)^\top$ even on degree-heterogeneous rewired graphs.

On a connected graph, $\mathsf{L}_G$ has real eigenvalues $0 = \mu_0 < \mu_1 \le \dots \le \mu_{N-1} \le 2z_{\max}$ and real orthonormal eigenvectors $\boldsymbol{\varphi}_a$. Here $\mu_1$ is the algebraic connectivity, $\boldsymbol{\varphi}_1$ is the Fiedler vector, $t_{\mathrm{cl}} = (\kappa\mu_1)^{-1}$ is the classical relaxation timescale, and $B_{\mathrm{cl}}(a,i) = |\varphi_a(i)|^2$ is the classical local excitability of an isolated mode (replaced inside a degenerate slow sector by $B_{\mathrm{slow}}^{\mathrm{cl}}(i) = (\Pi_{\mathrm{slow}}^{\mathrm{cl}})_{ii}$). Because sending $\gamma \to \infty$ at fixed $t$ freezes transport via the quantum Zeno effect ($\kappa \to 0$), comparing trajectories across $\gamma$ requires the dimensionless diffusive slow time
\begin{equation}
s \equiv \kappa t = \frac{2J^2}{\gamma}t,
\qquad
\frac{d\mathbf{P}^{\mathrm{cl}}}{ds} = -\mathsf{L}_G\mathbf{P}^{\mathrm{cl}},
\label{eq:slow_time}
\end{equation}
which is independent of both $J$ and $\gamma$. Along $\mathbf{P}^{\mathrm{cl}}(t)$, Eq.~(\ref{eq:metric}) reduces to the classical Kullback--Leibler divergence $D_{\mathrm{cl}}(\mathbf{P}^{\mathrm{cl}}) = \log N - H_{\mathrm{Sh}}(\mathbf{P}^{\mathrm{cl}})$ with Shannon entropy $H_{\mathrm{Sh}}(\mathbf{P}) = -\sum_{i=1}^N P_i\log P_i$, governed by the Markovian spectral Mpemba mechanism~\cite{Lu2017,Klich2019,Bechhoefer2021,Teza2026}. At our working point $J = 1/2$, $\gamma = 0.1$ ($\gamma/J = 0.2$), we have $2J\|\tau\|_2/\gamma \gtrsim 20 \gg 1$. Consequently, Eq.~(\ref{eq:classical_markov}) is \emph{not} an approximation at $\gamma/J = 0.2$, but serves as the exact incoherent limiting reference on the identical graph topology.

Three exact structural identities of the Liouvillian $\mathcal{L} = \mathcal{L}_{\mathrm{coh}} + \mathcal{L}_D$ organize the crossover (Appendices~\ref{app:symmetry_asymptotics} and~\ref{app:entropy_fastlayer}). First, writing the vectorized matrix Eq.~(\ref{eq:L}) as $L = L_{\mathrm{coh}} + L_D$ with $L_D = -\gamma\mathcal{Q}$ and orthogonal diagonal/off-diagonal projectors $\mathcal{P}$ and $\mathcal{Q} = I_{N^2} - \mathcal{P}$, every normalized eigenmode ($\|v_k\|_2 = 1$) obeys
\begin{equation}
\operatorname{Re}\lambda_k = -\gamma\|\mathcal{Q}v_k\|_2^2 \in [-\gamma, 0],
\qquad
\frac{1}{N^2-1}\sum_{k=1}^{N^2-1}|\operatorname{Re}\lambda_k| = \frac{N}{N+1}\gamma.
\label{eq:rate_ceiling}
\end{equation}
No non-stationary mode can decay faster than $\gamma$, and each decay rate equals $\gamma$ times the mode's squared coherence norm.

Second, because $\tau^\top = \tau$, the matrix $L$ is complex symmetric ($L^\top = L$) yet non-normal ($LL^\dagger \neq L^\dagger L$) whenever $J,\gamma > 0$~\cite{minganti2018,gyamfi2020,Longhi2025e}. For any isolated simple eigenmode, transposing $Lv_k = \lambda_k v_k$ identifies the left eigenvector as $w_k = v_k^*$ up to a scalar, reducing the local excitability Eq.~(\ref{eq:B_k_i}) to
\begin{equation}
B(k, i) = K_k\,|\operatorname{Mat}(v_k)_{ii}|^2,
\qquad
K_k \equiv \frac{\|v_k\|_2^2 \|w_k\|_2^2}{|w_k^\dagger v_k|^2} = \frac{1}{|v_k^\top v_k|^2} \ge 1,
\label{eq:petermann_excitability}
\end{equation}
where $K_k$ is the Petermann non-normality factor~\cite{Petermann1979,Wiersig2023}. For an isolated mode on an undirected graph, $B(k,i)$ is therefore proportional to $|\operatorname{Mat}(v_k)_{ii}|^2$ with a site-independent factor $K_k$ that approaches $1$ in both the unitary ($\gamma \to 0$) and classical Markov ($\gamma \to \infty$) limits and diverges at an exceptional point ($v_k^\top v_k = 0$). While $K_1$ cancels identically in the single-mode ratio of Eq.~(\ref{eq:heuristic_score}), the mode-dependent factors $K_k$ set the absolute inter-mode excitability scale across Figs.~\ref{fig:excib_maps_represent}--\ref{fig:step1}; left and right eigenvectors differ in spatial profile only inside degenerate or near-exceptional-point subspaces (via the oblique projector $\Pi_\lambda = V(V^\top V)^{-1}V^\top$) or for non-symmetric generators ($L^\top \neq L$). When $\lambda_k$ is simple and real, choosing Hermitian $\operatorname{Mat}(v_k)$ makes $c_k(|i\rangle\langle i|)$ strictly real (Appendix~\ref{app:symmetry_asymptotics}), so the phase-compatibility rule of Sec.~8.3 reduces to sign compatibility.

Third, denoting complete site-basis dephasing by $\mathcal{D}_{\mathrm{diag}}(\hat{\rho}) = \operatorname{diag}(\mathbf{P})$ and the quantum relative entropy by $S_{\mathrm{rel}}(\hat{\rho}\|\hat{\eta}) = \operatorname{Tr}\{\hat{\rho}(\log\hat{\rho} - \log\hat{\eta})\}$, Eq.~(\ref{eq:metric}) decomposes identically into population and coherence terms~\cite{Baumgratz2014,vedral2002}:
\begin{align}
D(\hat{\rho}) &= D_{\mathrm{pop}}(\mathbf{P}) + C_{\mathrm{coh}}(\hat{\rho}), \nonumber \\
C_{\mathrm{coh}}(\hat{\rho}) &\equiv S_{\mathrm{rel}}\bigl(\hat{\rho}\,\|\,\mathcal{D}_{\mathrm{diag}}(\hat{\rho})\bigr) = H_{\mathrm{Sh}}(\mathbf{P}) - S_{\mathrm{vN}}(\hat{\rho}) \ge 0,
\label{eq:entropy_split}
\end{align}
where $D_{\mathrm{pop}}(\mathbf{P}) = \log N - H_{\mathrm{Sh}}(\mathbf{P})$ and $S_{\mathrm{vN}}(\hat{\rho}) = -\operatorname{Tr}(\hat{\rho}\log\hat{\rho})$. Along any full-rank trajectory of Eq.~(\ref{eq:lindblad_op}), Spohn's entropy-production rate~\cite{Spohn1978} obeys
\begin{equation}
\frac{dD(\hat{\rho})}{dt} = -\gamma\Bigl[S_{\mathrm{rel}}\bigl(\hat{\rho}\,\|\,\mathcal{D}_{\mathrm{diag}}(\hat{\rho})\bigr) + S_{\mathrm{rel}}\bigl(\mathcal{D}_{\mathrm{diag}}(\hat{\rho})\,\|\,\hat{\rho}\bigr)\Bigr] \le -\gamma\,C_{\mathrm{coh}}(\hat{\rho}) \le 0.
\label{eq:entropy_production}
\end{equation}
Unlike energy-eigenbasis Davies generators where $[\mathcal{L}_{\mathrm{coh}}, \mathcal{L}_D] = 0$~\cite{Davies1974,Moroder2024}, local site dephasing satisfies $[\mathcal{L}_{\mathrm{coh}}, \mathcal{L}_D](X) = +\gamma\mathcal{L}_{\mathrm{coh}}(X) \neq 0$ for any non-uniform diagonal operator $X$. Populations and coherences therefore couple dynamically at finite $\gamma/J$: $D_{\mathrm{pop}}(\mathbf{P}(t))$ differs from the autonomous Markov curve $D_{\mathrm{cl}}(\mathbf{P}^{\mathrm{cl}}(t))$ and need not decay monotonically even though total $D(\hat{\rho}(t))$ always does.

\subsection{Coherent-to-Incoherent Crossover and the Exact Dimer Benchmark}\label{sec:classical_crossover}

In the opposite weak-dephasing limit ($\gamma \ll J$), we treat $L_D = -\gamma\mathcal{Q}$ as a perturbation of the normal coherent generator $L_{\mathrm{coh}}$. Let $\tau\mathbf{u}_\alpha = \theta_\alpha\mathbf{u}_\alpha$ be the adjacency eigenpairs with energies $\varepsilon_\alpha = -J\theta_\alpha$ and Bohr transition frequencies $\omega_{\alpha\beta} = J(\theta_\alpha - \theta_\beta)$. First-order degenerate perturbation theory~\cite{Kato1995,Esposito2005,Znidaric2015} yields (Appendix~\ref{app:weak_dimer})
\begin{equation}
\lambda = i\omega - \gamma(1 - g) + O\!\left(\frac{\gamma^2}{\delta_\omega}\right),
\qquad
g \in \operatorname{spec}\!\bigl(\mathsf{M}^{(\omega)}\bigr) \subseteq [0, 1],
\label{eq:weak_dephasing_eig}
\end{equation}
where $\mathsf{M}^{(\omega)}_{(\alpha\beta),(\alpha'\beta')} = \sum_{i=1}^N u_\alpha(i)u_\beta(i)u_{\alpha'}(i)u_{\beta'}(i)$ is the Gram matrix on the subspace $\omega_{\alpha\beta} = \omega$ and $\delta_\omega$ is the gap to neighboring Bohr frequencies. For non-degenerate $\tau$, the $\omega = 0$ block is the symmetric doubly stochastic matrix $\mathsf{T}_{\alpha\beta} = \sum_i |u_\alpha(i)|^2 |u_\beta(i)|^2$, describing a secular Markov walk in the \emph{Hamiltonian eigenbasis} with decay rates proportional to $\gamma$ and independent of $J$. The model thus connects two dual Markov limits: dephasing-limited energy-eigenbasis relaxation ($\propto \gamma$) at $\gamma \ll J$ and transport-limited site-basis Laplacian diffusion ($\propto J^2/\gamma$) at $\gamma \gg 2J z_{\max}$. By continuity, $|\operatorname{Re}\lambda_1(\gamma)|$ attains an environment-assisted quantum transport (ENAQT) maximum between them~\cite{Plenio2008,Mohseni2008,Rebentrost2009,Caruso2009,Liang2025}; balancing the two asymptotes sets the peak scale $\gamma_{\mathrm{peak}}/J \sim \sqrt{2\mu_1/(1-g_1)}$, which is of order $J$ on our small graphs and scales as $O(1/n)$ on large $n\times n$ lattices (cf.~\cite{Znidaric2015}).

\begin{figure}[!htbp]
\centering
\begin{subfigure}[t]{0.48\linewidth}
    \includegraphics[width=\linewidth]{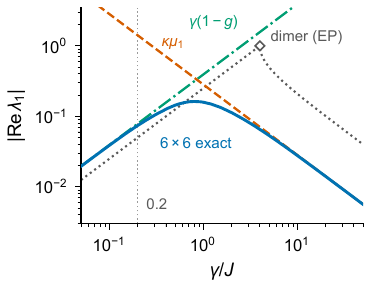}
    \caption{slowest relaxation rate $|\operatorname{Re}\lambda_1|$}
\end{subfigure}
\hfill
\begin{subfigure}[t]{0.48\linewidth}
    \includegraphics[width=\linewidth]{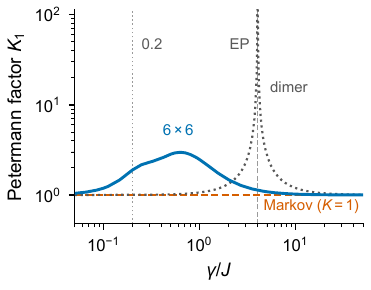}
    \caption{Petermann factor $K_1$}
\end{subfigure}

\vspace{0.35em}

\begin{subfigure}[t]{0.48\linewidth}
    \includegraphics[width=\linewidth]{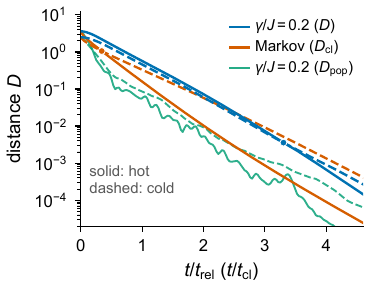}
    \caption{frozen Sec.~8 pair trajectories}
\end{subfigure}
\hfill
\begin{subfigure}[t]{0.48\linewidth}
    \includegraphics[width=\linewidth]{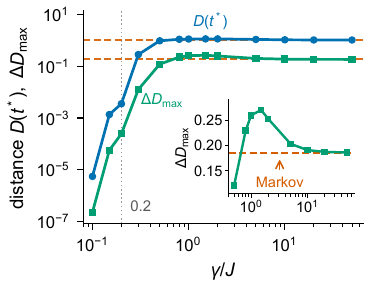}
    \caption{crossing height $D(t^*)$ and $\Delta D_{\max}$}
\end{subfigure}
\caption{Quantum-to-classical crossover on the canonical $6\times 6$ rewired graph ($p = 0.15$, Sec.~8) and exact $N = 2$ dimer ($J = 1/2$). \textbf{(a)} Slowest rate $|\operatorname{Re}\lambda_1|$ versus $\gamma/J$: exact $6\times 6$ Liouvillian (solid blue), first-order weak-dephasing $\gamma(1-g)$ (dash-dotted green), classical Markov $\kappa\mu_1$ (dashed orange), and exact dimer $|\operatorname{Re}\lambda_+|$ (dotted gray; diamond at $\gamma_{\mathrm{EP}}/J = 4$). Vertical dotted line: working point $\gamma/J = 0.2$. \textbf{(b)} Petermann factor $K_1$ (Eq.~(\ref{eq:petermann_excitability})) for $6\times 6$ and dimer (vertical dashed line at $\gamma_{\mathrm{EP}}/J = 4$) versus the normal baseline $K = 1$ (dashed orange). \textbf{(c)} Trajectories of the frozen Sec.~8 pair (hot site $1$, cold $\{17,22,23\}$) versus $t/t_{\mathrm{rel}}$ ($t/t_{\mathrm{cl}}$ for Markov): full $D$ (blue) and $D_{\mathrm{pop}}$ (green) at $\gamma/J = 0.2$ compared with autonomous classical Markov $D_{\mathrm{cl}}$ (orange); solid curves denote the hot state, dashed curves the cold state, and dots mark crossings of $D$ and $D_{\mathrm{cl}}$. \textbf{(d)} Crossing height $D(t^*)$ (blue circles) and peak advantage $\Delta D_{\max}$ (green squares) over $\gamma/J \in [0.1, 50]$ with exact classical Markov asymptotes (dashed orange); the linear-$y$ inset resolves the $\Delta D_{\max}$ maximum at $\gamma/J = 1.5$ strictly above the dashed Markov asymptote.}
\label{fig:classical_crossover}
\end{figure}

The $N = 2$ dimer ($\tau = \sigma_x$, $\mu_1 = 2$) displays this entire crossover in closed form~\cite{Mulken2011} (Appendix~\ref{app:weak_dimer}). Its non-stationary eigenvalues are $-\gamma$ and
\begin{equation}
\lambda_\pm = \frac{-\gamma \pm \sqrt{\gamma^2 - 16J^2}}{2},
\qquad
K_\pm(\gamma) = \begin{cases}
\bigl[1 - (\gamma/4J)^2\bigr]^{-1}, & \gamma < 4J, \\
\bigl[1 - (4J/\gamma)^2\bigr]^{-1}, & \gamma > 4J.
\end{cases}
\label{eq:dimer_eigs}
\end{equation}
Below $\gamma_{\mathrm{EP}} = 4J$, the modes oscillate at $\Omega = \frac{1}{2}\sqrt{16J^2 - \gamma^2}$ with decay rate $\gamma/2$. At the Liouvillian exceptional point $\gamma_{\mathrm{EP}} = 4J$, $K_\pm$ diverges~\cite{Wiersig2023,Zhang2025,Chatterjee2024} and $|\operatorname{Re}\lambda_+|$ attains its ENAQT maximum $2J$ ($1.0$ at $J = 1/2$). Above $4J$, the slow real mode decays as $\lambda_+ = -4J^2/\gamma - 16J^4/\gamma^3 + O(J^6/\gamma^5)$, recovering $-\kappa\mu_1$. On this dimer, no pair of diagonal initial states can cross in $D(\hat{\rho}(t))$ at any $\gamma, J > 0$ (either classically or in full Lindblad evolution), whereas the coherent state $|+\rangle\langle +|$ populates solely the $-\gamma$ mode and overtakes any mixed diagonal state for all $\gamma > 0$. By contrast, the open 3-site chain $P_3$ is the smallest graph admitting diagonal Mpemba crossings, where mirror symmetry yields an exact all-$\gamma$ strong diagonal crossing between the center site and any mirror-asymmetric mixture (Appendix~\ref{app:weak_dimer}).

Figures~\ref{fig:classical_crossover}(a)--(b) compare the exact dimer against the canonical $6\times 6$ ($p = 0.15$) disordered network of Sec.~8 ($\mu_1 = 0.2826$, $\mu_{\max}/\mu_1 = 27.10$) over $\gamma/J \in [0.05, 50]$. At $\gamma/J = 0.2$, the network sits deeply on the dephasing-limited coherent side: $|\operatorname{Re}\lambda_1| = 0.0740$ ($t_{\mathrm{rel}} = 13.52$) lies $5.7\%$ below the first-order weak-dephasing value $\gamma(1-g) = 0.0785$, whereas $\kappa\mu_1 = 1.413$ overestimates it by a factor of $19.1$. Correspondingly, $74.0\%$ of $\|v_1\|_2^2$ lies in off-diagonal coherences and $K_1 = 1.90$. With increasing $\gamma/J$, $|\operatorname{Re}\lambda_1|$ peaks at $0.1626$ ($\gamma/J = 0.8$) and $K_1$ peaks at $2.98$ ($\gamma/J = 0.63$), before converging onto the classical asymptotes: at $\gamma/J = 50$, $|\operatorname{Re}\lambda_1|/(\kappa\mu_1) = 0.9993$ and $K_1 = 1.0009$. Measuring spatial alignment between the quantum slow-mode diagonal profile $d_i$ and the classical Fiedler profile $|\varphi_1(i)|^2$ via
\begin{equation}
\mathcal{O}_{\mathrm{prof}} \equiv \frac{\sum_{i=1}^N d_i\,|\varphi_1(i)|^2}{\sqrt{\sum_{i=1}^N d_i^2}\sqrt{\sum_{i=1}^N |\varphi_1(i)|^4}} \in [0, 1],
\label{eq:O_prof}
\end{equation}
we find that $\mathcal{O}_{\mathrm{prof}}$ rises from $0.823$ at $\gamma/J = 0.2$ to $0.9995$ at $\gamma/J = 5$ and $1.0000$ for $\gamma/J \ge 10$. On the regular $6\times 6$ lattice (where the slowest mode at $\gamma/J = 0.2$ oscillates with $|\operatorname{Im}\lambda_1| = 0.400$), increasing $\gamma/J$ switches the slowest mode to purely real near $\gamma/J \approx 0.403$ (within $(0.402, 0.403)$). Unlike the dimer exceptional point, this transition occurs via a branch crossing in which a real mode overtakes the oscillating multiplet in $\operatorname{Re}\lambda$, rather than a single-pair coalescence.

\subsection{Classical Control of the Disordered-Network Engineered Pair}\label{sec:classical_sec8}

To test the disordered-network Mpemba effect of Sec.~8 without re-optimizing the states, we evolve the \emph{exact} frozen diagonal pair on the canonical $6\times 6$ ($p = 0.15$) graph---the hot state at site $1$ ($D_{\mathrm{hot}}(0) = \log 36$) and the equal cold mixture on sites $\{17, 22, 23\}$ ($D_{\mathrm{cold}}(0) = \log 12$, initial gap $\Delta D(0) = \log 3 \approx 1.099$)---across all tested $\gamma/J \in [0.1, 50]$ and in the autonomous classical Markov walk Eq.~(\ref{eq:classical_markov}). The results appear in Fig.~\ref{fig:classical_crossover}(c)--(d) and Table~\ref{tab:classical_gamma_scan}.

\begin{table}[htbp]
\centering
\setlength{\tabcolsep}{3.5pt}
\caption{Quantum-to-classical crossover of the exact frozen Sec.~8 diagonal pair (hot site $1$, cold $\{17, 22, 23\}$) on the canonical $6\times 6$ ($p = 0.15$) graph ($J = 1/2$). Listed are $|\operatorname{Re}\lambda_1|$, crossing time $t^*$, normalized time $t^*/t_{\mathrm{rel}}$ ($\mu_1 s^*$ in the $\gamma$-independent Markov limit), crossing height $D(t^*)$, peak advantage $\Delta D_{\max}$, and coherence share $C_{\mathrm{coh}}/D$ at $t^*$ (hot/cold). Boldface marks the working point $\gamma/J = 0.2$ used in Secs.~4--8.}
\label{tab:classical_gamma_scan}
\begin{tabular*}{\textwidth}{@{\extracolsep{\fill}}lcccccc@{}}
\toprule
$\gamma/J$ & $|\operatorname{Re}\lambda_1|$ & $t^*$ & $t^*/t_{\mathrm{rel}}$ & $D(t^*)$ & $\Delta D_{\max}$ & $C_{\mathrm{coh}}/D$ (hot/cold) \\
\midrule
$0.1$ & $0.0388$ & $157.26$ & $6.095$ & $5.45\times 10^{-6}$ & $2.23\times 10^{-7}$ & $94.8\%/84.9\%$ \\
$\mathbf{0.2}$ & $\mathbf{0.0740}$ & $\mathbf{44.65}$ & $\mathbf{3.303}$ & $\mathbf{3.57\times 10^{-3}}$ & $\mathbf{2.44\times 10^{-4}}$ & $\mathbf{89.4\%/75.8\%}$ \\
$0.5$ & $0.1438$ & $5.47$ & $0.786$ & $0.981$ & $0.1216$ & $81.7\%/55.9\%$ \\
$1.0$ & $0.1587$ & $4.04$ & $0.641$ & $1.148$ & $0.2595$ & $49.9\%/28.4\%$ \\
$1.5$ & $0.1349$ & $3.85$ & $0.519$ & $1.164$ & $0.2702$ & $30.6\%/17.2\%$ \\
$2.0$ & $0.1128$ & $3.95$ & $0.446$ & $1.164$ & $0.2528$ & $19.4\%/11.1\%$ \\
$5.0$ & $0.0535$ & $6.52$ & $0.349$ & $1.109$ & $0.2033$ & $3.3\%/2.1\%$ \\
$20$ & $0.0141$ & $24.20$ & $0.341$ & $1.058$ & $0.1875$ & $0.2\%/0.1\%$ \\
$50$ & $0.00565$ & $60.29$ & $0.341$ & $1.054$ & $0.1864$ & $0.03\%/0.02\%$ \\
\midrule
Markov & $\kappa\mu_1$ & $s^*/\kappa$ & $0.341$ & $1.053$ & $0.1862$ & $0\%/0\%$ \\
\botrule
\end{tabular*}
\end{table}

The crossing persists across all tested $\gamma/J \in [0.1, 50]$ and survives intact in autonomous classical diffusion. Solving Eq.~(\ref{eq:slow_time}) gives the strictly $\gamma$-independent classical crossing slow time $s^* = 1.2050$, corresponding to $t^*_{\mathrm{cl}}/t_{\mathrm{cl}} = \mu_1 s^* = 0.3406$ (verified $\gamma$-invariant to $5.6\times 10^{-16}$), crossing height $D_{\mathrm{cl}}(t^*_{\mathrm{cl}}) = 1.053$, and peak advantage $\Delta D_{\max}^{\mathrm{cl}} = 0.1862$. Analogous classical crossings occur in the $\ell_1$ and $\ell_2$ distances at $\mu_1 s^*_{\ell_1} = 0.412$ and $\mu_1 s^*_{\ell_2} = 0.255$. By $\gamma/J = 20$, the Lindblad crossing parameters converge within $0.7\%$ of these classical Markov values (Table~\ref{tab:classical_gamma_scan} and Fig.~\ref{fig:classical_crossover}(d)). The Sec.~8 crossing thus operates via the same spectral Lu--Raz mechanism~\cite{Lu2017,Klich2019,Nava2024,Bagui2026} that governs classical graph diffusion.

Relative to our working point $\gamma/J = 0.2$---where the crossing is late ($t^* = 44.65 = 3.30\,t_{\mathrm{rel}}$) and shallow ($D(t^*) = 3.57\times 10^{-3}$, $\Delta D_{\max} = 2.44\times 10^{-4}$)---classical diffusion crosses nearly ten times earlier in relaxation-time units with a peak advantage larger by almost three orders of magnitude. However, $\Delta D_{\max}$ does \emph{not} increase monotonically toward the classical limit. Instead, it attains its maximum $\Delta D_{\max} = 0.2702$ (with $D(t^*) = 1.164$) in the intermediate crossover at $\gamma/J = 1.5$, strictly exceeding the classical value $0.1862$ (Fig.~\ref{fig:classical_crossover}(d)). Two mechanisms from Sec.~\ref{sec:classical_counterparts} account for the weak-dephasing delay and this intermediate optimum. On the spectral side, the universal ceiling $|\operatorname{Re}\lambda_k| \le \gamma$ (Eq.~(\ref{eq:rate_ceiling})) compresses the fast-to-slow decay-rate ratio at $\gamma/J = 0.2$ to $\gamma/|\operatorname{Re}\lambda_1| = 1.35$, whereas the classical Laplacian spans $\mu_{\max}/\mu_1 = 27.10$. On the dynamical side, even though both initial states are diagonal, coherent hopping rapidly creates site-basis coherences that decay only at rate $\sim \gamma$. At $\gamma/J = 0.2$, the population component $D_{\mathrm{pop}}(\mathbf{P}(t))$ already crosses early at $t^*_{D_{\mathrm{pop}}} = 2.643$ ($0.196\,t_{\mathrm{rel}}$, $D_{\mathrm{pop}} = 1.067$), and the trace distance crosses at $t^*_{\mathrm{tr}} = 3.607$. By contrast, total $D(\hat{\rho}(t))$ (like the Hilbert--Schmidt distance, $t^*_{\mathrm{HS}} = 47.80$) is delayed until $t^* = 44.65$, where coherence still contributes $89.4\%$ of $D_{\mathrm{hot}}$ and $75.8\%$ of $D_{\mathrm{cold}}$. Near $\gamma/J = 1.5$, stronger dephasing removes this coherence-induced delay while the spectral gap remains near its ENAQT peak.

We next compare replacing the quantum excitability map $B(1,i)$ in the Sec.~8 heuristic with the classical Fiedler profile $B_{\mathrm{cl}}(1,i) = |\varphi_1(i)|^2$~\cite{fiedler1973,Hata2017,McGraw2008}. On the canonical $6\times 6$ graph, the three brightest sites of $\boldsymbol{\varphi}_1$ coincide with the quantum cold pocket $\{17, 22, 23\}$ ($87.2\%$ of $|\varphi_1|^2$, $\mathcal{O}_{\mathrm{prof}} = 0.823$). Maximizing Eq.~(\ref{eq:heuristic_score}) on $\boldsymbol{\varphi}_1$, however, selects $M = 2$ ($\{17, 23\}$, initial gap $\log 2$) and darkest hot site $35$ rather than site $1$ (which ranks $28$th from darkest in $|\varphi_1|^2$). Directly evolving this Fiedler-selected pair $(35, \{17, 23\})$ on the canonical graph yields a substantially stronger crossing than the Sec.~8 pair in both regimes: under classical Markov diffusion it gives $\mu_1 s^* = 0.0499$ and $\Delta D_{\max}^{\mathrm{cl}} = 0.774$, and even under quantum evolution at $\gamma/J = 0.2$ it crosses at $t^* = 4.694$ with $\Delta D_{\max} = 0.0631$ (maintaining $D_{\mathrm{cold}}/D_{\mathrm{hot}} = 11.14$ at $t = 100$)---$9.5\times$ earlier and $258\times$ larger in $\Delta D_{\max}$ than $(1, \{17, 22, 23\})$. Holding the cold set fixed at $\{17, 22, 23\}$ (same initial gap $\log 3$) and swapping only the hot site from $1$ to $35$ still improves the quantum crossing to $t^* = 41.63$ and $\Delta D_{\max} = 3.34\times 10^{-4}$, despite $B(1, 35) = 6.78\times 10^{-4}$ exceeding $B(1, 1) = 6.16\times 10^{-5}$. This outcome illustrates directly the single-mode limitation noted in Sec.~8.4: under the rate ceiling $|\operatorname{Re}\lambda_k| \le 0.1$, the five slowest modes on this graph are crowded into $[-0.0875, -0.0740]$, and choosing site $1$ solely from $B(1,i)$ strongly excites the third slow mode ($|c_3(1)|^2/|c_1(1)|^2 = 257$). Across $30$ independent connected $6\times 6$ graphs at $p = 0.15$ ($\langle\mathcal{O}_{\mathrm{prof}}\rangle = 0.617 \pm 0.250$), each selector shows a modest tendency toward higher crossing incidence and larger median $\Delta D_{\max}$ in its native regime, though with wide graph-to-graph scatter. At $\gamma/J = 0.2$, $B(1,i)$ produces crossings on $27/30$ graphs versus $24/30$ for Fiedler and achieves a larger $\Delta D_{\max}$ on $20/30$ graphs (two-sided binomial $p = 0.099$; median $1.19\times 10^{-5}$ versus $1.60\times 10^{-7}$). Under classical Markov diffusion, Fiedler produces crossings on all $30/30$ graphs versus $26/30$ for $B(1,i)$ and achieves a larger $\Delta D_{\max}$ on $18/30$ graphs ($p = 0.36$; median $0.509$ versus $0.368$).

\subsection{Coherence-Driven Regular-Lattice Crossing and Disordered-Ensemble Comparison}\label{sec:classical_sec5_sec7}

\begin{figure}[!htbp]
\centering
\begin{subfigure}[t]{0.48\linewidth}
    \includegraphics[width=\linewidth]{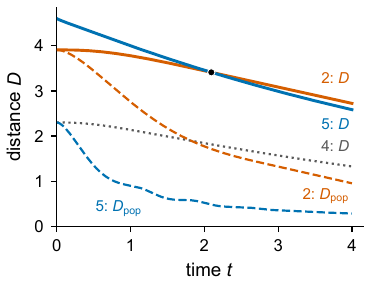}
    \caption{entropy decomposition (states 2, 4, 5)}
\end{subfigure}
\hfill
\begin{subfigure}[t]{0.48\linewidth}
    \includegraphics[width=\linewidth]{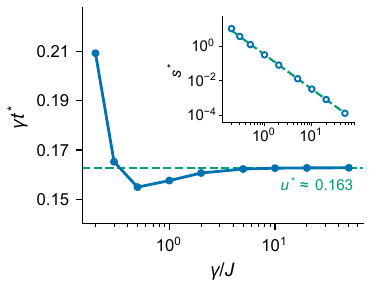}
    \caption{fast-layer scaling of the $(2,5)$ crossing}
\end{subfigure}

\vspace{0.35em}

\begin{subfigure}[t]{0.48\linewidth}
    \includegraphics[width=\linewidth]{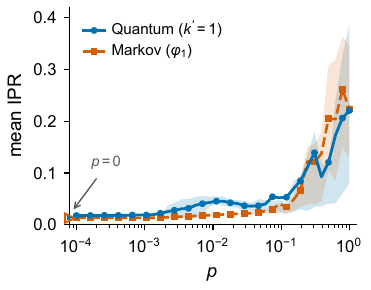}
    \caption{slow-mode IPR versus rewiring $p$}
\end{subfigure}
\hfill
\begin{subfigure}[t]{0.48\linewidth}
    \includegraphics[width=\linewidth]{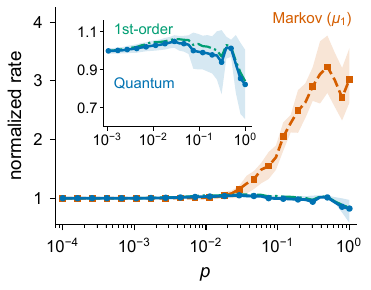}
    \caption{normalized slowest rate versus $p$}
\end{subfigure}
\caption{Regular-lattice coherence crossing and disordered $10\times 10$ ensemble comparison ($J = 1/2$). \textbf{(a)} Regular $10\times 10$ lattice at $\gamma/J = 0.2$: total quantum distance $D(\hat{\rho})$ (solid) and population part $D_{\mathrm{pop}}(\mathbf{P})$ (dashed) for coherent diagonal state $5$ (blue) and two-corner state $2$ (orange), alongside the quantum distance $D(\hat{\rho}_4)$ of the incoherent diagonal twin state $4$ (dotted gray). Only total $D$ crosses ($t^* = 2.094$, dot), whereas $D_{\mathrm{pop}}^{(5)}(t) < D_{\mathrm{pop}}^{(2)}(t)$ throughout. \textbf{(b)} Fast-layer scaling of pair $(2,5)$ over $\gamma/J \in [0.2, 50]$: $\gamma t^*$ (blue circles) converges to the exact pure-dephasing root $u^* \approx 0.163$ (dashed green); the log--log inset shows $s^* = \kappa t^*$ (open blue circles) following $2u^*(J/\gamma)^2 \to 0$ (dashed green). \textbf{(c)} Mean slow-mode IPR with interquartile-range (25th--75th percentile) shaded bands over the $1\,200$-graph $10\times 10$ ensemble ($40$ values of $p$, $30$ common-seed graphs each): quantum $k'=1$ at $\gamma/J = 0.2$ (blue) versus classical Fiedler $\boldsymbol{\varphi}_1$ (orange), with exact $p = 0$ regular-lattice baselines ($0.01365$ and $0.01250$) marked by triangles on the left spine. \textbf{(d)} Slowest relaxation rate normalized to $p = 10^{-4}$ on the same $1\,200$ graphs: quantum (solid blue) and classical $\kappa\mu_1$ (dashed orange, interquartile-range bands), together with first-order weak-dephasing $\gamma(1-g)$ (dash-dotted green, band omitted); the inset shows the quantum rate (mean $\pm 1\sigma$ band) and first-order curve around the peak at $p \approx 0.029$.}
\label{fig:classical_coherence_ensemble}
\end{figure}

We now benchmark the regular-lattice $(2,5)$ crossing (Sec.~5, Fig.~\ref{fig:simulation_lattice_10x10}) and the disordered $10\times 10$ rewiring sweep (Sec.~7, Figs.~\ref{fig:modes_log_scale}--\ref{fig:community_overlap}), shown in Fig.~\ref{fig:classical_coherence_ensemble}.

On the regular $10\times 10$ lattice at $\gamma/J = 0.2$, state $2$ (two opposite corners) starts at $D_2(0) = \log 50 \approx 3.912$ with $C_{\mathrm{coh},2}(0) = 0$. State $5$ (coherent main diagonal) starts farther from equilibrium at $D_5(0) = \log 100 \approx 4.605$, split equally between $D_{\mathrm{pop},5}(0) = \log 10 \approx 2.303$ and $C_{\mathrm{coh},5}(0) = \log 10 \approx 2.303$. Figure~\ref{fig:classical_coherence_ensemble}(a) applies the split Eq.~(\ref{eq:entropy_split}) alongside the quantum trajectory $D(\hat{\rho}_4(t))$ of the incoherent diagonal twin state $4$. Total $D(\hat{\rho}_5)$ overtakes $D(\hat{\rho}_2)$ at $t^* = 2.094$ ($D^* = 3.414$) and remains permanently below it at long times without recrossing ($D_2(60)/D_5(60) = 1.68$). The trace distance crosses even earlier at $t^*_{\mathrm{tr}} = 0.112$, and the Hilbert--Schmidt distance also crosses later at $t^*_{\mathrm{HS}} = 27.10$ ($D_{\mathrm{HS},2}(60)/D_{\mathrm{HS},5}(60) = 1.28$), outside the $t \in [0, 4]$ window of Fig.~\ref{fig:simulation_lattice_10x10}. In site populations alone, however, $D_{\mathrm{pop}}^{(2)}(t) - D_{\mathrm{pop}}^{(5)}(t) \ge 0.0629 > 0$ across $t \in [0, 10]$. At $\gamma/J = 0.2$, the coherence of state $5$ does not simply decay at frozen populations: coherent wave-packet spreading transfers population order ($D_{\mathrm{pop},5}$ falls from $2.303$ to $0.483$) into inter-site coherence, raising $C_{\mathrm{coh},5}(t)$ from $2.303$ to a peak of $3.132$ at $t = 0.82$ and keeping $C_{\mathrm{coh},5}(t^*) = 2.931$ at the crossing. Thus, at weak dephasing, the overtaking is driven by coherence-sustained Spohn entropy production (Eq.~(\ref{eq:entropy_production}), with $\dot{D}_5(0^+) = -\infty$ versus $\dot{D}_2(0^+) = 0$ and $C_{\mathrm{coh},2}(t^*) = 1.699$).

In the autonomous classical Markov walk, removing initial coherences maps state $5$ identically onto state $4$. Direct integration over $s \in [0, 100]$ verifies that classical states $2$ and $4$ never cross ($\min_{s\in[0,100]}[D_{\mathrm{cl},2}(s) - D_{\mathrm{cl},4}(s)] = 1.39\times 10^{-17} > 0$). By mirror symmetry, both states have zero overlap with the two-fold degenerate slowest Laplacian level $\mu_{1,0} = \mu_{0,1} = 2 - 2\cos(\pi/10) \approx 0.0979$, and in the leading surviving mode $\mu_{1,1} = 2\mu_{1,0}$ their distance ratio converges to $D_{\mathrm{cl},2}(s)/D_{\mathrm{cl},4}(s) \to 4\cos^4(\pi/20) \approx 3.807 > 1$. Classical diffusion on the $10\times 10$ lattice does admit six other resolved diagonal crossings among candidates $1$--$8$ (such as $(1,2)$ and $(6,4)$), and the center site on odd-$n$ grids or the four-center mixture on even-$n$ grids is strictly dark to $\Pi_{\mathrm{slow}}^{\mathrm{cl}}$, generalizing Ref.~\cite{Longhi2024}.

Scanning $\gamma/J \in [0.2, 50]$ reveals a clear timescale separation for pair $(2,5)$ (Fig.~\ref{fig:classical_coherence_ensemble}(b)). As $\gamma/J \to \infty$, the coherence-sustained mechanism crosses smoothly into fixed-population coherence decay on the fast inner layer $u = \gamma t = O(1)$, while diagonal state $2$ barely moves ($\dot{D}_2(0^+) = 0$). Consequently, $\gamma t^*$ converges to the exact inner-layer root $u^* = 0.162757\dots$ of $S_{\mathrm{vN},5}^{\mathrm{fast}}(u^*) = \log 2$ with $D(t^*) \to \log 50 \approx 3.912$ (at $\gamma/J = 50$, $\gamma t^* = 0.162749$), whereas on the diffusive scale $s^* = 2(J/\gamma)^2 u^* \to 0$ ($1.302\times 10^{-4}$ at $\gamma/J = 50$, inset). The $(2,5)$ crossing is therefore governed by the fast dephasing scale $t^* \sim \gamma^{-1}$, rather than slow diffusive spectral overtaking ($t^* \sim \gamma/(2J^2\mu_1)$). Because $[\mathcal{L}_{\mathrm{coh}}, \mathcal{L}_D] \neq 0$, we do not transfer energy-basis Davies-generator criteria~\cite{Davies1974,Moroder2024} (or trapped-ion qubit and qutrit protocols~\cite{AharonyShapira2024,Zhang2025}) verbatim; the precise conclusion is that the $(2,5)$ crossing depends essentially on site-basis coherence $C_{\mathrm{coh}}(\hat{\rho})$ and has no counterpart in either $D_{\mathrm{pop}}$ or the autonomous classical walk.

We next compare the $1\,200$-graph $10\times 10$ ensemble of Sec.~7 ($40$ values of $p \in [10^{-4}, 1]$, $30$ connected realizations per $p$ generated with common random seeds $0$--$29$) against the classical Laplacian $\mathsf{L}_G$ and first-order perturbation theory Eq.~(\ref{eq:weak_dephasing_eig}) on the identical topologies. Because $3$ of the $30$ common-seed graphs already undergo a single edge rewiring at $p = 10^{-4}$ (compared with $0.54$ expected), the $p = 10^{-4}$ quantum sample mean IPR ($0.0176$) sits $28.8\%$ above the exact $p = 0$ regular-lattice value ($0.01365$, versus $0.01250$ for the classical Fiedler vector and $0.0132$ at $p = 10^{-4}$). Measured from the exact $p = 0$ regular lattice to $p = 1$, both slow-mode IPR curves grow steeply in Fig.~\ref{fig:classical_coherence_ensemble}(c): by a factor of $16.2$ (from $0.01365$ to $0.221$, or $12.6\times$ relative to $p = 10^{-4}$) in the quantum model, and by $17.9$ (from $0.01250$ to $0.223$, peaking at $0.261$ near $p \approx 0.79$, or $17.0\times$ relative to $p = 10^{-4}$) in the classical Laplacian. The maximum Louvain community overlap grows in parallel, from $0.20$ to $0.60$ quantum-mechanically and from $0.21$ to $0.75$ classically at $p = 1$. Slow-mode localization in Sec.~7.3--7.4 is therefore topological in origin, sharing the Laplacian localization mechanism on heterogeneous graphs~\cite{Hata2017,McGraw2008,farkas,blondel}. Coherent coupling at $\gamma/J = 0.2$ nevertheless enhances quantum IPR by up to $2.40\times$ over the Fiedler IPR at weak-to-moderate disorder ($0.0454$ versus $0.0189$ at $p = 0.0113$) and shifts spatial support ($\mathcal{O}_{\mathrm{prof}} = 0.672$ on the representative $p = 0.15$ graph of Fig.~\ref{fig:excib_maps_represent}).

By contrast, the slowest relaxation rate behaves qualitatively differently in the two models (Fig.~\ref{fig:classical_coherence_ensemble}(d)). In classical diffusion, long-range shortcuts across the path-length crossover~\cite{watts1998} raise $\langle\kappa\mu_1\rangle$ by a factor of $3.24$, from $0.489$ at $p = 10^{-4}$ to $1.583$ at $p = 0.492$, followed by a mild $6.55\%$ decline to $1.479$ at $p = 1$. Although the exact magnitude of that high-$p$ decline reflects finite-sample scatter in our $30$-graph ensemble ($\approx 1.36\,\mathrm{SEM}$), its physical mechanism is structural. Unlike pure edge addition, Watts--Strogatz edge rewiring deletes an existing edge before adding a shortcut and can therefore reduce $\mu_1$: rewiring one leaf edge of the star $K_{1,3}$ ($\mu_1 = 1$) to form the path $P_4$ drops $\mu_1$ to $2 - \sqrt{2} \approx 0.586$, and newly formed low-degree pendants at large $p$ bound $\mu_1 \le \frac{N}{N-1}z_{\min}$. Classical diffusion displays no weak-disorder peak near $p \approx 0.03$. At $\gamma/J = 0.2$, $\langle|\operatorname{Re}\lambda_1|\rangle$ remains below $\gamma = 0.1$ and is tracked quantitatively across $p$ by first-order perturbation theory Eq.~(\ref{eq:weak_dephasing_eig}): the mean ratio is $\langle|\operatorname{Re}\lambda_1|/r^{(1)}\rangle = 0.966 \pm 0.024$ (Pearson $r = 0.962$), and the non-oscillating first-order branch matches the exact peak at $p = 0.0289$ ($|\operatorname{Re}\lambda_1|/\gamma = 0.845$ versus $0.873$). Because this peak already appears on the non-oscillating energy-eigenbasis branch governed by $\mathsf{T}_{\alpha\beta}$, it is not caused by the disappearance of oscillating modes near $p \approx 0.02$; both are coherent weak-dephasing spectral signatures absent in any symmetric Markov generator.

\subsection{Summary: Classical Diffusion versus Wave-Coherent Effects}\label{sec:classical_summary}

Table~\ref{tab:classical_classification} summarizes this comparison across the main phenomena analyzed in Secs.~5--8. Slow-mode spatial localization and the spectral Mpemba crossing engineered on disordered networks (Sec.~8) are topological and spectral mechanisms shared with classical graph diffusion. By contrast, the regular-lattice $(2,5)$ crossing, oscillating slow modes, Petermann non-normality, and the weak-disorder rate peak near $p \approx 0.03$ are coherent weak-dephasing effects without an incoherent Markov counterpart. Through the exact stochastic waveguide isomorphism Eq.~(\ref{eq:classical_waveguide_sde}), every single-excitation prediction in this work can be probed either with single photons or with ensemble-averaged classical light in phase-noisy waveguide arrays, delineating clearly the boundary to genuinely non-classical multi-photon Mpemba physics~\cite{Longhi2024bosonic,Bromberg2009}.

\begin{table}[!htbp]
\centering
\setlength{\tabcolsep}{3.5pt}
\caption{Classification of the main phenomena from Secs.~5--8 across the classical incoherent Markov limit ($\gamma \gg 2J z_{\max}$, combinatorial Laplacian $\mathsf{L}_G$) and the single-excitation Lindblad / phase-noisy classical waveguide regime at $\gamma/J = 0.2$.}
\label{tab:classical_classification}
\begin{tabular}{@{}p{0.19\textwidth}p{0.24\textwidth}p{0.28\textwidth}p{0.22\textwidth}@{}}
\toprule
\raggedright Phenomenon & \raggedright Classical incoherent Markov ($\gamma \gg 2J z_{\max}$) & \raggedright Single-excitation Lindblad / noisy waveguides ($\gamma/J = 0.2$) & \raggedright Physical mechanism \tabularnewline
\midrule
\raggedright Sec.~8 frozen pair ($6\times 6, p=0.15$) & \raggedright Survives ($\mu_1 s^* = 0.341$, $D^*_{\mathrm{cl}} = 1.053$, $\Delta D_{\max}^{\mathrm{cl}} = 0.186$). & \raggedright Persists ($t^* = 44.65 = 3.30\,t_{\mathrm{rel}}$), delayed by rate ceiling and coherences; $\Delta D_{\max}$ peaks at $0.270$ ($\gamma/J = 1.5$). & \raggedright Shared Lu--Raz spectral mechanism; coherences delay crossing. \tabularnewline
\midrule
\raggedright Sec.~8 selection ($B(1,i)$ versus $\boldsymbol{\varphi}_1$) & \raggedright Top-3 pocket $\{17,22,23\}$ matches; Fiedler selects $(35,\{17,23\})$, crossing $30/30$ Markov graphs ($18/30$ larger $\Delta D_{\max}$, $p = 0.36$). & \raggedright Canonical Fiedler pair outperforms Sec.~8 ($t^* = 4.69$, $\Delta D_{\max} = 0.063$); on $30$ graphs $B(1,i)$ crosses $27/30$ ($20/30$ larger $\Delta D_{\max}$, $p = 0.099$). & \raggedright Shared bottleneck pocket; crowded slow modes limit single-mode selection at small $\gamma/J$. \tabularnewline
\midrule
\raggedright Sec.~5 regular $10\times 10$ pair $(2,5)$ & \raggedright Absent: state $5$ maps to state $4$; classical $(2,4)$ never crosses ($D_{\mathrm{cl},2}/D_{\mathrm{cl},4} \to 3.807$). & \raggedright Permanent overtaking ($t^* = 2.094$, $t^*_{\mathrm{HS}} = 27.10$), absent in $D_{\mathrm{pop}}$; $C_{\mathrm{coh},5}$ rises to $2.931$; $\gamma t^* \to 0.1628$, $s^* \to 0$. & \raggedright Coherence-sustained entropy production at small $\gamma/J$; fast-layer decay ($t \sim \gamma^{-1}$) at $\gamma/J \gg 1$. \tabularnewline
\midrule
\raggedright Sec.~7 localization (Figs.~\ref{fig:ipr_graphs}--\ref{fig:community_overlap}) & \raggedright Present in $\boldsymbol{\varphi}_1$: $17.9\times$ IPR rise from $p=0$ ($17.0\times$ from $10^{-4}$); overlap $0.21$ to $0.75$. & \raggedright $16.2\times$ IPR rise from $p=0$ ($12.6\times$ from $10^{-4}$); up to $2.40\times$ Fiedler at $p \approx 0.011$ ($\mathcal{O}_{\mathrm{prof}} = 0.672$). & \raggedright Topological~\cite{Hata2017}, shifted quantitatively by coherent hybridization. \tabularnewline
\midrule
\raggedright Sec.~7 rate peak ($p \approx 0.03$, Fig.~\ref{fig:modes_log_scale}(a)) & \raggedright Absent: $\langle\kappa\mu_1\rangle$ rises $3.24\times$ to $p \approx 0.49$, dips $6.55\%$ to $p = 1$. & \raggedright Present on non-oscillating branch ($p = 0.029$), matched by 1st-order $\gamma(1-g)$ ($r = 0.962$). & \raggedright Weak-dephasing energy-basis relaxation ($\mathsf{T}_{\alpha\beta}$); no Markov analog. \tabularnewline
\midrule
\raggedright Oscillating modes, EPs, $K_k > 1$ & \raggedright Absent: symmetric $\mathsf{G}_{\mathrm{cl}} = -\kappa\mathsf{L}_G$ (real spectrum, $K_k \equiv 1$). & \raggedright Present at finite $\gamma/J$ ($K_1 = 1.90$ on $6\times 6$; dimer EP at $\gamma_{\mathrm{EP}} = 4J$). & \raggedright Wave-coherent non-normal dynamics; absent in both limits. \tabularnewline
\botrule
\end{tabular}
\end{table}
\clearpage

\section{Conclusion}\label{sec:conclusion}

We have presented a systematic study of the Quantum Mpemba effect
in networks of coupled optical waveguides, progressing from regular
square lattices to topologically disordered graphs.

For regular lattices, we find from the spectral decomposition of the
Liouvillian superoperator that the relaxation eigenmodes possess
well-defined macroscopic geometric patterns dictated by lattice
symmetries. Exploiting this spatial regularity, we constructed a set
of candidate initial states with highly selective mode content and
confirmed that specific pairs of these states exhibit trajectory
crossings in the relative-entropy distance to equilibrium---the
hallmark of the Mpemba effect. The effect was observed robustly for
square lattices of sizes $n = 5$ through $n = 11$.

Introducing topological disorder via a Watts--Strogatz-type
edge-rewiring procedure, we track the evolution of the relaxation
spectrum across the lattice-to-random crossover. We establish three
key findings. First, the relaxation rate of the slowest mode
$\mathrm{Re}\,\lambda_1$ is non-monotonic in the rewiring
probability: its magnitude first grows, peaking near $p \approx 0.03$,
and then decreases toward the random-graph limit, indicating that certain disordered configurations
host anomalously slow relaxation channels---a spectral phenomenon we identify as topology-induced population-sector localization of the slow mode. Second, the Inverse Participation
Ratio and the community-overlap analysis demonstrate that the diagonal component of the slowest
mode becomes strongly concentrated within a small subset of network nodes. The corresponding
components of the second and third modes also localize, but more weakly. Third, the directly
calculated local-excitability map of the fundamental mode exhibits a pronounced contrast between
bright and dark sites, providing a spectrally informed spatial route to engineering initial states with
suppressed overlap with the slowest relaxation channel.

Building on these observations, we formulated a deterministic
heuristic algorithm for constructing pairs of initial diagonal density
matrices that exhibit a pronounced ME on a given disordered
network. The algorithm places the ``hot'' (far-from-equilibrium,
fast-relaxing) state at the node with the smallest local excitability
for the first mode, and distributes the ``cold''
(closer-to-equilibrium, slow-relaxing) state across a phase-compatible
set of $M$ bright nodes selected from the complex projection coefficients,
with $M$ optimized via a scoring function that balances the
projection ratio and the initial distance gap. A benchmark against
$30\,000$ admissible random diagonal-state pairs on a $6 \times 6$
lattice at $p = 0.15$ confirmed that only about $1.2\%$ of them
achieve a faster crossing than the algorithmically engineered pair,
validating the approach as a proof of concept.

Benchmarking these results against the strong-dephasing classical Markov walk on the same graphs (Sec.~\ref{sec:classical_analysis}) separates shared spectral mechanisms---the engineered disordered-network crossing and slow-mode localization---from coherent weak-dephasing features absent in classical diffusion, namely the regular-lattice $(2,5)$ crossing, oscillating slow modes, modal non-normality, and the weak-disorder rate peak near $p \approx 0.03$. Meanwhile, the exact equivalence of Eq.~(\ref{eq:lindblad_elements}) with classical light in waveguides with white-noise phase fluctuations places all single-excitation predictions within classical wave optics~\cite{Longhi2024}, distinct from genuinely non-classical multi-photon Mpemba effects~\cite{Longhi2024bosonic}.

Several directions for future work merit attention.
The heuristic algorithm of Sec.~8 is restricted to incoherent (diagonal) initial
states; extending it to coherent superpositions may
further amplify the effect by exploiting off-diagonal interference.
Likewise, incorporating site-resolved photon losses (beyond the
uniform attenuation that factors out of the normalized dynamics)
would bring the model closer to realistic photonic hardware.
Scaling the approach to larger networks ($n \gg 10$) will require
efficient spectral methods or variational approximations, since, for a
graph of $N$ nodes, the Liouvillian acts on the $N^2$-dimensional space
of density matrices and is represented by an $N^2 \times N^2$ matrix,
whose dense storage scales as~$N^4$.  It would also be valuable to
investigate alternative graph families---such as scale-free,
hierarchical, or empirical real-world networks---to assess the universality of the topology-induced population-sector mode localization.  Finally,
the connection between the topologically assisted QME and Liouvillian exceptional points, recently highlighted in the context
of trapped-ion experiments~\cite{Zhang2025}, deserves further theoretical
exploration in the network setting.  From an experimental
perspective, the model maps directly onto photonic mesh lattices with
controllable dephasing~\cite{Longhi2024}, suggesting that the predicted effects
are within reach of current integrated-photonic and fiber-loop
platforms.

\backmatter

\bmhead{Acknowledgements}
Funding for this publication was generously provided by the Priority 2030 Academic Leadership Initiative, contributing to the educational work of ``Universities for a New Generation of Leaders'', a project within the framework of the federal Youth and Children program.

\section*{Data availability}

The code, symbolic verification scripts, precomputed datasets, and figure generation scripts used in this study are available on GitHub at \url{https://github.com/alpha7en/mpemba_quantum_effect}\ifx\zenododoi\empty.\else\ and permanently archived on Zenodo at \href{https://doi.org/\zenododoi}{\texttt{https://doi.org/\zenododoi}}.\fi

\section*{Declarations}
\textbf{Conflict of interest.} The authors declare no conflict of interest.

\begin{appendices}
\section{Analytical Derivations for the Strong- and Weak-Dephasing Limits}\label{app:classical_derivations}

This appendix summarizes the derivations underlying Sec.~\ref{sec:classical_analysis}. Throughout, $\tau = \tau^\top \in \{0,1\}^{N\times N}$ ($\tau_{ii}=0$) is the adjacency matrix of a connected simple graph with degrees $z_i = \sum_{j=1}^N \tau_{ij}$, $Z = \operatorname{diag}(z_1,\dots,z_N)$, and combinatorial Laplacian $\mathsf{L}_G = Z - \tau$. Under column-stacking $\ketket{\rho} = \operatorname{vec}(\rho)$, Eq.~(\ref{eq:L}) reads $L = L_{\mathrm{coh}} + L_D$ with $L_{\mathrm{coh}} = iJ(I\otimes\tau - \tau\otimes I)$ and $L_D = -\gamma\mathcal{Q}$, where $\mathcal{P}$ and $\mathcal{Q} = I_{N^2} - \mathcal{P}$ project orthogonally onto the $N$-dimensional diagonal and $N(N-1)$-dimensional off-diagonal sectors.

\subsection{Strong-Dephasing Schur-Complement Reduction}\label{app:schur}

Because $[\tau, \operatorname{diag}(\mathbf{P})]_{k,l} = \tau_{k,l}(P_l - P_k)$ has zero diagonal, $\mathcal{P}L_{\mathrm{coh}}\mathcal{P} = 0$ and $\mathcal{P}L_D = 0$. Setting $A \equiv \mathcal{Q}L_{\mathrm{coh}}\mathcal{Q}$, the eigenproblem $Lx = \lambda x$ splits into $\mathcal{P}L_{\mathrm{coh}}x_{\mathcal{Q}} = \lambda x_{\mathcal{P}}$ and $\mathcal{Q}L_{\mathrm{coh}}x_{\mathcal{P}} + (A - \gamma)x_{\mathcal{Q}} = \lambda x_{\mathcal{Q}}$. Whenever $|\lambda| + \|A\|_2 < \gamma$ (ensured for the slow band at $\gamma > 2J\|\tau\|_2$), eliminating $x_{\mathcal{Q}}$ yields the exact Schur-complement equation
\begin{equation}
\lambda x_{\mathcal{P}} = \mathcal{P}L_{\mathrm{coh}}\bigl(\lambda + \gamma - A\bigr)^{-1}L_{\mathrm{coh}}\mathcal{P}\,x_{\mathcal{P}},
\qquad
x_{\mathcal{Q}} = \bigl(\lambda + \gamma - A\bigr)^{-1}\mathcal{Q}L_{\mathrm{coh}}\mathcal{P}\,x_{\mathcal{P}}.
\label{eq:app_schur}
\end{equation}
Define $M_{m+2} \equiv \mathcal{P}L_{\mathrm{coh}}A^m L_{\mathrm{coh}}\mathcal{P}$ ($m \ge 0$). For $m = 0$ and $X = \operatorname{diag}(\mathbf{P})$, the diagonal of $L_{\mathrm{coh}}^2(X) = -J^2[\tau,[\tau,X]]$ is
\begin{equation}
\bigl(M_2\mathbf{P}\bigr)_k = -2J^2\left(z_k P_k - \sum_{m=1}^{N}\tau_{k,m}^2 P_m\right) = -2J^2\bigl(\mathsf{L}_G\mathbf{P}\bigr)_k,
\label{eq:app_M2}
\end{equation}
using $\tau_{k,m}^2 = \tau_{k,m}$. Every odd term $M_{2r+3}$ ($r \ge 0$) vanishes identically on $\mathbb{C}^N$ by transpose parity: since $\tau^\top = \tau$, $Y \mapsto [\tau, Y]$ flips transpose symmetry while $\mathcal{Q}$ preserves it, so starting from symmetric $X = \operatorname{diag}(\mathbf{P})$ yields a skew-symmetric matrix $L_{\mathrm{coh}}A^{2r+1}L_{\mathrm{coh}}X$ with zero diagonal. For $m = 2$, $L_{\mathrm{coh}}^\dagger = -L_{\mathrm{coh}}$ and $A^\dagger = -A$ give $M_4 = (A L_{\mathrm{coh}}\mathcal{P})^\dagger (A L_{\mathrm{coh}}\mathcal{P}) \succeq 0$ with $M_4\mathbf{1} = 0$. Expanding $(\lambda + \gamma - A)^{-1}$ in Eq.~(\ref{eq:app_schur}) and substituting $\lambda x_{\mathcal{P}} = \gamma^{-1}M_2 x_{\mathcal{P}} + O(J^4/\gamma^3)$ into the $-\lambda\gamma^{-2}M_2$ term gives the symmetric effective generator through $O(J^4/\gamma^3)$~\cite{Kato1995}:
\begin{equation}
\mathsf{G}_{\mathrm{eff}}^{(4)} = -\frac{2J^2}{\gamma}\mathsf{L}_G + \frac{1}{\gamma^3}\bigl(M_4 - 4J^4\mathsf{L}_G^2\bigr) + O\!\left(\frac{J^6}{\gamma^5}\right),
\label{eq:app_Geff4}
\end{equation}
yielding Eq.~(\ref{eq:classical_markov}) with $\kappa = 2J^2/\gamma$, slaved coherences $\rho_{k,l} \simeq (iJ/\gamma)\tau_{k,l}(P_l - P_k)$, and $\lambda_a = -\kappa\mu_a + \gamma^{-3}(\boldsymbol{\varphi}_a^\top M_4\boldsymbol{\varphi}_a - 4J^4\mu_a^2) + O(J^6/\gamma^5)$ for simple Laplacian eigenpairs $(\mu_a, \boldsymbol{\varphi}_a)$.

\subsection{Complex Symmetry, Modal Decay Ceiling, and Late-Time Asymptotics}\label{app:symmetry_asymptotics}

Contracting $L v_k = \lambda_k v_k$ ($\|v_k\|_2 = 1$, $R_k \equiv \operatorname{Mat}(v_k)$) with $v_k^\dagger$ separates anti-Hermitian $L_{\mathrm{coh}}$ and Hermitian $L_D = -\gamma\mathcal{Q}$ into $\operatorname{Re}\lambda_k = -\gamma\|\mathcal{Q}v_k\|_2^2 \in [-\gamma, 0]$ and $\operatorname{Im}\lambda_k = J\operatorname{Tr}(R_k^\dagger[\tau, R_k])$; taking $\operatorname{Tr}(L) = -\gamma N(N-1)$ yields the sum rule Eq.~(\ref{eq:rate_ceiling}). Because $\tau^\top = \tau$ and $\mathcal{Q}^\top = \mathcal{Q}$, $L^\top = L$, so $v_k^\top L = \lambda_k v_k^\top$ fixes $w_k = v_k^*$ for any isolated simple mode. Evaluating Eq.~(\ref{eq:c_k}) at $\rho_i(0) = |i\rangle\langle i|$ gives $c_k(\rho_i) = (R_k)_{ii}/(v_k^\top v_k)$, whose squared modulus is Eq.~(\ref{eq:petermann_excitability}) with $K_k = |v_k^\top v_k|^{-2} \ge 1$ by Cauchy--Schwarz. For a simple real $\lambda_k$, Hermitian $R_k = A + iB$ ($A^\top = A$, $B^\top = -B$ real) has $\operatorname{Tr}(A^\top B) = 0$, giving $v_k^\top v_k = 1 - 2\|B\|_F^2$ and real $c_k(\rho_i) = A_{ii}/(1 - 2\|B\|_F^2)$, with a real-axis exceptional point at $\|A\|_F^2 = \|B\|_F^2 = 1/2$. Inside a non-defective $d$-fold degenerate eigenspace with basis $V \in \mathbb{C}^{N^2\times d}$, the oblique projector $\Pi_\lambda = V(V^\top V)^{-1}V^\top$ is invariant under $V \mapsto VS$.

Near equilibrium ($\delta\hat{\rho} = \hat{\rho} - \hat{\rho}^{(S)}$, $\operatorname{Tr}\delta\hat{\rho} = 0$), expanding Eq.~(\ref{eq:metric}) to second order gives $D(\hat{\rho}) = \frac{N}{2}\|\delta\hat{\rho}\|_F^2 + O(\|\delta\hat{\rho}\|_F^3)$. For an isolated simple real slow mode ($\lambda_1 < 0$, $\|R_1\|_F = 1$), $D(\hat{\rho}(t)) = \frac{N}{2}|c_1|^2 e^{2\lambda_1 t}(1 + o(1))$. For an isolated complex-conjugate slow pair $\lambda_1 = \alpha + i\omega$, $\lambda_1^* = \alpha - i\omega$ ($\omega > 0$, $\|R_1\|_F = 1$), inserting $\delta\hat{\rho}(t) = c_1 e^{(\alpha+i\omega)t}R_1 + c_1^* e^{(\alpha-i\omega)t}R_1^\dagger + o(e^{\alpha t})$ with $\operatorname{Tr}(R_1 R_1^\dagger) = 1$ cancels the factor of $1/2$:
\begin{equation}
D(\hat{\rho}(t)) = N e^{2\alpha t}\Bigl[|c_1|^2 + \operatorname{Re}\!\bigl(c_1^2 e^{2i\omega t}\operatorname{Tr}(R_1^2)\bigr)\Bigr] + o(e^{2\alpha t}),
\label{eq:app_asymp_osc}
\end{equation}
whose cycle-averaged prefactor is $N|c_1|^2$ (twice the single-real-mode prefactor $\frac{N}{2}|c_1|^2$). Since Cauchy--Schwarz equality $|\operatorname{Tr}((R_1^\dagger)^\dagger R_1)| = 1$ would force $R_1 = e^{i\phi}R_1^\dagger$ and $\lambda_1 \in \mathbb{R}$, $|\operatorname{Tr}(R_1^2)| < 1$ holds strictly for $\omega > 0$, guaranteeing permanent overtaking whenever $D_A(0) > D_B(0)$ and $|c_1^A|/|c_1^B| < \sqrt{(1 - |\operatorname{Tr}(R_1^2)|)/(1 + |\operatorname{Tr}(R_1^2)|)}$.

\subsection{Site-Basis Entropy Decomposition, Production Rate, and Fast-Layer Crossing}\label{app:entropy_fastlayer}

Since $\operatorname{Tr}\{\hat{\rho}\log\mathcal{D}_{\mathrm{diag}}(\hat{\rho})\} = \sum_i P_i\log P_i = -H_{\mathrm{Sh}}(\mathbf{P})$, adding and subtracting $H_{\mathrm{Sh}}(\mathbf{P})$ in Eq.~(\ref{eq:metric}) yields Eq.~(\ref{eq:entropy_split}) with $C_{\mathrm{coh}}(\hat{\rho}) \ge 0$ by Klein's inequality~\cite{vedral2002,Baumgratz2014}. Along a full-rank trajectory, $\operatorname{Tr}([\hat{H},\hat{\rho}]\log\hat{\rho}) = 0$ leaves $\dot{D} = -\gamma\operatorname{Tr}[(\hat{\rho} - \mathcal{D}_{\mathrm{diag}}\hat{\rho})\log\hat{\rho}]$; adding and subtracting $\operatorname{Tr}(\hat{\rho}\log\mathcal{D}_{\mathrm{diag}}\hat{\rho}) = \operatorname{Tr}(\mathcal{D}_{\mathrm{diag}}\hat{\rho}\log\mathcal{D}_{\mathrm{diag}}\hat{\rho})$ gives Eq.~(\ref{eq:entropy_production})~\cite{Spohn1978}. Thus full-rank diagonal initial states start with $\dot{D}(0^+) = 0$, whereas pure $M$-site superpositions ($M \ge 2$) have $S_{\mathrm{rel}}(\mathcal{D}_{\mathrm{diag}}\hat{\rho}\|\hat{\rho}) = +\infty$ and $\dot{D}(0^+) = -\infty$. The same zero initial slope $\dot{D}(0^+) = 0$ remains valid for rank-deficient diagonal initial states such as state $2$, because coherent hopping generates $O(t)$ off-diagonal coherences whose determinant contribution cancels the $O(t^2)$ population leakage, leaving $D(t) - D(0) = O(t^3\log t)$ (in contrast to classical diffusion, where $\dot{D}_{\mathrm{cl}}(0^+) = -\infty$ whenever sites start unoccupied). Writing the Lindbladian superoperator as $\mathcal{L} = \mathcal{L}_{\mathrm{coh}} + \mathcal{L}_D$ with $\mathcal{L}_{\mathrm{coh}}(X) = -i[\hat{H}, X]$ and $\mathcal{L}_D(X) = -\gamma(X - \mathcal{D}_{\mathrm{diag}}(X))$, any diagonal operator $X = \operatorname{diag}(\mathbf{P})$ obeys $\mathcal{L}_D(X) = 0$ and $\mathcal{L}_D(\mathcal{L}_{\mathrm{coh}}(X)) = -\gamma\mathcal{L}_{\mathrm{coh}}(X)$, giving $[\mathcal{L}_{\mathrm{coh}}, \mathcal{L}_D](X) = +\gamma\mathcal{L}_{\mathrm{coh}}(X) \neq 0$, in contrast to energy-eigenbasis Davies maps~\cite{Davies1974,Moroder2024}.

Consider a uniform $M$-site pure superposition $\hat{\rho}_A(0) = |\psi_S\rangle\langle\psi_S|$ ($D_A(0) = \log N$) against a uniform $M_B$-site diagonal mixture $\hat{\rho}_B(0)$ ($D_B(0) = \log(N/M_B)$) on the fast inner layer $u \equiv \gamma t = O(1)$ at $\gamma \gg J z_{\max}$. On this timescale, diffusive transport on $s = 2(J/\gamma)^2 u \to 0$ has not yet moved populations appreciably (note that setting $\hat{H} = 0$ destroys ergodicity, so this is strictly an inner-layer asymptotic approximation). Pure dephasing gives $\hat{\rho}_A(u) = e^{-u}|\psi_S\rangle\langle\psi_S| + (1 - e^{-u})\hat{I}_S/M + O(J/\gamma)$ and $\hat{\rho}_B(u) = \hat{\rho}_B(0) + O(J^2/\gamma^2)$. The nonzero eigenvalues of $\hat{\rho}_A(u)$ are $r_+(u) = e^{-u} + (1 - e^{-u})/M$ (multiplicity $1$) and $r_-(u) = (1 - e^{-u})/M$ (multiplicity $M - 1$), giving
\begin{equation}
S_{\mathrm{vN},A}^{\mathrm{fast}}(u) = -r_+(u)\log r_+(u) - (M - 1)r_-(u)\log r_-(u).
\label{eq:app_Sfast}
\end{equation}
Because $S_{\mathrm{vN},A}^{\mathrm{fast}}(u)$ rises monotonically from $0$ to $\log M$, a unique fast-layer root $S_{\mathrm{vN},A}^{\mathrm{fast}}(u^*) = \log M_B$ exists if and only if $2 \le M_B < M \le N$, yielding $u^* = 0.1627574768\dots$, $D(t^*) = \log 50 \approx 3.912023$, and $s^* = 2(J/\gamma)^2 u^* \to 0$ for regular $10\times 10$ pair $(2,5)$ ($M = 10$, $M_B = 2$).

\subsection{Weak-Dephasing Perturbation Theory and Solvable Small-Graph Benchmarks}\label{app:weak_dimer}

For $\gamma \ll J$, $L_{\mathrm{coh}}$ is normal with orthonormal eigenbasis $E_{\alpha\beta} = \operatorname{vec}(\mathbf{u}_\alpha\mathbf{u}_\beta^\top)$ and eigenvalues $i\omega_{\alpha\beta} = iJ(\theta_\alpha - \theta_\beta)$ ($\tau\mathbf{u}_\alpha = \theta_\alpha\mathbf{u}_\alpha$). Projecting $L_D = -\gamma(I_{N^2} - \mathcal{P})$ onto each Bohr-frequency subspace $\mathcal{H}_\omega$ gives first-order shifts $-\gamma(1 - g)$~\cite{Kato1995}, where $g \in [0, 1]$ are eigenvalues of the Gram matrix
\begin{equation}
\mathsf{M}^{(\omega)}_{(\alpha\beta),(\alpha'\beta')} = \langle\langle\mathcal{P}E_{\alpha\beta} | \mathcal{P}E_{\alpha'\beta'}\rangle\rangle = \sum_{i=1}^{N} u_\alpha(i)u_\beta(i)u_{\alpha'}(i)u_{\beta'}(i).
\label{eq:app_gram}
\end{equation}
For non-degenerate $\tau$, the zero-frequency block $\mathcal{H}_0$ reduces to the doubly stochastic transition matrix $\mathsf{T}_{\alpha\beta} = \sum_i |u_\alpha(i)|^2|u_\beta(i)|^2$; whenever distinct pairs share a nonzero Bohr frequency (e.g.\ $\theta_1 - \theta_2 = \theta_2 - \theta_3 = \sqrt{2}$ on $P_3$), off-diagonal entries of $\mathsf{M}^{(\omega)}$ must be retained.

\emph{Exact $N = 2$ dimer ($K_2$).} Expanding $\hat{\rho} = \frac{1}{2}(I_2 + \mathbf{r}\cdot\boldsymbol{\sigma})$ ($z = P_1 - P_2$) gives $\dot{x} = -\gamma x$ and $\frac{d}{dt}(z, -y)^\top = \bigl(\begin{smallmatrix}0 & 2J \\ -2J & -\gamma\end{smallmatrix}\bigr)(z, -y)^\top$, yielding eigenvalues $\{0, -\gamma, \lambda_+, \lambda_-\}$, Eq.~(\ref{eq:dimer_eigs}), and exceptional point $\gamma_{\mathrm{EP}} = 4J$ with $v_{\mathrm{EP}} = \frac{1}{2}(1, i, -i, -1)^\top$. Since $D(\hat{\rho}) = \frac{1+r}{2}\log(1+r) + \frac{1-r}{2}\log(1-r)$ increases strictly with $r = \|\mathbf{r}\|_2$ and every diagonal state $\mathbf{r}(0) = (0,0,z_0)$ evolves linearly as $\mathbf{r}(t) = z_0\mathbf{g}(t)$ with state-independent $\mathbf{g}(t) \neq \mathbf{0}$, no pair of diagonal initial states can cross at any $\gamma, J > 0$ (nor classically, where $r(t) = |z_0|e^{-2\kappa t}$). Conversely, $|+\rangle\langle +|$ ($r(t) = e^{-\gamma t}$) decays at rate $\gamma > |\operatorname{Re}\lambda_+|$, overtaking any mixed diagonal state for all $\gamma, J > 0$.

\emph{Minimal $N = 3$ graphs ($P_3$ and $K_3$).} On the open trimer $P_3$ ($1\text{--}2\text{--}3$), mirror symmetry ($1 \leftrightarrow 3$) factors the characteristic polynomial as
\begin{multline}
\det(\lambda I_9 - L_{P_3}) = \lambda(\lambda+\gamma)\bigl(\lambda^2 + \gamma\lambda + 2J^2\bigr)\bigl((\lambda+\gamma)^2 + 2J^2\bigr) \\
\times \bigl(\lambda^3 + 2\gamma\lambda^2 + (\gamma^2 + 8J^2)\lambda + 6J^2\gamma\bigr).
\label{eq:app_P3}
\end{multline}
The mirror-odd roots $\lambda_{\mathrm{odd},\pm} = \frac{1}{2}(-\gamma \pm \sqrt{\gamma^2 - 8J^2})$ have an exceptional point at $\gamma = 2\sqrt{2}J$, while the mirror-even cubic $p_{\mathrm{even}}(\lambda)$ has strictly negative discriminant for all $\gamma, J > 0$. For the monic shifted cubic $p_{\mathrm{even}}(\zeta + \operatorname{Re}\lambda_{\mathrm{odd},+}) = \zeta^3 + b_2\zeta^2 + b_1\zeta + b_0$, all coefficients $b_2, b_1, b_0$ are strictly positive in both regimes: for $\gamma \le 2\sqrt{2}J$ ($\operatorname{Re}\lambda_{\mathrm{odd},+} = -\gamma/2$), the Hurwitz determinant is $H_2 = b_2 b_1 - b_0 = 2J^2\gamma > 0$; for $\gamma > 2\sqrt{2}J$ ($\lambda_{\mathrm{odd},+} = -r$ with $r \in (0, \sqrt{2}J)$ and $\gamma = r + 2J^2/r$), $b_2 = (4J^2 - r^2)/r$, $b_1 = 4J^2(J^2 + r^2)/r^2$, $b_0 = 2J^2(4J^2 - r^2)/r$, and $H_2 = 2J^2(4J^2 - r^2)(2J^2 + r^2)/r^3 > 0$. By the Routh--Hurwitz criterion, $\operatorname{Re}\lambda_{\mathrm{even}} < \operatorname{Re}\lambda_{\mathrm{odd},+}$ holds strictly for every $\gamma, J > 0$. Thus $|2\rangle\langle 2|$ (mirror-even) overtakes any mirror-asymmetric diagonal mixture across all $\gamma/J \in (0, \infty)$ (for $\hat{\rho}_B(0) = \frac{1}{2}(|1\rangle\langle 1| + |2\rangle\langle 2|)$, $s^* = 0.3441$ classically). By contrast, on $K_3$ ($\mu_1 = \mu_2 = 3$), uniform Markov contraction $\mathbf{P}^{\mathrm{cl}}(s) - \mathbf{P}^{(S)} = e^{-3s}(\mathbf{P}^{\mathrm{cl}}(0) - \mathbf{P}^{(S)})$ forbids crossings in every homogeneous norm ($\ell_1, \ell_2$) while still permitting non-spectral crossings in non-homogeneous relative entropy.

\subsection{Stochastic Coupled-Waveguide Isomorphism}\label{app:waveguide_iso}

Writing Eq.~(\ref{eq:classical_waveguide_sde}) as the Stratonovich SDE $d\alpha_k = iJ\sum_m \tau_{k,m}\alpha_m\,dt - i\sqrt{\gamma}\,\alpha_k \circ dW_k(t)$ with independent standard real Wiener processes ($dW_k dW_l = \delta_{k,l}\,dt$) and converting $-i\sqrt{\gamma}\,\alpha_k \circ dW_k$ to It\^o form adds the drift $-\frac{\gamma}{2}\alpha_k\,dt$:
\begin{equation}
d\alpha_k = \left(iJ\sum_{m=1}^{N}\tau_{k,m}\alpha_m - \frac{\gamma}{2}\alpha_k\right)dt - i\sqrt{\gamma}\,\alpha_k\,dW_k.
\label{eq:app_ito}
\end{equation}
By It\^o's product rule, $d(\alpha_k\alpha_l^*) = (d\alpha_k)\alpha_l^* + \alpha_k(d\alpha_l^*) + \gamma\delta_{k,l}\alpha_k\alpha_l^*\,dt$. Summing $k = l$ cancels the Hamiltonian and linear noise terms and gives $(-\frac{\gamma}{2} - \frac{\gamma}{2} + \gamma)|\alpha_k|^2 dt = 0$, proving pathwise power conservation $\sum_k |\alpha_k(t)|^2 = 1$. Averaging eliminates the zero-mean It\^o martingale terms and yields
\begin{equation}
\frac{d\mathcal{C}_{k,l}}{dt} = iJ\sum_{m=1}^{N}\bigl(\tau_{k,m}\mathcal{C}_{m,l} - \mathcal{C}_{k,m}\tau_{m,l}\bigr) - \gamma(1 - \delta_{k,l})\mathcal{C}_{k,l},
\label{eq:app_corr}
\end{equation}
identical to Eq.~(\ref{eq:lindblad_elements}) (matching the $J = 0$ check $\overline{e^{-i(\Phi_k-\Phi_l)}} = e^{-\frac{1}{2}(2\gamma t)} = e^{-\gamma t}$). Likewise, the bosonic adjoint Lindbladian of Eq.~(\ref{eq:lindblad_op}) acting on $\hat{O}_{k,l} = \hat{a}_l^\dagger\hat{a}_k$ yields $\mathcal{L}^\dagger(\hat{O}_{k,l}) = iJ\sum_m(\tau_{k,m}\hat{O}_{m,l} - \hat{O}_{k,m}\tau_{m,l}) - \gamma(1-\delta_{k,l})\hat{O}_{k,l}$, establishing exact one-body equivalence for any bosonic state.

\end{appendices}

\bibliography{refs}


\begin{thebibliography}{63}
\ifx \bisbn   \undefined \def \bisbn  #1{ISBN #1}\fi
\ifx \binits  \undefined \def \binits#1{#1}\fi
\ifx \bauthor  \undefined \def \bauthor#1{#1}\fi
\ifx \batitle  \undefined \def \batitle#1{#1}\fi
\ifx \bjtitle  \undefined \def \bjtitle#1{#1}\fi
\ifx \bvolume  \undefined \def \bvolume#1{\textbf{#1}}\fi
\ifx \byear  \undefined \def \byear#1{#1}\fi
\ifx \bissue  \undefined \def \bissue#1{#1}\fi
\ifx \bfpage  \undefined \def \bfpage#1{#1}\fi
\ifx \blpage  \undefined \def \blpage #1{#1}\fi
\ifx \burl  \undefined \def \burl#1{\textsf{#1}}\fi
\ifx \doiurl  \undefined \def \doiurl#1{\url{https://doi.org/#1}}\fi
\ifx \betal  \undefined \def \betal{\textit{et al.}}\fi
\ifx \binstitute  \undefined \def \binstitute#1{#1}\fi
\ifx \binstitutionaled  \undefined \def \binstitutionaled#1{#1}\fi
\ifx \bctitle  \undefined \def \bctitle#1{#1}\fi
\ifx \beditor  \undefined \def \beditor#1{#1}\fi
\ifx \bpublisher  \undefined \def \bpublisher#1{#1}\fi
\ifx \bbtitle  \undefined \def \bbtitle#1{#1}\fi
\ifx \bedition  \undefined \def \bedition#1{#1}\fi
\ifx \bseriesno  \undefined \def \bseriesno#1{#1}\fi
\ifx \blocation  \undefined \def \blocation#1{#1}\fi
\ifx \bsertitle  \undefined \def \bsertitle#1{#1}\fi
\ifx \bsnm \undefined \def \bsnm#1{#1}\fi
\ifx \bsuffix \undefined \def \bsuffix#1{#1}\fi
\ifx \bparticle \undefined \def \bparticle#1{#1}\fi
\ifx \barticle \undefined \def \barticle#1{#1}\fi
\bibcommenthead
\ifx \bconfdate \undefined \def \bconfdate #1{#1}\fi
\ifx \botherref \undefined \def \botherref #1{#1}\fi
\ifx \url \undefined \def \url#1{\textsf{#1}}\fi
\ifx \bchapter \undefined \def \bchapter#1{#1}\fi
\ifx \bbook \undefined \def \bbook#1{#1}\fi
\ifx \bcomment \undefined \def \bcomment#1{#1}\fi
\ifx \oauthor \undefined \def \oauthor#1{#1}\fi
\ifx \citeauthoryear \undefined \def \citeauthoryear#1{#1}\fi
\ifx \endbibitem  \undefined \def \endbibitem {}\fi
\ifx \bconflocation  \undefined \def \bconflocation#1{#1}\fi
\ifx \arxivurl  \undefined \def \arxivurl#1{\textsf{#1}}\fi
\csname PreBibitemsHook\endcsname

\bibitem[\protect\citeauthoryear{Mpemba and Osborne}{1969}]{Mpemba1969}
\begin{barticle}
\bauthor{\bsnm{Mpemba}, \binits{E.B.}},
\bauthor{\bsnm{Osborne}, \binits{D.G.}}:
\batitle{Cool?}
\bjtitle{Physics Education}
\bvolume{4}(\bissue{3}),
\bfpage{172}--\blpage{175}
(\byear{1969})
\doiurl{10.1088/0031-9120/4/3/312}
\end{barticle}
\endbibitem

\bibitem[\protect\citeauthoryear{Lu and Raz}{2017}]{Lu2017}
\begin{barticle}
\bauthor{\bsnm{Lu}, \binits{Z.}},
\bauthor{\bsnm{Raz}, \binits{O.}}:
\batitle{Nonequilibrium thermodynamics of the {Markovian} {Mpemba} effect and
  its inverse}.
\bjtitle{Proceedings of the National Academy of Sciences}
\bvolume{114},
\bfpage{5083}--\blpage{5088}
(\byear{2017})
\doiurl{10.1073/pnas.1701264114}
\end{barticle}
\endbibitem

\bibitem[\protect\citeauthoryear{Klich et~al.}{2019}]{Klich2019}
\begin{barticle}
\bauthor{\bsnm{Klich}, \binits{I.}},
\bauthor{\bsnm{Raz}, \binits{O.}},
\bauthor{\bsnm{Hirschberg}, \binits{O.}},
\bauthor{\bsnm{Vucelja}, \binits{M.}}:
\batitle{Mpemba index and anomalous relaxation}.
\bjtitle{Physical Review X}
\bvolume{9},
\bfpage{021060}
(\byear{2019})
\doiurl{10.1103/PhysRevX.9.021060}
\end{barticle}
\endbibitem

\bibitem[\protect\citeauthoryear{Kumar and Bechhoefer}{2020}]{Kumar2020}
\begin{barticle}
\bauthor{\bsnm{Kumar}, \binits{A.}},
\bauthor{\bsnm{Bechhoefer}, \binits{J.}}:
\batitle{Exponentially faster cooling in a colloidal system}.
\bjtitle{Nature}
\bvolume{584},
\bfpage{64}--\blpage{68}
(\byear{2020})
\doiurl{10.1038/s41586-020-2560-x}
\end{barticle}
\endbibitem

\bibitem[\protect\citeauthoryear{Ares et~al.}{2025}]{AresReview2025}
\begin{barticle}
\bauthor{\bsnm{Ares}, \binits{F.}},
\bauthor{\bsnm{Calabrese}, \binits{P.}},
\bauthor{\bsnm{Murciano}, \binits{S.}}:
\batitle{The quantum {Mpemba} effects}.
\bjtitle{Nature Reviews Physics}
\bvolume{7},
\bfpage{451}--\blpage{460}
(\byear{2025})
\doiurl{10.1038/s42254-025-00838-0}
\end{barticle}
\endbibitem

\bibitem[\protect\citeauthoryear{Caldas and Pires}{2026}]{Caldas}
\begin{barticle}
\bauthor{\bsnm{Caldas}, \binits{E.L.}},
\bauthor{\bsnm{Pires}, \binits{D.P.}}:
\batitle{Exponentially accelerated relaxation and quantum {Mpemba} effect in
  open quantum systems}.
\bjtitle{Physical Review A}
\bvolume{114},
\bfpage{012418}
(\byear{2026})
\doiurl{10.1103/7gsd-21tb}
\end{barticle}
\endbibitem

\bibitem[\protect\citeauthoryear{Carollo et~al.}{2021}]{Carollo2021}
\begin{barticle}
\bauthor{\bsnm{Carollo}, \binits{F.}},
\bauthor{\bsnm{Lasanta}, \binits{A.}},
\bauthor{\bsnm{Lesanovsky}, \binits{I.}}:
\batitle{Exponentially accelerated approach to stationarity in {Markovian} open
  quantum systems through the {Mpemba} effect}.
\bjtitle{Physical Review Letters}
\bvolume{127},
\bfpage{060401}
(\byear{2021})
\doiurl{10.1103/PhysRevLett.127.060401}
\end{barticle}
\endbibitem

\bibitem[\protect\citeauthoryear{Kochsiek et~al.}{2022}]{Kochsiek2022}
\begin{barticle}
\bauthor{\bsnm{Kochsiek}, \binits{S.}},
\bauthor{\bsnm{Carollo}, \binits{F.}},
\bauthor{\bsnm{Lesanovsky}, \binits{I.}}:
\batitle{Accelerating the approach of dissipative quantum spin systems towards
  stationarity through global spin rotations}.
\bjtitle{Physical Review A}
\bvolume{106},
\bfpage{012207}
(\byear{2022})
\doiurl{10.1103/PhysRevA.106.012207}
\end{barticle}
\endbibitem

\bibitem[\protect\citeauthoryear{Ares et~al.}{2023}]{Ares2023}
\begin{barticle}
\bauthor{\bsnm{Ares}, \binits{F.}},
\bauthor{\bsnm{Murciano}, \binits{S.}},
\bauthor{\bsnm{Calabrese}, \binits{P.}}:
\batitle{Entanglement asymmetry as a probe of symmetry breaking}.
\bjtitle{Nature Communications}
\bvolume{14},
\bfpage{2036}
(\byear{2023})
\doiurl{10.1038/s41467-023-37747-8}
\end{barticle}
\endbibitem

\bibitem[\protect\citeauthoryear{Joshi et~al.}{2024}]{Joshi2024}
\begin{barticle}
\bauthor{\bsnm{Joshi}, \binits{L.K.}},
\bauthor{\bsnm{Franke}, \binits{J.}},
\bauthor{\bsnm{Rath}, \binits{A.}},
\bauthor{\bsnm{Ares}, \binits{F.}},
\bauthor{\bsnm{Murciano}, \binits{S.}},
\bauthor{\bsnm{Kranzl}, \binits{F.}},
\bauthor{\bsnm{Blatt}, \binits{R.}},
\bauthor{\bsnm{Zoller}, \binits{P.}},
\bauthor{\bsnm{Vermersch}, \binits{B.}},
\bauthor{\bsnm{Calabrese}, \binits{P.}},
\bauthor{\bsnm{Roos}, \binits{C.F.}},
\bauthor{\bsnm{Joshi}, \binits{M.K.}}:
\batitle{Observing the quantum {Mpemba} effect in quantum simulations}.
\bjtitle{Physical Review Letters}
\bvolume{133},
\bfpage{010402}
(\byear{2024})
\doiurl{10.1103/PhysRevLett.133.010402}
\end{barticle}
\endbibitem

\bibitem[\protect\citeauthoryear{Zhang et~al.}{2025}]{Zhang2025}
\begin{barticle}
\bauthor{\bsnm{Zhang}, \binits{J.}},
\bauthor{\bsnm{Xia}, \binits{G.}},
\bauthor{\bsnm{Wu}, \binits{C.-W.}},
\bauthor{\bsnm{Chen}, \binits{T.}},
\bauthor{\bsnm{Zhang}, \binits{Q.}},
\bauthor{\bsnm{Xie}, \binits{Y.}},
\bauthor{\bsnm{Su}, \binits{W.-B.}},
\bauthor{\bsnm{Wu}, \binits{W.}},
\bauthor{\bsnm{Qiu}, \binits{C.-W.}},
\bauthor{\bsnm{Chen}, \binits{P.-X.}},
\bauthor{\bsnm{Li}, \binits{W.}},
\bauthor{\bsnm{Jing}, \binits{H.}},
\bauthor{\bsnm{Zhou}, \binits{Y.-L.}}:
\batitle{Observation of quantum strong {Mpemba} effect}.
\bjtitle{Nature Communications}
\bvolume{16},
\bfpage{301}
(\byear{2025})
\doiurl{10.1038/s41467-024-54303-0}
\end{barticle}
\endbibitem

\bibitem[\protect\citeauthoryear{Chatterjee et~al.}{2023}]{Chatterjee2023}
\begin{barticle}
\bauthor{\bsnm{Chatterjee}, \binits{A.K.}},
\bauthor{\bsnm{Takada}, \binits{S.}},
\bauthor{\bsnm{Hayakawa}, \binits{H.}}:
\batitle{Quantum {Mpemba} effect in a quantum dot with reservoirs}.
\bjtitle{Physical Review Letters}
\bvolume{131},
\bfpage{080402}
(\byear{2023})
\doiurl{10.1103/PhysRevLett.131.080402}
\end{barticle}
\endbibitem

\bibitem[\protect\citeauthoryear{Moroder et~al.}{2024}]{Moroder2024}
\begin{barticle}
\bauthor{\bsnm{Moroder}, \binits{M.}},
\bauthor{\bsnm{Culhane}, \binits{O.}},
\bauthor{\bsnm{Zawadzki}, \binits{K.}},
\bauthor{\bsnm{Goold}, \binits{J.}}:
\batitle{Thermodynamics of the quantum {Mpemba} effect}.
\bjtitle{Physical Review Letters}
\bvolume{133},
\bfpage{140404}
(\byear{2024})
\doiurl{10.1103/PhysRevLett.133.140404}
\end{barticle}
\endbibitem

\bibitem[\protect\citeauthoryear{Longhi}{2024a}]{Longhi2024}
\begin{barticle}
\bauthor{\bsnm{Longhi}, \binits{S.}}:
\batitle{Photonic {Mpemba} effect}.
\bjtitle{Optics Letters}
\bvolume{49},
\bfpage{5188}--\blpage{5191}
(\byear{2024})
\doiurl{10.1364/OL.532503}
\end{barticle}
\endbibitem

\bibitem[\protect\citeauthoryear{Longhi}{2024b}]{Longhi2024bosonic}
\begin{barticle}
\bauthor{\bsnm{Longhi}, \binits{S.}}:
\batitle{Bosonic {Mpemba} effect with non-classical states of light}.
\bjtitle{APL Quantum}
\bvolume{1},
\bfpage{046110}
(\byear{2024})
\doiurl{10.1063/5.0234457}
\end{barticle}
\endbibitem

\bibitem[\protect\citeauthoryear{M{\"u}lken and Blumen}{2011}]{Mulken2011}
\begin{barticle}
\bauthor{\bsnm{M{\"u}lken}, \binits{O.}},
\bauthor{\bsnm{Blumen}, \binits{A.}}:
\batitle{Continuous-time quantum walks: Models for coherent transport on
  complex networks}.
\bjtitle{Physics Reports}
\bvolume{502}(\bissue{2--3}),
\bfpage{37}--\blpage{87}
(\byear{2011})
\doiurl{10.1016/j.physrep.2011.01.002}
\end{barticle}
\endbibitem

\bibitem[\protect\citeauthoryear{Plenio and Huelga}{2008}]{Plenio2008}
\begin{barticle}
\bauthor{\bsnm{Plenio}, \binits{M.B.}},
\bauthor{\bsnm{Huelga}, \binits{S.F.}}:
\batitle{Dephasing-assisted transport: quantum networks and biomolecules}.
\bjtitle{New Journal of Physics}
\bvolume{10}(\bissue{11}),
\bfpage{113019}
(\byear{2008})
\doiurl{10.1088/1367-2630/10/11/113019}
\end{barticle}
\endbibitem

\bibitem[\protect\citeauthoryear{Hata and Nakao}{2017}]{Hata2017}
\begin{barticle}
\bauthor{\bsnm{Hata}, \binits{S.}},
\bauthor{\bsnm{Nakao}, \binits{H.}}:
\batitle{Localization of {Laplacian} eigenvectors on random networks}.
\bjtitle{Scientific Reports}
\bvolume{7},
\bfpage{1121}
(\byear{2017})
\doiurl{10.1038/s41598-017-01010-0}
\end{barticle}
\endbibitem

\bibitem[\protect\citeauthoryear{Tang et~al.}{2018}]{tang2018}
\begin{barticle}
\bauthor{\bsnm{Tang}, \binits{H.}},
\bauthor{\bsnm{Lin}, \binits{X.-F.}},
\bauthor{\bsnm{Feng}, \binits{Z.}},
\bauthor{\bsnm{Chen}, \binits{J.-Y.}},
\bauthor{\bsnm{Gao}, \binits{J.}},
\bauthor{\bsnm{Sun}, \binits{K.}},
\bauthor{\bsnm{Wang}, \binits{C.-Y.}},
\bauthor{\bsnm{Lai}, \binits{P.-C.}},
\bauthor{\bsnm{Xu}, \binits{X.-Y.}},
\bauthor{\bsnm{Wang}, \binits{Y.}},
\bauthor{\bsnm{Qiao}, \binits{L.-F.}},
\bauthor{\bsnm{Yang}, \binits{A.-L.}},
\bauthor{\bsnm{Jin}, \binits{X.-M.}}:
\batitle{Experimental two-dimensional quantum walk on a photonic chip}.
\bjtitle{Science Advances}
\bvolume{4},
\bfpage{3174}
(\byear{2018})
\doiurl{10.1126/sciadv.aat3174}
\end{barticle}
\endbibitem

\bibitem[\protect\citeauthoryear{Lindblad}{1976}]{lindblad1976}
\begin{barticle}
\bauthor{\bsnm{Lindblad}, \binits{G.}}:
\batitle{On the generators of quantum dynamical semigroups}.
\bjtitle{Communications in Mathematical Physics}
\bvolume{48},
\bfpage{119}--\blpage{130}
(\byear{1976})
\doiurl{10.1007/BF01608499}
\end{barticle}
\endbibitem

\bibitem[\protect\citeauthoryear{Gorini et~al.}{1976}]{gks1976}
\begin{barticle}
\bauthor{\bsnm{Gorini}, \binits{V.}},
\bauthor{\bsnm{Kossakowski}, \binits{A.}},
\bauthor{\bsnm{Sudarshan}, \binits{E.C.G.}}:
\batitle{Completely positive dynamical semigroups of {N}-level systems}.
\bjtitle{Journal of Mathematical Physics}
\bvolume{17},
\bfpage{821}--\blpage{825}
(\byear{1976})
\doiurl{10.1063/1.522979}
\end{barticle}
\endbibitem

\bibitem[\protect\citeauthoryear{Breuer and Petruccione}{2002}]{breuer2002}
\begin{bbook}
\bauthor{\bsnm{Breuer}, \binits{H.-P.}},
\bauthor{\bsnm{Petruccione}, \binits{F.}}:
\bbtitle{The Theory of Open Quantum Systems}.
\bpublisher{Oxford University Press},
\blocation{Oxford}
(\byear{2002})
\end{bbook}
\endbibitem

\bibitem[\protect\citeauthoryear{Whitfield et~al.}{2010}]{Whitfield2010}
\begin{barticle}
\bauthor{\bsnm{Whitfield}, \binits{J.D.}},
\bauthor{\bsnm{Rodr{\'i}guez-Rosario}, \binits{C.A.}},
\bauthor{\bsnm{Aspuru-Guzik}, \binits{A.}}:
\batitle{Quantum stochastic walks: A generalization of classical random walks
  and quantum walks}.
\bjtitle{Physical Review A}
\bvolume{81},
\bfpage{022323}
(\byear{2010})
\doiurl{10.1103/PhysRevA.81.022323}
\end{barticle}
\endbibitem

\bibitem[\protect\citeauthoryear{Vedral}{2002}]{vedral2002}
\begin{barticle}
\bauthor{\bsnm{Vedral}, \binits{V.}}:
\batitle{The role of relative entropy in quantum information theory}.
\bjtitle{Reviews of Modern Physics}
\bvolume{74},
\bfpage{197}--\blpage{234}
(\byear{2002})
\doiurl{10.1103/RevModPhys.74.197}
\end{barticle}
\endbibitem

\bibitem[\protect\citeauthoryear{{von Neumann}}{1955}]{neumann}
\begin{bbook}
\bauthor{\bsnm{{von Neumann}}, \binits{J.}}:
\bbtitle{Mathematical Foundations of Quantum Mechanics}.
\bpublisher{Princeton University Press},
\blocation{Princeton}
(\byear{1955})
\end{bbook}
\endbibitem

\bibitem[\protect\citeauthoryear{Gyamfi}{2020}]{gyamfi2020}
\begin{barticle}
\bauthor{\bsnm{Gyamfi}, \binits{J.A.}}:
\batitle{Fundamentals of quantum mechanics in {Liouville} space}.
\bjtitle{European Journal of Physics}
\bvolume{41},
\bfpage{063002}
(\byear{2020})
\doiurl{10.1088/1361-6404/ab9fdd}
\end{barticle}
\endbibitem

\bibitem[\protect\citeauthoryear{Minganti et~al.}{2018}]{minganti2018}
\begin{barticle}
\bauthor{\bsnm{Minganti}, \binits{F.}},
\bauthor{\bsnm{Biella}, \binits{A.}},
\bauthor{\bsnm{Bartolo}, \binits{N.}},
\bauthor{\bsnm{Ciuti}, \binits{C.}}:
\batitle{Spectral theory of {Liouvillians} for dissipative phase transitions}.
\bjtitle{Physical Review A}
\bvolume{98},
\bfpage{042118}
(\byear{2018})
\doiurl{10.1103/PhysRevA.98.042118}
\end{barticle}
\endbibitem

\bibitem[\protect\citeauthoryear{Kessler et~al.}{2012}]{kessler2012}
\begin{barticle}
\bauthor{\bsnm{Kessler}, \binits{E.M.}},
\bauthor{\bsnm{Giedke}, \binits{G.}},
\bauthor{\bsnm{Imamoglu}, \binits{A.}},
\bauthor{\bsnm{Yelin}, \binits{S.F.}},
\bauthor{\bsnm{Lukin}, \binits{M.D.}},
\bauthor{\bsnm{Cirac}, \binits{J.I.}}:
\batitle{Dissipative phase transition in a central spin system}.
\bjtitle{Physical Review A}
\bvolume{86},
\bfpage{012116}
(\byear{2012})
\doiurl{10.1103/PhysRevA.86.012116}
\end{barticle}
\endbibitem

\bibitem[\protect\citeauthoryear{Fiedler}{1973}]{fiedler1973}
\begin{barticle}
\bauthor{\bsnm{Fiedler}, \binits{M.}}:
\batitle{Algebraic connectivity of graphs}.
\bjtitle{Czechoslovak Mathematical Journal}
\bvolume{23}(\bissue{2}),
\bfpage{298}--\blpage{305}
(\byear{1973})
\doiurl{10.21136/cmj.1973.101168}
\end{barticle}
\endbibitem

\bibitem[\protect\citeauthoryear{Barth\'el\'emy and Amaral}{1999}]{barthelemy}
\begin{barticle}
\bauthor{\bsnm{Barth\'el\'emy}, \binits{M.}},
\bauthor{\bsnm{Amaral}, \binits{L.A.N.}}:
\batitle{Small-world networks: Evidence for a crossover picture}.
\bjtitle{Physical Review Letters}
\bvolume{82},
\bfpage{3180}--\blpage{3183}
(\byear{1999})
\doiurl{10.1103/PhysRevLett.82.3180}
\end{barticle}
\endbibitem

\bibitem[\protect\citeauthoryear{Newman and Watts}{1999}]{newman}
\begin{barticle}
\bauthor{\bsnm{Newman}, \binits{M.E.J.}},
\bauthor{\bsnm{Watts}, \binits{D.J.}}:
\batitle{Renormalization group analysis of the small-world network model}.
\bjtitle{Physics Letters A}
\bvolume{263},
\bfpage{341}--\blpage{346}
(\byear{1999})
\doiurl{10.1016/S0375-9601(99)00757-4}
\end{barticle}
\endbibitem

\bibitem[\protect\citeauthoryear{Kleinberg}{2000}]{kleinberg}
\begin{barticle}
\bauthor{\bsnm{Kleinberg}, \binits{J.M.}}:
\batitle{Navigation in a small world}.
\bjtitle{Nature}
\bvolume{406},
\bfpage{845}
(\byear{2000})
\doiurl{10.1038/35022643}
\end{barticle}
\endbibitem

\bibitem[\protect\citeauthoryear{Watts and Strogatz}{1998}]{watts1998}
\begin{barticle}
\bauthor{\bsnm{Watts}, \binits{D.J.}},
\bauthor{\bsnm{Strogatz}, \binits{S.H.}}:
\batitle{Collective dynamics of `small-world' networks}.
\bjtitle{Nature}
\bvolume{393},
\bfpage{440}--\blpage{442}
(\byear{1998})
\doiurl{10.1038/30918}
\end{barticle}
\endbibitem

\bibitem[\protect\citeauthoryear{Farkas et~al.}{2001}]{farkas}
\begin{barticle}
\bauthor{\bsnm{Farkas}, \binits{I.J.}},
\bauthor{\bsnm{Der\'enyi}, \binits{I.}},
\bauthor{\bsnm{Barab\'asi}, \binits{A.-L.}},
\bauthor{\bsnm{Vicsek}, \binits{T.}}:
\batitle{Spectra of ``real-world'' graphs: Beyond the semicircle law}.
\bjtitle{Physical Review E}
\bvolume{64},
\bfpage{026704}
(\byear{2001})
\doiurl{10.1103/PhysRevE.64.026704}
\end{barticle}
\endbibitem

\bibitem[\protect\citeauthoryear{Blondel et~al.}{2008}]{blondel}
\begin{barticle}
\bauthor{\bsnm{Blondel}, \binits{V.D.}},
\bauthor{\bsnm{Guillaume}, \binits{J.-L.}},
\bauthor{\bsnm{Lambiotte}, \binits{R.}},
\bauthor{\bsnm{Lefebvre}, \binits{E.}}:
\batitle{Fast unfolding of communities in large networks}.
\bjtitle{Journal of Statistical Mechanics: Theory and Experiment}
\bvolume{2008},
\bfpage{10008}
(\byear{2008})
\doiurl{10.1088/1742-5468/2008/10/P10008}
\end{barticle}
\endbibitem

\bibitem[\protect\citeauthoryear{Christodoulides
  et~al.}{2003}]{Christodoulides2003}
\begin{barticle}
\bauthor{\bsnm{Christodoulides}, \binits{D.N.}},
\bauthor{\bsnm{Lederer}, \binits{F.}},
\bauthor{\bsnm{Silberberg}, \binits{Y.}}:
\batitle{Discretizing light behaviour in linear and nonlinear waveguide
  lattices}.
\bjtitle{Nature}
\bvolume{424},
\bfpage{817}--\blpage{823}
(\byear{2003})
\doiurl{10.1038/nature01936}
\end{barticle}
\endbibitem

\bibitem[\protect\citeauthoryear{Haken and Strobl}{1973}]{Haken1973}
\begin{barticle}
\bauthor{\bsnm{Haken}, \binits{H.}},
\bauthor{\bsnm{Strobl}, \binits{G.}}:
\batitle{An exactly solvable model for coherent and incoherent exciton motion}.
\bjtitle{Zeitschrift f{\"u}r Physik}
\bvolume{262}(\bissue{2}),
\bfpage{135}--\blpage{148}
(\byear{1973})
\doiurl{10.1007/BF01399723}
\end{barticle}
\endbibitem

\bibitem[\protect\citeauthoryear{Bromberg et~al.}{2009}]{Bromberg2009}
\begin{barticle}
\bauthor{\bsnm{Bromberg}, \binits{Y.}},
\bauthor{\bsnm{Lahini}, \binits{Y.}},
\bauthor{\bsnm{Morandotti}, \binits{R.}},
\bauthor{\bsnm{Silberberg}, \binits{Y.}}:
\batitle{Quantum and classical correlations in waveguide lattices}.
\bjtitle{Physical Review Letters}
\bvolume{102},
\bfpage{253904}
(\byear{2009})
\doiurl{10.1103/PhysRevLett.102.253904}
\end{barticle}
\endbibitem

\bibitem[\protect\citeauthoryear{Biggerstaff et~al.}{2016}]{Biggerstaff2016}
\begin{barticle}
\bauthor{\bsnm{Biggerstaff}, \binits{D.N.}},
\bauthor{\bsnm{Heilmann}, \binits{R.}},
\bauthor{\bsnm{Zecevik}, \binits{A.A.}},
\bauthor{\bsnm{Gr{\"a}fe}, \binits{M.}},
\bauthor{\bsnm{Broome}, \binits{M.A.}},
\bauthor{\bsnm{Fedrizzi}, \binits{A.}},
\bauthor{\bsnm{Nolte}, \binits{S.}},
\bauthor{\bsnm{Szameit}, \binits{A.}},
\bauthor{\bsnm{White}, \binits{A.G.}},
\bauthor{\bsnm{Kassal}, \binits{I.}}:
\batitle{Enhancing coherent transport in a photonic network using controllable
  decoherence}.
\bjtitle{Nature Communications}
\bvolume{7},
\bfpage{11282}
(\byear{2016})
\doiurl{10.1038/ncomms11282}
\end{barticle}
\endbibitem

\bibitem[\protect\citeauthoryear{Harris et~al.}{2017}]{Harris2017}
\begin{barticle}
\bauthor{\bsnm{Harris}, \binits{N.C.}},
\bauthor{\bsnm{Steinbrecher}, \binits{G.R.}},
\bauthor{\bsnm{Prabhu}, \binits{M.}},
\bauthor{\bsnm{Lahini}, \binits{Y.}},
\bauthor{\bsnm{Mower}, \binits{J.}},
\bauthor{\bsnm{Bunandar}, \binits{D.}},
\bauthor{\bsnm{Chen}, \binits{C.}},
\bauthor{\bsnm{Wong}, \binits{F.N.C.}},
\bauthor{\bsnm{Baehr-Jones}, \binits{T.}},
\bauthor{\bsnm{Hochberg}, \binits{M.}},
\bauthor{\bsnm{Lloyd}, \binits{S.}},
\bauthor{\bsnm{Englund}, \binits{D.}}:
\batitle{Quantum transport simulations in a programmable nanophotonic
  processor}.
\bjtitle{Nature Photonics}
\bvolume{11},
\bfpage{447}--\blpage{452}
(\byear{2017})
\doiurl{10.1038/nphoton.2017.95}
\end{barticle}
\endbibitem

\bibitem[\protect\citeauthoryear{Bressanini et~al.}{2022}]{Bressanini2022}
\begin{barticle}
\bauthor{\bsnm{Bressanini}, \binits{G.}},
\bauthor{\bsnm{Benedetti}, \binits{C.}},
\bauthor{\bsnm{Paris}, \binits{M.G.A.}}:
\batitle{Decoherence and classicalization of continuous-time quantum walks on
  graphs}.
\bjtitle{Quantum Information Processing}
\bvolume{21},
\bfpage{317}
(\byear{2022})
\doiurl{10.1007/s11128-022-03647-x}
\end{barticle}
\endbibitem

\bibitem[\protect\citeauthoryear{Esposito and Gaspard}{2005}]{Esposito2005}
\begin{barticle}
\bauthor{\bsnm{Esposito}, \binits{M.}},
\bauthor{\bsnm{Gaspard}, \binits{P.}}:
\batitle{Emergence of diffusion in finite quantum systems}.
\bjtitle{Physical Review B}
\bvolume{71},
\bfpage{214302}
(\byear{2005})
\doiurl{10.1103/PhysRevB.71.214302}
\end{barticle}
\endbibitem

\bibitem[\protect\citeauthoryear{Wu et~al.}{2012}]{Wu2012}
\begin{barticle}
\bauthor{\bsnm{Wu}, \binits{J.}},
\bauthor{\bsnm{Liu}, \binits{F.}},
\bauthor{\bsnm{Ma}, \binits{J.}},
\bauthor{\bsnm{Silbey}, \binits{R.J.}},
\bauthor{\bsnm{Cao}, \binits{J.}}:
\batitle{Efficient energy transfer in light-harvesting systems:
  Quantum-classical comparison, flux network, and robustness analysis}.
\bjtitle{Journal of Chemical Physics}
\bvolume{137},
\bfpage{174111}
(\byear{2012})
\doiurl{10.1063/1.4762839}
\end{barticle}
\endbibitem

\bibitem[\protect\citeauthoryear{McGraw and Menzinger}{2008}]{McGraw2008}
\begin{barticle}
\bauthor{\bsnm{McGraw}, \binits{P.N.}},
\bauthor{\bsnm{Menzinger}, \binits{M.}}:
\batitle{{Laplacian} spectra as a diagnostic tool for network structure and
  dynamics}.
\bjtitle{Physical Review E}
\bvolume{77},
\bfpage{031102}
(\byear{2008})
\doiurl{10.1103/PhysRevE.77.031102}
\end{barticle}
\endbibitem

\bibitem[\protect\citeauthoryear{Chung}{1997}]{Chung1997}
\begin{bbook}
\bauthor{\bsnm{Chung}, \binits{F.R.K.}}:
\bbtitle{Spectral Graph Theory}.
\bsertitle{CBMS Regional Conference Series in Mathematics},
vol. \bseriesno{92}.
\bpublisher{American Mathematical Society},
\blocation{Providence, RI}
(\byear{1997})
\end{bbook}
\endbibitem

\bibitem[\protect\citeauthoryear{Liang et~al.}{2025}]{Liang2025}
\begin{barticle}
\bauthor{\bsnm{Liang}, \binits{Y.}},
\bauthor{\bsnm{Xie}, \binits{C.}},
\bauthor{\bsnm{Guo}, \binits{Z.}},
\bauthor{\bsnm{Huang}, \binits{P.}},
\bauthor{\bsnm{Huang}, \binits{W.}},
\bauthor{\bsnm{Liu}, \binits{Y.}},
\bauthor{\bsnm{Qiu}, \binits{J.}},
\bauthor{\bsnm{Sun}, \binits{X.}},
\bauthor{\bsnm{Wang}, \binits{Z.}},
\bauthor{\bsnm{Yang}, \binits{X.}},
\bauthor{\bsnm{Zhang}, \binits{J.}},
\bauthor{\bsnm{Zhang}, \binits{J.}},
\bauthor{\bsnm{Zhang}, \binits{L.}},
\bauthor{\bsnm{Chu}, \binits{J.}},
\bauthor{\bsnm{Guo}, \binits{W.}},
\bauthor{\bsnm{Jiang}, \binits{J.}},
\bauthor{\bsnm{Linpeng}, \binits{X.}},
\bauthor{\bsnm{Liu}, \binits{S.}},
\bauthor{\bsnm{Niu}, \binits{J.}},
\bauthor{\bsnm{Zhou}, \binits{Y.}},
\bauthor{\bsnm{Zhong}, \binits{Y.}},
\bauthor{\bsnm{Ren}, \binits{W.}},
\bauthor{\bsnm{Tao}, \binits{Z.}},
\bauthor{\bsnm{Yu}, \binits{D.}}:
\batitle{Dephasing-assisted diffusive dynamics in superconducting quantum
  circuits}.
\bjtitle{Applied Physics Letters}
\bvolume{127},
\bfpage{154003}
(\byear{2025})
\doiurl{10.1063/5.0294573}
\end{barticle}
\endbibitem

\bibitem[\protect\citeauthoryear{Bechhoefer et~al.}{2021}]{Bechhoefer2021}
\begin{barticle}
\bauthor{\bsnm{Bechhoefer}, \binits{J.}},
\bauthor{\bsnm{Kumar}, \binits{A.}},
\bauthor{\bsnm{Ch{\'e}trite}, \binits{R.}}:
\batitle{A fresh understanding of the {Mpemba} effect}.
\bjtitle{Nature Reviews Physics}
\bvolume{3},
\bfpage{534}--\blpage{535}
(\byear{2021})
\doiurl{10.1038/s42254-021-00349-8}
\end{barticle}
\endbibitem

\bibitem[\protect\citeauthoryear{Teza et~al.}{2026}]{Teza2026}
\begin{barticle}
\bauthor{\bsnm{Teza}, \binits{G.}},
\bauthor{\bsnm{Bechhoefer}, \binits{J.}},
\bauthor{\bsnm{Lasanta}, \binits{A.}},
\bauthor{\bsnm{Raz}, \binits{O.}},
\bauthor{\bsnm{Vucelja}, \binits{M.}}:
\batitle{Speedups in nonequilibrium thermal relaxation: {Mpemba} and related
  effects}.
\bjtitle{Physics Reports}
\bvolume{1164},
\bfpage{1}--\blpage{97}
(\byear{2026})
\doiurl{10.1016/j.physrep.2025.10.009}
\end{barticle}
\endbibitem

\bibitem[\protect\citeauthoryear{Longhi}{2025}]{Longhi2025e}
\begin{barticle}
\bauthor{\bsnm{Longhi}, \binits{S.}}:
\batitle{Quantum {Mpemba} effect from non-normal dynamics}.
\bjtitle{Entropy}
\bvolume{27}(\bissue{6}),
\bfpage{581}
(\byear{2025})
\doiurl{10.3390/e27060581}
\end{barticle}
\endbibitem

\bibitem[\protect\citeauthoryear{Petermann}{1979}]{Petermann1979}
\begin{barticle}
\bauthor{\bsnm{Petermann}, \binits{K.}}:
\batitle{Calculated spontaneous emission factor for double-heterostructure
  injection lasers with gain-induced waveguiding}.
\bjtitle{IEEE Journal of Quantum Electronics}
\bvolume{15}(\bissue{7}),
\bfpage{566}--\blpage{570}
(\byear{1979})
\doiurl{10.1109/JQE.1979.1070064}
\end{barticle}
\endbibitem

\bibitem[\protect\citeauthoryear{Wiersig}{2023}]{Wiersig2023}
\begin{barticle}
\bauthor{\bsnm{Wiersig}, \binits{J.}}:
\batitle{{Petermann} factors and phase rigidities near exceptional points}.
\bjtitle{Physical Review Research}
\bvolume{5},
\bfpage{033042}
(\byear{2023})
\doiurl{10.1103/PhysRevResearch.5.033042}
\end{barticle}
\endbibitem

\bibitem[\protect\citeauthoryear{Baumgratz et~al.}{2014}]{Baumgratz2014}
\begin{barticle}
\bauthor{\bsnm{Baumgratz}, \binits{T.}},
\bauthor{\bsnm{Cramer}, \binits{M.}},
\bauthor{\bsnm{Plenio}, \binits{M.B.}}:
\batitle{Quantifying coherence}.
\bjtitle{Physical Review Letters}
\bvolume{113},
\bfpage{140401}
(\byear{2014})
\doiurl{10.1103/PhysRevLett.113.140401}
\end{barticle}
\endbibitem

\bibitem[\protect\citeauthoryear{Spohn}{1978}]{Spohn1978}
\begin{barticle}
\bauthor{\bsnm{Spohn}, \binits{H.}}:
\batitle{Entropy production for quantum dynamical semigroups}.
\bjtitle{Journal of Mathematical Physics}
\bvolume{19},
\bfpage{1227}--\blpage{1230}
(\byear{1978})
\doiurl{10.1063/1.523789}
\end{barticle}
\endbibitem

\bibitem[\protect\citeauthoryear{Davies}{1974}]{Davies1974}
\begin{barticle}
\bauthor{\bsnm{Davies}, \binits{E.B.}}:
\batitle{{Markovian} master equations}.
\bjtitle{Communications in Mathematical Physics}
\bvolume{39},
\bfpage{91}--\blpage{110}
(\byear{1974})
\doiurl{10.1007/BF01608389}
\end{barticle}
\endbibitem

\bibitem[\protect\citeauthoryear{Kato}{1995}]{Kato1995}
\begin{bbook}
\bauthor{\bsnm{Kato}, \binits{T.}}:
\bbtitle{Perturbation Theory for Linear Operators}.
\bpublisher{Springer},
\blocation{Berlin}
(\byear{1995})
\end{bbook}
\endbibitem

\bibitem[\protect\citeauthoryear{{\v{Z}}nidari{\v{c}}}{2015}]{Znidaric2015}
\begin{barticle}
\bauthor{\bsnm{{\v{Z}}nidari{\v{c}}}, \binits{M.}}:
\batitle{Relaxation times of dissipative many-body quantum systems}.
\bjtitle{Physical Review E}
\bvolume{92},
\bfpage{042143}
(\byear{2015})
\doiurl{10.1103/PhysRevE.92.042143}
\end{barticle}
\endbibitem

\bibitem[\protect\citeauthoryear{Mohseni et~al.}{2008}]{Mohseni2008}
\begin{barticle}
\bauthor{\bsnm{Mohseni}, \binits{M.}},
\bauthor{\bsnm{Rebentrost}, \binits{P.}},
\bauthor{\bsnm{Lloyd}, \binits{S.}},
\bauthor{\bsnm{Aspuru-Guzik}, \binits{A.}}:
\batitle{Environment-assisted quantum walks in photosynthetic energy transfer}.
\bjtitle{Journal of Chemical Physics}
\bvolume{129},
\bfpage{174106}
(\byear{2008})
\doiurl{10.1063/1.3002335}
\end{barticle}
\endbibitem

\bibitem[\protect\citeauthoryear{Rebentrost et~al.}{2009}]{Rebentrost2009}
\begin{barticle}
\bauthor{\bsnm{Rebentrost}, \binits{P.}},
\bauthor{\bsnm{Mohseni}, \binits{M.}},
\bauthor{\bsnm{Kassal}, \binits{I.}},
\bauthor{\bsnm{Lloyd}, \binits{S.}},
\bauthor{\bsnm{Aspuru-Guzik}, \binits{A.}}:
\batitle{Environment-assisted quantum transport}.
\bjtitle{New Journal of Physics}
\bvolume{11}(\bissue{3}),
\bfpage{033003}
(\byear{2009})
\doiurl{10.1088/1367-2630/11/3/033003}
\end{barticle}
\endbibitem

\bibitem[\protect\citeauthoryear{Caruso et~al.}{2009}]{Caruso2009}
\begin{barticle}
\bauthor{\bsnm{Caruso}, \binits{F.}},
\bauthor{\bsnm{Chin}, \binits{A.W.}},
\bauthor{\bsnm{Datta}, \binits{A.}},
\bauthor{\bsnm{Huelga}, \binits{S.F.}},
\bauthor{\bsnm{Plenio}, \binits{M.B.}}:
\batitle{Highly efficient energy excitation transfer in light-harvesting
  complexes: The fundamental role of noise-assisted transport}.
\bjtitle{Journal of Chemical Physics}
\bvolume{131},
\bfpage{105106}
(\byear{2009})
\doiurl{10.1063/1.3223548}
\end{barticle}
\endbibitem

\bibitem[\protect\citeauthoryear{Chatterjee et~al.}{2024}]{Chatterjee2024}
\begin{barticle}
\bauthor{\bsnm{Chatterjee}, \binits{A.K.}},
\bauthor{\bsnm{Takada}, \binits{S.}},
\bauthor{\bsnm{Hayakawa}, \binits{H.}}:
\batitle{Multiple quantum {Mpemba} effect: Exceptional points and
  oscillations}.
\bjtitle{Physical Review A}
\bvolume{110},
\bfpage{022213}
(\byear{2024})
\doiurl{10.1103/PhysRevA.110.022213}
\end{barticle}
\endbibitem

\bibitem[\protect\citeauthoryear{Nava and Egger}{2024}]{Nava2024}
\begin{barticle}
\bauthor{\bsnm{Nava}, \binits{A.}},
\bauthor{\bsnm{Egger}, \binits{R.}}:
\batitle{{Mpemba} effects in open nonequilibrium quantum systems}.
\bjtitle{Physical Review Letters}
\bvolume{133},
\bfpage{136302}
(\byear{2024})
\doiurl{10.1103/PhysRevLett.133.136302}
\end{barticle}
\endbibitem

\bibitem[\protect\citeauthoryear{Bagui et~al.}{2026}]{Bagui2026}
\begin{barticle}
\bauthor{\bsnm{Bagui}, \binits{P.}},
\bauthor{\bsnm{Chatterjee}, \binits{A.}},
\bauthor{\bsnm{Agarwalla}, \binits{B.K.}}:
\batitle{Detection of {Mpemba} effect through observables in open quantum
  systems}.
\bjtitle{Physical Review B}
\bvolume{114},
\bfpage{014311}
(\byear{2026})
\doiurl{10.1103/m4wy-kdc9}
\end{barticle}
\endbibitem

\bibitem[\protect\citeauthoryear{{Aharony Shapira}
  et~al.}{2024}]{AharonyShapira2024}
\begin{barticle}
\bauthor{\bsnm{{Aharony Shapira}}, \binits{S.}},
\bauthor{\bsnm{Shapira}, \binits{Y.}},
\bauthor{\bsnm{Markov}, \binits{J.}},
\bauthor{\bsnm{Teza}, \binits{G.}},
\bauthor{\bsnm{Akerman}, \binits{N.}},
\bauthor{\bsnm{Raz}, \binits{O.}},
\bauthor{\bsnm{Ozeri}, \binits{R.}}:
\batitle{Inverse {Mpemba} effect demonstrated on a single trapped ion qubit}.
\bjtitle{Physical Review Letters}
\bvolume{133},
\bfpage{010403}
(\byear{2024})
\doiurl{10.1103/PhysRevLett.133.010403}
\end{barticle}
\endbibitem

\end{thebibliography}

\end{document}